\documentclass[10pt]{article}

\usepackage[T1]{fontenc}
\usepackage{XCharter}
\usepackage{float,multirow,array}
\usepackage[a4paper,left=1.8cm,right=1.8cm,top=2cm,bottom=2cm]{geometry}
\usepackage{microtype}
\usepackage{amsmath,amssymb,amsthm}
\usepackage{graphicx}
\usepackage{booktabs}
\usepackage{longtable}
\usepackage{tabularx}
\usepackage{xcolor}
\usepackage{tikz}
\usetikzlibrary{positioning,arrows.meta,calc,decorations.pathmorphing,decorations.pathreplacing,backgrounds,fit}
\usepackage{algorithm}
\usepackage[noend]{algpseudocode}
\usepackage{enumitem}
\usepackage[font=small,labelfont=bf,labelsep=period]{caption}
\usepackage{subcaption}
\usepackage{catchfile}
\usepackage{placeins}

\setlist{itemsep=0.2em,topsep=0.3em}

\theoremstyle{definition}
\newtheorem{definition}{Definition}

\newcommand{\meet}{R}

\newcommand{\longcaption}{}

\definecolor{ours}{HTML}{0072B2}
\definecolor{qftc}{HTML}{D55E00}
\definecolor{NiceURL}{HTML}{A9341F}
\definecolor{NiceLinks}{HTML}{A9341F}
\definecolor{NiceCite}{HTML}{0A05B5}
\definecolor{CustomBlue}{HTML}{0071BC}

\usepackage[numbers,sort&compress]{natbib}
\usepackage[linktocpage]{hyperref}
\hypersetup{
    colorlinks=true,
    citecolor=NiceCite,
    linkcolor=NiceLinks,
    urlcolor=NiceURL
}
\usepackage[capitalise,noabbrev]{cleveref}

\usepackage{orcidlink}

\title{Look before you SWAP}
\author{Mayank Goel$^{1\,\orcidlink{0009-0003-6204-3663}}$, Maaz Khan$^{1\,\orcidlink{0000-0001-5305-1897}}$, and Subhadip Mitra$^{1,2\,\orcidlink{0000-0002-7107-0343}}$\\[2pt]
\small $^1$Center for Computational Natural Sciences and Bioinformatics, \\
\small International Institute of Information Technology Hyderabad, Hyderabad 500 032, India\\
\small $^2$Center for Quantum Science and Technology, \\
\small International Institute of Information Technology Hyderabad, Hyderabad 500 032, India}
\date{December 2026}

\begin{document}
\maketitle

\begin{abstract}
\noindent
Quantum algorithms are typically designed under the assumption of all-to-all qubit connectivity, whereas quantum processing units (QPUs) built on superconducting and spin qubits offer only limited qubit connectivity. As a result, running a two-qubit gate between non-adjacent qubits requires SWAP gates. These extra SWAP gates raise the gate count and circuit depth, degrading circuit fidelity. This is called the qubit-routing problem and is known to be NP-hard. In this paper, we introduce MINIONs, a classical qubit-routing compiler built around breaking a circuit into smaller, self-contained units and optimising at that level through recursive circuit splitting. MINIONs takes calibration error into account among physical couplers on QPUs and is aware of commuting gates. Across public benchmark suites and application circuits including Hamiltonian simulation, block encoding, quantum singular value transformation, the quantum approximate optimisation algorithm (QAOA), and quantum arithmetic subroutines, MINIONs achieves on average about $40\%$ lower SWAP count, about $35\%$ lower estimated error on IBM QPUs, and about $30\%$ lower circuit depth than Qiskit's default router SABRE (the strongest baseline overall in our testing), with even wider gains over TKET and MQT QMAP. MINIONs is open-source and available as a drop-in Qiskit add-on package (\texttt{qiskit-add-swap}).
\end{abstract}

\section{Introduction}
\label{sec:intro}
\begin{figure*}[!htb]
\centering
\resizebox{\textwidth}{!}{\definecolor{hhqafill}{RGB}{196,220,238}
\definecolor{hhqadraw}{RGB}{36,78,118}
\definecolor{hhqatrace}{RGB}{56,112,158}
\definecolor{hhqbfill}{RGB}{238,214,158}
\definecolor{hhqbdraw}{RGB}{154,104,28}
\definecolor{hhslate}{RGB}{45,55,72}
\definecolor{hhroute}{RGB}{217,72,15}
\definecolor{hhgate}{RGB}{15,118,110}

\begin{tikzpicture}[
  >=Stealth,
  font=\scriptsize,
  idle/.style={circle, draw=hhslate!45, fill=hhslate!12, line width=0.6pt,
               minimum size=3.2mm, inner sep=0pt},
  qubit/.style={circle, draw=hhslate, line width=1pt,
                minimum size=5mm, inner sep=0pt},
  qa/.style={qubit, draw=hhqadraw, fill=hhqafill},
  qb/.style={qubit, draw=hhqbdraw, fill=hhqbfill},
  qs/.style={qubit, fill=white},
  bond/.style={draw=hhslate!40, line width=0.8pt},
  swapbond/.style={draw=hhroute, line width=3pt},
  gatebond/.style={draw=hhgate, line width=3pt},
  hop/.style={->, draw=hhroute, line width=1.1pt},
  badge/.style={circle, fill=hhroute, text=white, font=\tiny\bfseries,
                minimum size=3mm, inner sep=0pt},
  title/.style={font=\bfseries\small, text=hhslate},
  note/.style={text=hhslate, align=center},
  wire/.style={draw=hhslate!50, line width=0.7pt},
  trace/.style={draw=hhqatrace, line width=2.6pt}
]

\pgfmathsetmacro{\HR}{1.5}            
\pgfmathsetmacro{\HW}{\HR*cos(30)}    

\newcommand{\hhpatch}[2]{%
  \begin{scope}[shift={(#2,0)}]
    \coordinate (#1-v0) at (0,\HR);
    \coordinate (#1-v1) at (\HW,0.5*\HR);
    \coordinate (#1-v2) at (\HW,-0.5*\HR);
    \coordinate (#1-v3) at (0,-\HR);
    \coordinate (#1-v4) at (-\HW,-0.5*\HR);
    \coordinate (#1-v5) at (-\HW,0.5*\HR);
    \coordinate (#1-m)  at (0,-2*\HR);
    \coordinate (#1-lu) at (-2*\HW,-\HR);
    \coordinate (#1-ll) at (-2*\HW,-2*\HR);
    \coordinate (#1-bl) at (-\HW,-2.5*\HR);
    \coordinate (#1-ru) at (2*\HW,-\HR);
    \coordinate (#1-rl) at (2*\HW,-2*\HR);
    \coordinate (#1-br) at (\HW,-2.5*\HR);
    \foreach \p/\ang in {v0/90, v1/30, v5/150, lu/150, ll/210,
                         bl/270, br/270, rl/330, ru/30}{
      \draw[bond, densely dotted] (#1-\p) -- ++(\ang:0.42);
    }
    \foreach \p/\q in {v0/v1, v1/v2, v2/v3, v3/v4, v4/v5, v5/v0,
                       v4/lu, lu/ll, ll/bl, bl/m, m/v3,
                       v2/ru, ru/rl, rl/br, br/m}{
      \draw[bond] (#1-\p) -- (#1-\q);
      \node[idle] at ($(#1-\p)!0.5!(#1-\q)$) {};
    }
    \foreach \p in {v0,v1,v2,v3,v4,v5,m,lu,ll,bl,ru,rl,br}{
      \node[idle] at (#1-\p) {};
    }
    \coordinate (#1-P0) at (#1-v4);
    \coordinate (#1-P1) at ($(#1-v4)!0.5!(#1-v3)$);
    \coordinate (#1-P2) at (#1-v3);
    \coordinate (#1-P3) at ($(#1-v3)!0.5!(#1-v2)$);
  \end{scope}%
}

\hhpatch{p1}{0}
\node[qa] (a1) at (p1-P0) {$q_a$};
\node[qs]      at (p1-P1) {$q_c$};
\node[qs]      at (p1-P2) {$q_d$};
\node[qb] (b1) at (p1-P3) {$q_b$};
\draw[dashed, draw=hhgate, line width=1.1pt] (a1) to[bend left=60]
  node[midway, above=1pt, text=hhgate, align=center]
  {\textbf{CNOT}$(q_a,q_b)$\\not possible} (b1);
\node[title] at (0,-4.55) {1. Layout};
\node[note]  at (0,-4.98) {$q_a$ and $q_b$ are 3 couplers apart};

\hhpatch{p2}{6.1}
\draw[swapbond] (p2-P0) -- (p2-P1) -- (p2-P2);
\node[qa] (s0) at (p2-P0) {$q_a$};
\node[qs] (s1) at (p2-P1) {$q_c$};
\node[qs] (s2) at (p2-P2) {$q_d$};
\node[qb]      at (p2-P3) {$q_b$};
\draw[hop] (s0) to[bend left=60] (s1);
\draw[hop] (s1) to[bend left=60] (s2);
\node[badge] at ($(p2-P0)!0.5!(p2-P1)+(-120:0.32)$) {1};
\node[badge] at ($(p2-P1)!0.5!(p2-P2)+(-120:0.32)$) {2};
\node[text=hhroute, align=center] at (6.1,0) {routing path taken\\by $q_a$};
\node[title] at (6.1,-4.55) {2. Route};
\node[note]  at (6.1,-4.98) {2 SWAPs put $q_a$ next to $q_b$};

\hhpatch{p3}{12.2}
\draw[gatebond] (p3-P2) -- (p3-P3);
\node[qs] at (p3-P0) {$q_c$};
\node[qs] at (p3-P1) {$q_d$};
\node[qa] at (p3-P2) {$q_a$};
\node[qb] at (p3-P3) {$q_b$};
\node[text=hhgate] at (12.5,-0.6) {\textbf{CNOT}$(q_a,q_b)$};
\node[title] at (12.2,-4.55) {3. Execute};
\node[note]  at (12.2,-4.98) {$q_a$ and $q_b$ now share a coupler};

\draw[->, line width=1.4pt, hhslate] (2.45,-0.15) -- (3.65,-0.15);
\draw[->, line width=1.4pt, hhslate] (8.55,-0.15) -- (9.75,-0.15);

\newcommand{\figCX}[3]{%
  \draw[hhslate, line width=0.8pt] (#1,#2) -- (#1,#3);
  \fill[hhslate] (#1,#2) circle (0.065);
  \draw[hhslate, fill=white, line width=0.8pt] (#1,#3) circle (0.13);
  \draw[hhslate, line width=0.8pt]
    (#1,#3) +(-0.13,0) -- +(0.13,0) +(0,-0.13) -- +(0,0.13);
}
\def\ya{-5.3}  \def\yb{-5.95}  \def\yc{-6.6}  \def\yd{-7.25}

\begin{scope}[shift={(2.10,-1.15)}]
  \fill[hhroute!14, rounded corners=3pt] (1.0,-5.05) rectangle (3.0,-6.2);
  \fill[hhroute!14, rounded corners=3pt] (3.9,-5.7)  rectangle (5.9,-6.85);
  \fill[hhgate!16,  rounded corners=3pt] (6.8,-6.35) rectangle (7.6,-7.5);

  \foreach \y in {\ya,\yb,\yc,\yd}{ \draw[wire] (-0.6,\y) -- (8.6,\y); }

  \draw[trace] (-0.6,\ya) -- (1.0,\ya);
  \draw[trace] (3.0,\yb)  -- (3.9,\yb);
  \draw[trace] (5.9,\yc)  -- (8.6,\yc);

  \figCX{1.4}{\ya}{\yb} \figCX{2.0}{\yb}{\ya} \figCX{2.6}{\ya}{\yb}
  \figCX{4.3}{\yb}{\yc} \figCX{4.9}{\yc}{\yb} \figCX{5.5}{\yb}{\yc}
  \figCX{7.2}{\yc}{\yd}

  \node[qa] at (-0.6,\ya) {$q_a$};  \node[qs] at (8.6,\ya) {$q_c$};
  \node[qs] at (-0.6,\yb) {$q_c$};  \node[qs] at (8.6,\yb) {$q_d$};
  \node[qs] at (-0.6,\yc) {$q_d$};  \node[qa] at (8.6,\yc) {$q_a$};
  \node[qb] at (-0.6,\yd) {$q_b$};  \node[qb] at (8.6,\yd) {$q_b$};

  \node[text=hhroute] at (2.0,-4.8) {\textbf{SWAP 1} = 3 CNOT};
  \node[text=hhroute] at (4.9,-4.8) {\textbf{SWAP 2} = 3 CNOT};
  \node[text=hhgate]  at (7.2,-4.8) {\textbf{CNOT}};
\end{scope}

\node[align=center, text=hhslate, font=\small\bfseries] at (6.10,-9.15)
  {One CNOT requires 7 two-qubit gates};

\end{tikzpicture}}
\caption{\label{fig:qubit-swapping} Qubit routing on a patch of IBM like heavy-hex lattice, where each hexagonal edge holds an extra physical qubit and grey circles mark idle qubits. (1)~\emph{Layout:} $q_a$ and $q_b$ sit $3$ couplers apart across $q_c$ and $q_d$, so $\mathrm{CNOT}(q_a, q_b)$ cannot run directly. (2)~\emph{Route:} two consecutive SWAPs (orange) move $q_a$ past $q_c$ and $q_d$ to sit beside $q_b$. (3)~\emph{Execute:} $\mathrm{CNOT}(q_a, q_b)$ runs on the shared coupler (teal). Bottom: the equivalent physical circuit along the four path sites, expanding each SWAP into $3$ CNOTs ($7$ two-qubit gates in total) with the blue trace following $q_a$.}
\end{figure*}
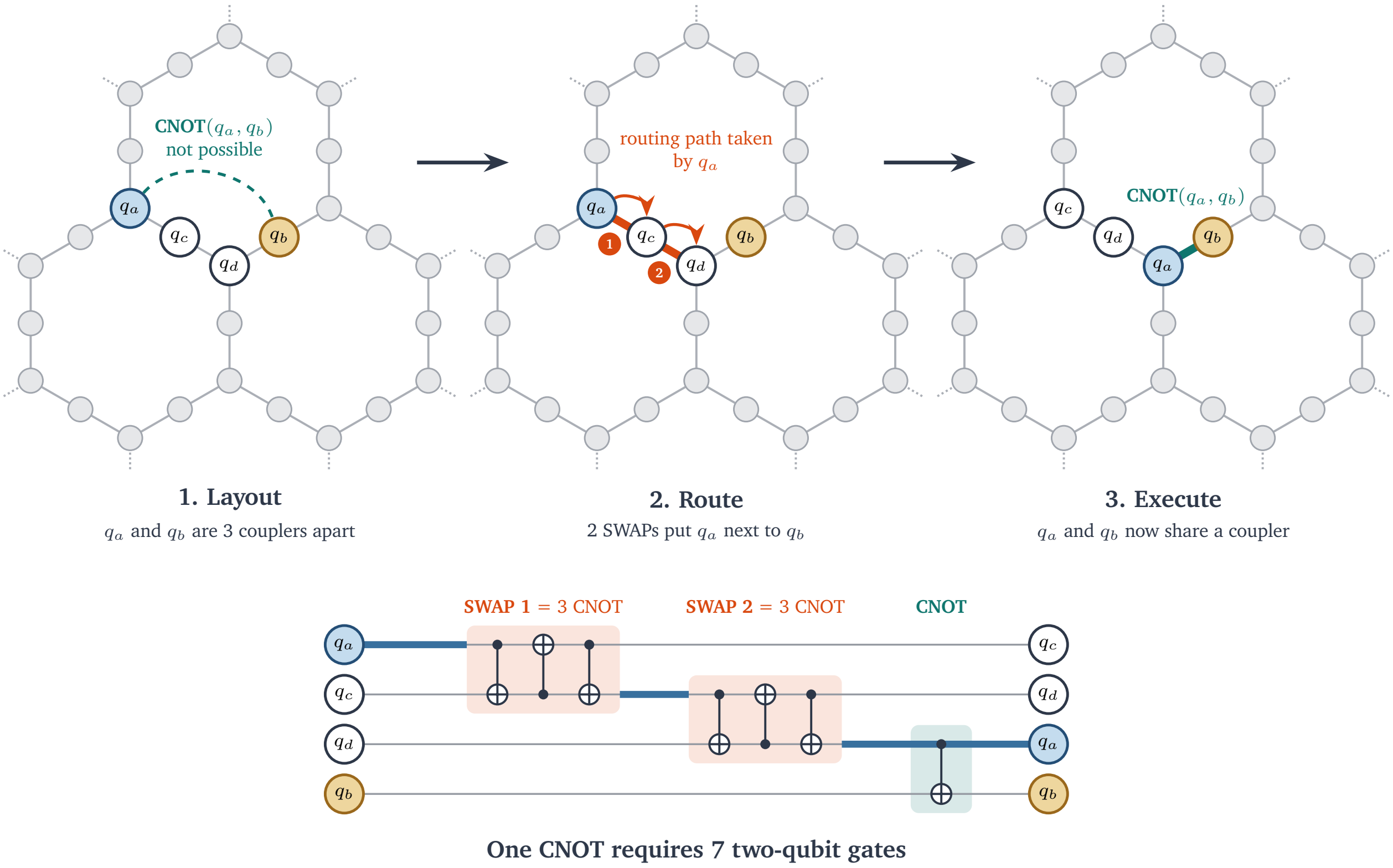

Quantum algorithms are typically designed under the assumption of all-to-all qubit connectivity. But many quantum processing units (QPUs), such as those built on superconducting and spin qubits, offer only limited connectivity. For example, in IBM's heavy-hex processors like Eagle and Heron, each qubit connects to at most three neighbours; qubits at opposite ends of the $156$-qubit Heron r2 chip are more than $30$ hops apart. A two-qubit gate on a QPU can only be executed for pairs of physical qubits connected by a coupler. In order to execute two-qubit gates between unconnected qubits, a quantum compiler inserts SWAP gates which exchange the states of neighbouring qubits, to bring interacting qubit pairs together, a step known as \emph{qubit routing} (Fig.~\ref{fig:qubit-swapping}). The qubit-routing step dominates the cost of executing a quantum circuit. Since superconducting processors do not natively support SWAP gates, each SWAP requires decomposition into three noisy two-qubit gates (such as CNOT or CZ), increasing circuit depth and giving idle qubits more time to decohere. In our tests on random circuits, Qiskit's default router (SABRE~\cite{li2019sabre,zou2024lightsabre}) added roughly eight two-qubit SWAP gates for every gate in the original circuit and idling alone caused about half of the estimated error on Heron processors and nearly three-quarters on the slower Eagle generation.

Qubit routing is an NP-hard problem~\cite{cowtan2019routing,tan2021queko}, making exact solvers impractical once circuits grow beyond $20$ qubits. Every utility-scale quantum compiler therefore depends on heuristics. However, widely used heuristics fall far short of what is achievable. For example, on the public QUBIKOS benchmark suite~\cite{ping2025qubikos} (a collection of circuits whose minimum SWAP counts are known), Qiskit inserts an average of $28.6$ times as many SWAPs as necessary, while Quantinuum's TKET~\cite{sivarajah2020tket} averages $61.2$ times the optimum and the Munich Quantum Toolkit's MQT QMAP~\cite{wille2023qmap} averages $121$ times. Reducing this routing overhead improves circuit fidelity purely through better software compilation, making better use of both noisy intermediate-scale quantum (NISQ) and future fault-tolerant hardware. Recent reinforcement learning approaches have outperformed SABRE~\cite{kremer2024rl,pozzi2022rl}, but they incur heavy training costs and the RL policies are tied to a single QPU device. We instead evaluate classical search without machine learning, incorporating information SABRE overlooks, including reordering consecutive commuting gates, accounting for coupling errors on connected qubits, and recursive problem decomposition.

In this paper, we introduce MINIONs, an open-source qubit router written in Rust, along with a Qiskit plugin (\texttt{qiskit-add-swap}). It replaces greedy single-step routing in SABRE with a small beam search that follows several candidate routing paths in parallel. On calibrated QPUs, it uses the information from coupling error and selects routes by the estimated total error of the final circuit. Across public benchmark suites, our approach reduces SWAP counts by $40\%$ on average over Qiskit's SABRE, lowers total estimated error by about $35\%$ on calibrated IBM Heron, Eagle, and Nighthawk models, and matches the QUBIKOS optimum SWAP count on $31$ of $32$ circuits. The main trade-off currently is the compile time, which rises from a second or two in Qiskit to tens of seconds on large circuits, a modest cost when a compiled circuit is executed over thousands of hardware runs.

The plan of the paper is as follows. We first review the qubit-routing problem in Section~\ref{sec:background}. In Section~\ref{sec:method}, we walk through each part of MINIONs and what motivated its design. Section~\ref{sec:results} presents benchmark comparisons against other qubit routers. Finally, in Section~\ref{sec:limits}, we discuss current limitations and future work.

\section{Qubit-routing compilers}
\label{sec:background}

\subsection{Coupling graphs and routing units}
\label{sec:setup}

\begin{figure*}[!htb]
\centering
\begin{tikzpicture}[
    font=\small,
    physqubit/.style={
        circle, draw=blue!70!black, fill=blue!12,
        thick, minimum size=15pt, inner sep=0pt, font=\scriptsize
    },
    coupler/.style={
        draw=orange!80!black, thick,
        decorate, decoration={zigzag, segment length=3.5pt, amplitude=1.4pt}
    },
    graphnode/.style={
        circle, draw=teal!75!black, fill=teal!12,
        thick, minimum size=16pt, inner sep=0pt, font=\scriptsize
    },
    graphedge/.style={
        draw=teal!75!black, very thick
    },
    noedge/.style={
        draw=red!70!black, thick, dashed
    },
    callout/.style={
        font=\scriptsize, text=black!75, align=center
    },
    pointer/.style={
        -{Stealth[length=4pt]}, thin, draw=black!55
    }
]

\node[physqubit] (p0) at (0,   1.5) {$p_0$};
\node[physqubit] (p1) at (1.4, 1.5) {$p_1$};
\node[physqubit] (p2) at (2.8, 1.5) {$p_2$};
\node[physqubit] (p3) at (0,   0.0) {$p_3$};
\node[physqubit] (p4) at (1.4, 0.0) {$p_4$};
\node[physqubit] (p5) at (2.8, 0.0) {$p_5$};

\draw[coupler] (p0) -- (p1);
\draw[coupler] (p1) -- (p2);
\draw[coupler] (p1) -- (p4);
\draw[coupler] (p3) -- (p4);
\draw[coupler] (p4) -- (p5);

\begin{scope}[on background layer]
    \node[
        draw=gray!65, fill=gray!8, rounded corners=6pt, thick,
        fit=(p0)(p2)(p3)(p5), inner sep=12pt
    ] (chip) {};
\end{scope}

\node at (1.4, 2.42) {\textbf{Physical QPU}};

\node[callout] (lbl-pq) at (0.0, -1.05) {Physical\\qubit};
\draw[pointer] (lbl-pq.north) -- (p3.south);

\node[callout] (lbl-cp) at (2.1, -1.05) {Hardware\\coupler};
\draw[pointer] (lbl-cp.north) -- ($(p4)!0.5!(p5) + (0,-0.08)$);

\draw[-{Stealth[length=7pt, width=5pt]}, very thick, draw=black!70]
    (3.65, 0.75) -- (4.95, 0.75)
    node[midway, above=3pt, font=\scriptsize\itshape] {modelled as};

\node[graphnode] (g0) at (5.8, 1.5) {$0$};
\node[graphnode] (g1) at (7.2, 1.5) {$1$};
\node[graphnode] (g2) at (8.6, 1.5) {$2$};
\node[graphnode] (g3) at (5.8, 0.0) {$3$};
\node[graphnode] (g4) at (7.2, 0.0) {$4$};
\node[graphnode] (g5) at (8.6, 0.0) {$5$};

\draw[graphedge] (g0) -- (g1);
\draw[graphedge] (g1) -- (g2);
\draw[graphedge] (g1) -- (g4);
\draw[graphedge] (g3) -- (g4);
\draw[graphedge] (g4) -- (g5);

\draw[noedge] (g2) -- (g5);
\node[callout, text=red!70!black, align=left, right=3pt] at ($(g2)!0.5!(g5)$)
    {No coupler\\[-1pt](no direct 2Q gate)};

\node at (7.2, 2.42) {\textbf{Coupling graph} $G=(V,E)$};

\node[callout] (lbl-nd) at (5.8, -1.05) {Node $v \in V$\\(physical qubit)};
\draw[pointer] (lbl-nd.north) -- (g3.south);

\node[callout] (lbl-ed) at (7.9, -1.05) {Edge $e \in E$\\(2Q gate allowed)};
\draw[pointer] (lbl-ed.north) -- ($(g4)!0.5!(g5) + (0,-0.08)$);

\end{tikzpicture}
\caption{\label{fig:coupling-graph} A $6$-qubit quantum processing unit (left) is modelled as a coupling graph $G=(V,E)$ (right), where nodes represent physical qubits and solid edges represent hardware couplers that support direct two-qubit (2Q) gates. The dashed red line between nodes $2$ and $5$ marks a missing coupler with no direct two-qubit gate.}
\end{figure*}
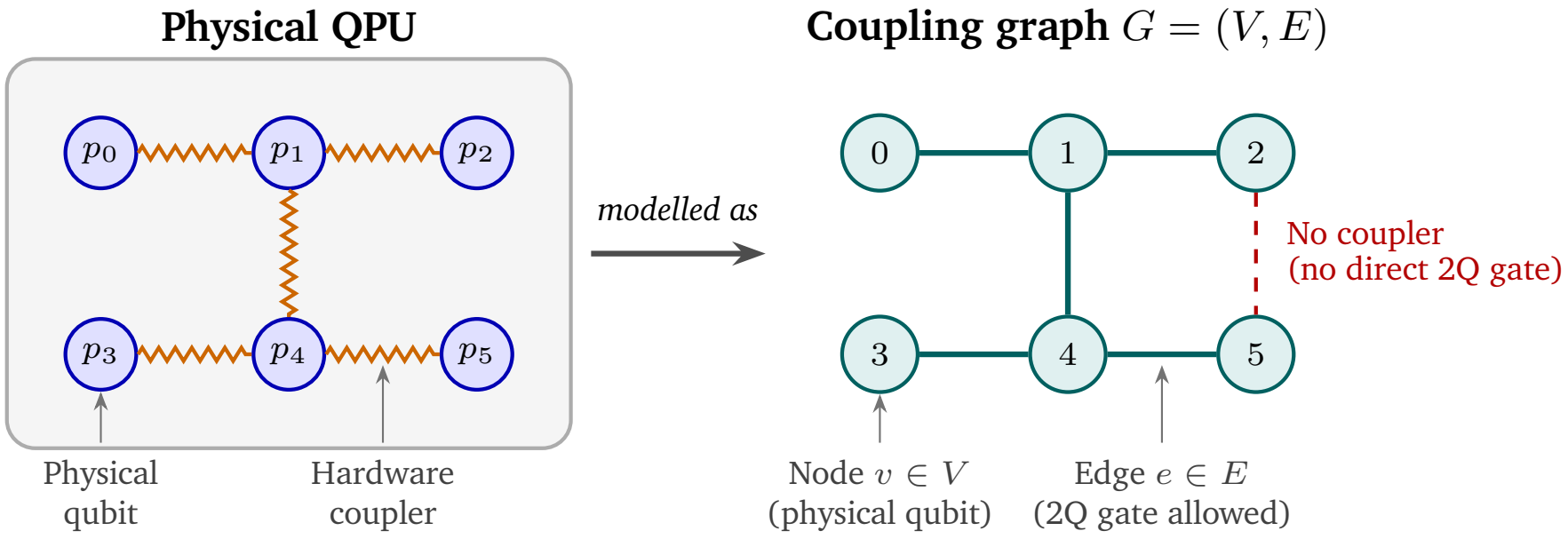

A QPU can be modelled as a \emph{coupling graph}, where nodes are physical qubits and edges are hardware couplers that support two-qubit gates (Fig.~\ref{fig:coupling-graph}). Before routing, the circuit can be simplified in two steps. First, because single-qubit gates are local, they can be ignored during routing and reinserted afterwards. Second, consecutive two-qubit gates on the same pair of qubits do not need to be routed separately if no other two-qubit gate touches either qubit in between. Once those two qubits sit on a shared edge, the entire block runs together, so we group each block into a single \emph{routing unit}; grouping gates this way makes the routing problem much smaller. In a $24$-qubit quantum Fourier transform (QFT), for instance, each controlled-phase gate compiles into two CZ gates with single-qubit rotations between them and collapses into one unit, reducing the circuit from $588$ CZ gates to $288$ units.

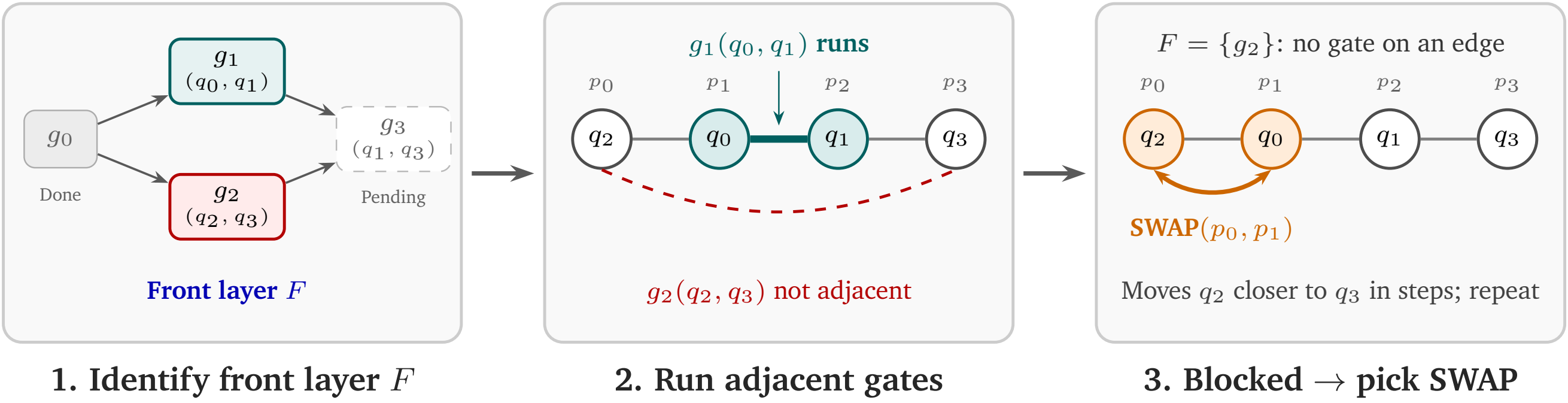
\begin{figure*}[!htb]
\centering
\resizebox{\textwidth}{!}{%
{\begin{tikzpicture}[
    font=\small,
    panel/.style={
        draw=gray!40, fill=gray!5, rounded corners=5pt, thick
    },
    paneltitle/.style={
        font=\small\bfseries, text=black!85
    },
    gatedone/.style={
        rectangle, rounded corners=3pt, draw=gray!65, fill=gray!15,
        minimum width=0.7cm, minimum height=0.55cm, font=\scriptsize, align=center, text=gray!75!black
    },
    gatefront/.style={
        rectangle, rounded corners=3pt, draw=teal!75!black, fill=teal!10, thick,
        minimum width=1.1cm, minimum height=0.6cm, font=\scriptsize, align=center
    },
    gateblocked/.style={
        rectangle, rounded corners=3pt, draw=red!70!black, fill=red!8, thick,
        minimum width=1.1cm, minimum height=0.6cm, font=\scriptsize, align=center
    },
    gatewait/.style={
        rectangle, rounded corners=3pt, draw=gray!55, fill=white, dashed,
        minimum width=1.1cm, minimum height=0.6cm, font=\scriptsize, align=center, text=gray!75!black
    },
    dagarrow/.style={
        -{Stealth[length=4.5pt]}, semithick, draw=black!65
    },
    qnode/.style={
        circle, draw=black!70, fill=white, thick,
        minimum size=16pt, inner sep=0pt, font=\scriptsize
    },
    qactive/.style={
        circle, draw=teal!75!black, fill=teal!15, thick,
        minimum size=16pt, inner sep=0pt, font=\scriptsize\bfseries
    },
    qswap/.style={
        circle, draw=orange!80!black, fill=orange!15, thick,
        minimum size=16pt, inner sep=0pt, font=\scriptsize\bfseries
    },
    qidx/.style={
        font=\tiny, text=gray!75!black
    },
    steparrow/.style={
        -{Stealth[length=6.5pt, width=4.5pt]}, very thick, draw=black!65
    }
]

\draw[panel] (-0.55, -0.3) rectangle (3.85, 2.95);
\node[paneltitle] at (1.65, -0.68) {1. Identify front layer $F$};

\node[gatedone]    (g0) at (0.0, 1.65) {$g_0$};
\node[gatefront]   (g1) at (1.6, 2.30) {$g_1$\\[-2pt]\tiny $(q_0,q_1)$};
\node[gateblocked] (g2) at (1.6, 1.00) {$g_2$\\[-2pt]\tiny $(q_2,q_3)$};
\node[gatewait]    (g3) at (3.2, 1.65) {$g_3$\\[-2pt]\tiny $(q_1,q_3)$};

\draw[dagarrow] (g0) -- (g1);
\draw[dagarrow] (g0) -- (g2);
\draw[dagarrow] (g1) -- (g3);
\draw[dagarrow] (g2) -- (g3);

\node[font=\tiny, text=gray!75!black] at (0.0, 1.12) {Done};
\node[font=\tiny, text=gray!75!black] at (3.2, 1.08) {Pending};

\node[font=\scriptsize\bfseries, text=blue!70!black] at (1.6, 0.18) {Front layer $F$};

\draw[steparrow] (3.95, 1.32) -- (4.55, 1.32);

\draw[panel] (4.65, -0.3) rectangle (9.15, 2.95);
\node[paneltitle] at (6.90, -0.68) {2. Run adjacent gates};

\node[qnode]   (a0) at (5.20, 1.65) {$q_2$};
\node[qactive] (a1) at (6.33, 1.65) {$q_0$};
\node[qactive] (a2) at (7.47, 1.65) {$q_1$};
\node[qnode]   (a3) at (8.60, 1.65) {$q_3$};

\node[qidx, above=1pt of a0] {$p_0$};
\node[qidx, above=1pt of a1] {$p_1$};
\node[qidx, above=1pt of a2] {$p_2$};
\node[qidx, above=1pt of a3] {$p_3$};

\draw[thick, draw=black!50] (a0) -- (a1);
\draw[line width=2pt, draw=teal!75!black] (a1) -- (a2);
\draw[thick, draw=black!50] (a2) -- (a3);

\node[font=\scriptsize\bfseries, text=teal!75!black] (lbl-run) at (6.90, 2.55) {$g_1(q_0,q_1)$ runs};
\draw[-{Stealth[length=4pt]}, thin, draw=teal!75!black] (lbl-run.south) -- (6.90, 1.78);

\draw[thick, dashed, draw=red!70!black] (a0.south) to[bend right=24] (a3.south);
\node[font=\scriptsize, text=red!70!black] at (6.90, 0.18) {$g_2(q_2,q_3)$ not adjacent};

\draw[steparrow] (9.25, 1.32) -- (9.85, 1.32);

\draw[panel] (9.95, -0.3) rectangle (14.45, 2.95);
\node[paneltitle] at (12.20, -0.68) {3. Blocked $\rightarrow$ pick SWAP};

\node[font=\scriptsize, text=black!80] at (12.20, 2.55) {$F = \{g_2\}$: no gate on an edge};

\node[qswap] (b0) at (10.50, 1.65) {$q_2$};
\node[qswap] (b1) at (11.63, 1.65) {$q_0$};
\node[qnode] (b2) at (12.77, 1.65) {$q_1$};
\node[qnode] (b3) at (13.90, 1.65) {$q_3$};

\node[qidx, above=1pt of b0] {$p_0$};
\node[qidx, above=1pt of b1] {$p_1$};
\node[qidx, above=1pt of b2] {$p_2$};
\node[qidx, above=1pt of b3] {$p_3$};

\draw[thick, draw=black!50] (b0) -- (b1);
\draw[thick, draw=black!50] (b1) -- (b2);
\draw[thick, draw=black!50] (b2) -- (b3);

\draw[{Stealth[length=4.5pt]}-{Stealth[length=4.5pt]}, very thick, draw=orange!80!black]
    (b0.south) to[bend right=38] (b1.south);
\node[font=\scriptsize\bfseries, text=orange!80!black] at (11.06, 0.78) {SWAP$(p_0, p_1)$};

\node[font=\scriptsize, text=black!75, align=center] at (12.20, 0.18)
    {Moves $q_2$ closer to $q_3$ in steps; repeat};

\end{tikzpicture}%
}
}
\caption{Step-by-step qubit routing. (1)~Gates whose prerequisite gates have finished form the front layer $F$. (2)~Any gate in $F$ whose qubits sit on a coupling edge ($g_1$) runs immediately. (3)~Once no gate in $F$ sits on an edge ($g_2$), the router inserts a SWAP to bring its qubits closer and repeats.}
\label{fig:routing-step}
\end{figure*}

Starting from an initial \emph{layout} ($\pi$) that maps each logical qubit to a distinct physical qubit on the QPU, routing proceeds step by step (Fig.~\ref{fig:routing-step}). At any stage, the unexecuted two-qubit units for which the previous dependent gates have all finished form the \emph{front layer} $F$. Any gate in $F$ whose qubits are already adjacent runs immediately, and once no gate in $F$ sits on an edge, the router must pick a SWAP.

\subsection{Qiskit's SABRE routing and layout passes}
\label{sec:sabre}
SABRE~\cite{li2019sabre} takes a greedy approach with a short lookahead. When no gate in the front layer $F$ sits on a coupling edge, SABRE evaluates every candidate SWAP that touches at least one qubit in $F$, since any other move leaves the blocked pairs unchanged. For a candidate SWAP on physical qubits $p_a$ and $p_b$, it scores the resulting layout with
\begin{equation}
\text{Score} \;=\; \max\bigl(\text{decay}(p_a),\,\text{decay}(p_b)\bigr)\left(\frac{1}{|F|}\sum_{g\in F} h(g) \;+\; \alpha\,\frac{1}{|E_{\text{ext}}|}\sum_{g\in E_{\text{ext}}} h(g)\right),
\label{eq:sabre}
\end{equation}
where $h(g)$ is the shortest-path hop distance between the two qubits of the two-qubit gate $g$ on the coupling graph, $E_{\text{ext}}$ is an \emph{extended set} of upcoming gates, and $\alpha < 1$ limits how much those future gates can influence the current move.

The first sum moves blocked pairs in $F$ closer together. Only looking at $F$ is short-sighted, because a SWAP that helps the current front layer can push apart qubits that need to interact a few steps later. Including $E_{\text{ext}}$ nudges qubits closer towards their next interacting qubit, while keeping $\alpha < 1$ prevents future gates from stalling the front layer. Without a memory of recent moves, a greedy router can also bounce the same pair of qubits back and forth or pile consecutive SWAPs onto the same hot region of the chip, inflating circuit depth. Temporarily raising the decay weight $\text{decay}(p)$ whenever a physical qubit $p$ swaps breaks these loops and spreads SWAPs across the processor.

SABRE applies the lowest-scoring SWAP and repeats until the circuit finishes. Initial placement matters just as much, since a poor starting layout can force several SWAPs before the first layer even clears. Rather than building a separate layout solver, SABRE exploits the reversibility of quantum circuits (ignoring measurements and classical conditionals). Starting from a random placement, it routes the circuit forward so that the ending layout naturally clusters qubits that interact near the end of the computation. It then reverses the circuit and routes backwards from that ending layout, which pulls together qubits that interact near the beginning and gives the final forward pass a warm start tailored to the circuit's structure.

Even with a good starting placement, greedy search gets stuck in local minima and depends heavily on the initial random seed. Qiskit's Rust implementation, LightSABRE~\cite{zou2024lightsabre}, addresses both weaknesses. When too many SWAPs occur without executing a gate, it overrides the heuristic and routes the closest front-layer pair directly along a shortest path to force progress. It also runs multiple randomised trials in parallel and keeps the best result. LightSABRE cuts SWAP counts by $18.9\%$ over the original SABRE and is the default qubit router in Qiskit~\cite{javadi2024qiskit}. In this paper, all the benchmarks are against LightSABRE and wherever we mention SABRE henceforth, we mean LightSABRE. Qiskit also wraps SABRE in two subgraph-isomorphism passes based on the VF2++ algorithm~\cite{juttner2018vf2pp}. Before routing, \emph{VF2Layout} checks within a fixed step limit whether the circuit's qubit interaction graph embeds directly into the coupling graph, allowing it to run with zero SWAPs; on calibrated hardware, the pass selects the lowest-error match it finds. After routing, the mapped circuit's interaction graph is guaranteed to fit the chip, so \emph{VF2PostLayout} searches for alternative isomorphic placements on physical qubits to improve circuit fidelity.

\subsection{Other related compilers}
\label{sec:related-compilers}
Beyond SABRE, quantum compilers sit along a spectrum from exact search to fast heuristics. Exact solvers and layer-by-layer $A^*$ heuristics~\cite{zulehner2019astar} search systematically for minimal SWAP sequences on small chips, though their runtime grows quickly as the number of qubits increases. MQT QMAP~\cite{wille2023qmap} bridges this gap by pairing an exact mapper for small circuits with a fast heuristic mapper for larger ones. Among heuristic compilers, TKET~\cite{sivarajah2020tket} slices a circuit into parallel layers of two-qubit gates and routes one layer at a time~\cite{cowtan2019routing}, picking SWAPs that bring the active layer closer while weighing upcoming layers. It also incorporates hardware noise into its initial graph placement and uses BRIDGE gates to run two-qubit interactions across a shared neighbour without swapping. Earlier noise-adaptive compilers, such as Murali et al.~\cite{murali2019noise}, showed that steering placement and routing towards lower-error couplers and qubits improves circuit fidelity over hop-count mapping alone. Other work reduces routing cost by exploiting the algebraic structure of the circuit itself. Itoko et al.~\cite{itoko2020commutation} showed that commuting gates need not follow their written order, allowing a router to reorder gates on the fly and cut SWAP counts.

A growing line of work replaces hand-crafted heuristics with machine learning, particularly reinforcement learning (RL). Because routing is a sequence of moves with delayed rewards, it maps naturally onto a game in which an agent learns which SWAPs pay off several layers ahead. Pozzi et al.~\cite{pozzi2022rl} trained deep RL agents to schedule parallel SWAPs directly on small topologies, Sinha et al.~\cite{sinha2022gnn} paired graph neural networks (GNNs) with Monte Carlo tree search (MCTS) to guide lookahead on the coupling graph, and Kremer et al.~\cite{kremer2024rl} trained RL models for circuit synthesis and routing in Qiskit. A learned policy can capture multi-step patterns that simple distance formulas miss, though the trade-offs remain steep. Training is costly, policies are often tied to a fixed chip topology, and inference slows down compilation as circuits grow. A model trained on previous device calibration data does not translate well as calibration noise drifts each day.

\section{MINIONs}
\label{sec:method}

\subsection{Routing primitives}


\subsubsection{BRIDGE gate}
\label{sec:bridge}

\begin{figure*}[!htb]
\centering
\resizebox{0.9\textwidth}{!}{\begin{tikzpicture}[
    font=\small,
    panel/.style={
        draw=blue!30!black!40, fill=gray!4, rounded corners=6pt, thick
    },
    panelhead/.style={
        fill=blue!10!gray!18, rounded corners=5pt
    },
    headtext/.style={
        font=\footnotesize\bfseries, text=black!85, align=center
    },
    wire/.style={
        draw=black!65, semithick
    },
    qlabel/.style={
        font=\scriptsize, text=black!85
    },
    qswap/.style={
        font=\scriptsize\bfseries, text=orange!80!black
    },
    qkeep/.style={
        font=\scriptsize\bfseries, text=teal!75!black
    },
    chipnode/.style={
        circle, draw=black!70, fill=white, thick,
        minimum size=14pt, inner sep=0pt, font=\tiny\bfseries
    },
    pillwarn/.style={
        rectangle, rounded corners=4pt, draw=orange!75!black, fill=orange!10, semithick,
        font=\scriptsize, text=orange!80!black, align=center, inner sep=4.5pt
    },
    pillgood/.style={
        rectangle, rounded corners=4pt, draw=teal!75!black, fill=teal!10, semithick,
        font=\scriptsize, text=teal!75!black, align=center, inner sep=4.5pt
    },
    cnot/.style 2 args={#1, #2}
]

\newcommand{\drawcnot}[5]{%
    \draw[#4, #5, thick] (#1, #2) -- (#1, #3);
    \fill[#4] (#1, #2) circle (2.4pt);
    \draw[#4, thick, fill=white] (#1, #3) circle (5pt);
    \draw[#4, thick] (#1, #3) ++(-5pt, 0) -- ++(10pt, 0);
    \draw[#4, thick] (#1, #3) ++(0, -5pt) -- ++(0, 10pt);
}

\draw[panel] (0.0, 0.0) rectangle (3.8, 4.55);
\path[panelhead] (0.02, 3.93) rectangle (3.78, 4.53);
\draw[blue!30!black!40, thick] (0.0, 3.93) -- (3.8, 3.93);
\node[headtext] at (1.90, 4.23) {Goal: $\text{CNOT}(q_a, q_c)$};

\foreach \y/\lbl in {3.28/$q_a$, 2.48/$q_b$, 1.68/$q_c$}{
    \draw[wire] (0.85, \y) -- (3.00, \y);
    \node[qlabel] at (0.52, \y) {\lbl};
}

\drawcnot{1.92}{3.28}{1.68}{red!75!black}{dashed}
\node[font=\tiny\bfseries, text=red!75!black, fill=gray!4, inner sep=1.5pt]
    at (1.92, 2.10) {no coupler};

\node[chipnode] (g0) at (0.85, 0.50) {$q_a$};
\node[chipnode] (g1) at (1.92, 0.50) {$q_b$};
\node[chipnode] (g2) at (3.00, 0.50) {$q_c$};
\draw[black!65, thick] (g0) -- (g1) -- (g2);
\draw[red!70!black, semithick, dashed] (g0.north) to[bend left=22] (g2.north);
\node[font=\tiny, text=red!70!black] at (1.92, 1.15) {distance 2};

\draw[-{Stealth[length=5.5pt, width=4.5pt]}, very thick, draw=black!65]
    (3.92, 2.38) -- (4.42, 2.38);

\draw[panel] (4.55, 0.0) rectangle (10.15, 4.55);
\path[panelhead] (4.57, 3.93) rectangle (10.13, 4.53);
\draw[blue!30!black!40, thick] (4.55, 3.93) -- (10.15, 3.93);
\node[headtext] at (7.35, 4.23) {Standard: SWAP + CNOT (4 CNOT)};

\foreach \y/\lbl in {3.13/$q_a$, 2.38/$q_b$, 1.63/$q_c$}{
    \draw[wire] (5.25, \y) -- (9.40, \y);
    \node[qlabel] at (4.94, \y) {\lbl};
}

\begin{scope}[on background layer]
    \draw[draw=orange!75!black, fill=orange!8, dashed, rounded corners=4pt, semithick]
        (5.60, 2.06) rectangle (7.95, 3.45);
\end{scope}
\node[font=\tiny\bfseries, text=orange!80!black] at (6.78, 3.65) {SWAP (3 CNOT)};

\drawcnot{5.98}{3.13}{2.38}{orange!80!black}{solid}
\drawcnot{6.78}{2.38}{3.13}{orange!80!black}{solid}
\drawcnot{7.58}{3.13}{2.38}{orange!80!black}{solid}
\drawcnot{8.72}{2.38}{1.63}{teal!75!black}{solid}

\node[qswap]  at (9.74, 3.13) {$q_b$};
\node[qswap]  at (9.74, 2.38) {$q_a$};
\node[qlabel] at (9.74, 1.63) {$q_c$};

\node[pillwarn, minimum width=4.8cm] at (7.35, 0.62)
    {\textbf{Layout changed:} $q_a$ and $q_b$ swap places};

\node[circle, draw=gray!50, fill=white, semithick, font=\scriptsize\itshape,
      text=black!75, inner sep=2.5pt] at (10.50, 2.38) {or};

\draw[panel] (10.85, 0.0) rectangle (16.45, 4.55);
\path[panelhead] (10.87, 3.93) rectangle (16.43, 4.53);
\draw[blue!30!black!40, thick] (10.85, 3.93) -- (16.45, 3.93);
\node[headtext] at (13.65, 4.23) {BRIDGE gate (4 CNOT)};

\foreach \y/\lbl in {3.13/$q_a$, 2.38/$q_b$, 1.63/$q_c$}{
    \draw[wire] (11.55, \y) -- (15.70, \y);
    \node[qlabel] at (11.24, \y) {\lbl};
}

\begin{scope}[on background layer]
    \draw[draw=teal!70!black, fill=teal!6, dashed, rounded corners=4pt, semithick]
        (11.90, 1.30) rectangle (15.30, 3.45);
\end{scope}
\node[font=\tiny\bfseries, text=teal!75!black] at (13.60, 3.65) {4 alternating adjacent CNOT gates};

\drawcnot{12.28}{2.38}{1.63}{teal!75!black}{solid}
\drawcnot{13.16}{3.13}{2.38}{teal!75!black}{solid}
\drawcnot{14.04}{2.38}{1.63}{teal!75!black}{solid}
\drawcnot{14.92}{3.13}{2.38}{teal!75!black}{solid}

\node[qkeep] at (16.04, 3.13) {$q_a$};
\node[qkeep] at (16.04, 2.38) {$q_b$};
\node[qkeep] at (16.04, 1.63) {$q_c$};

\node[pillgood, minimum width=4.8cm] at (13.65, 0.62)
    {\textbf{Layout preserved:} $q_b$ returns to its state};

\end{tikzpicture}%
}
\caption{Executing a distance-$2$ $\mathrm{CNOT}(q_a, q_c)$ across a shared neighbouring qubit $q_b$ on a $3$-qubit line. Left: no coupler connects $q_a$ and $q_c$. Centre: standard routing inserts a $3$-CNOT SWAP followed by the target CNOT ($4$ CNOTs total), exchanging $q_a$ and $q_b$. Right: a BRIDGE gate performs the same interaction with $4$ alternating adjacent CNOTs while preserving the layout and returning $q_b$ to its original state.}
\label{fig:bridge-gate}
\end{figure*}
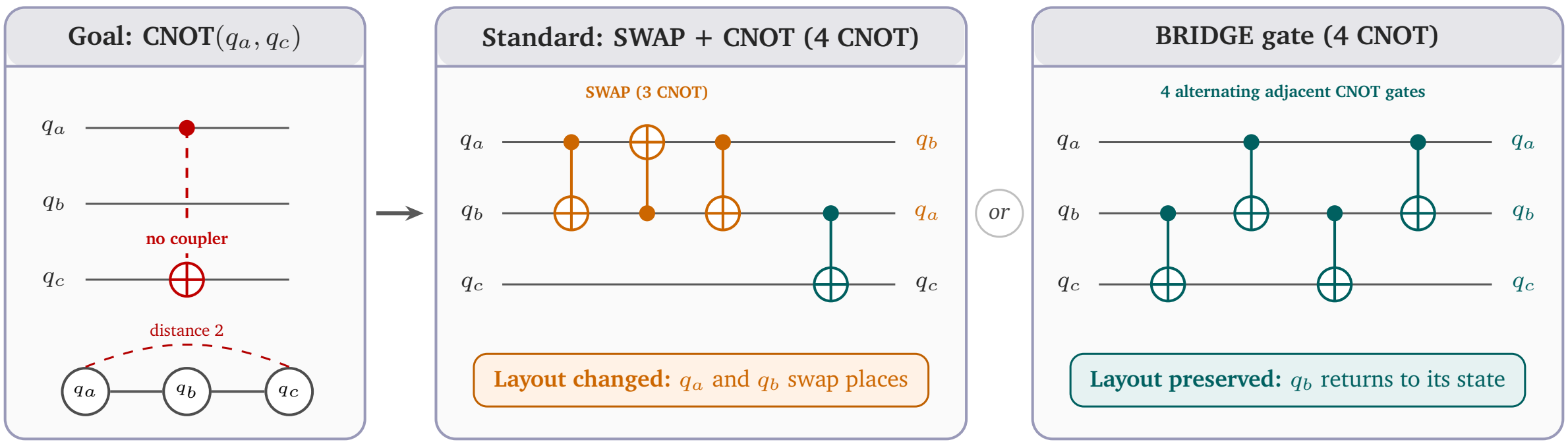

When two logical qubits $q_a$ and $q_c$ two hops apart need to execute a CNOT gate and share a neighbouring qubit $q_b$, a standard router inserts a SWAP on one of the two edges to bring $q_a$ and $q_c$ together and then applies the CNOT. That costs four two-qubit gates in total, three for the SWAP and one for the CNOT, and importantly rearranges the layout. A BRIDGE gate~\cite{itoko2020commutation} performs the same interaction without moving any qubits (Fig.~\ref{fig:bridge-gate}). This trick works for a CZ gate as well, as CZ differs from a CNOT only by single-qubit Hadamard gates on the target qubit. On gate count alone, a BRIDGE costs the same number of two-qubit gates (four); the difference is that a BRIDGE preserves the original qubit layout (which may already be favourable), whereas a SWAP rearranges it. In MINIONs, we treat BRIDGE as a candidate operation alongside SWAPs and let the beam search pick whichever option leaves the rest of the circuit better placed.

\subsubsection{Merging SWAPs}
\label{sec:swap-merge}

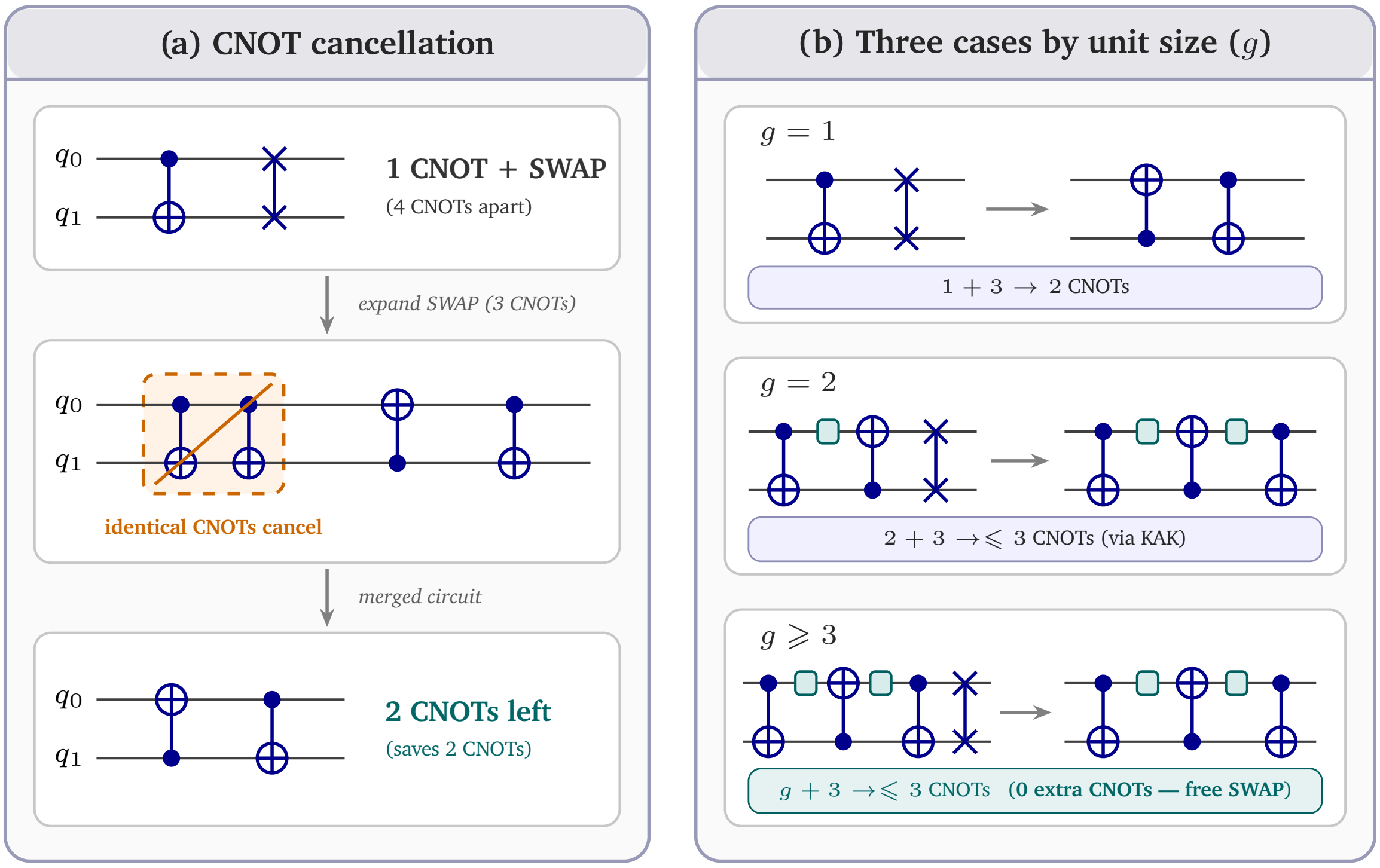
\begin{figure*}[!htb]
\centering
\resizebox{0.88\textwidth}{!}{\begin{tikzpicture}[
    font=\small,
    panel/.style={
        draw=blue!30!black!40, fill=gray!4, rounded corners=6pt, thick
    },
    panelhead/.style={
        fill=blue!10!gray!18, rounded corners=5pt
    },
    headtext/.style={
        font=\footnotesize\bfseries, text=black!85, align=center
    },
    card/.style={
        draw=black!22, fill=white, rounded corners=4pt, semithick
    },
    pillneutral/.style={
        rectangle, rounded corners=3pt, draw=blue!35!black!45, fill=blue!6,
        font=\tiny, text=black!85, align=center, inner sep=3pt
    },
    pillgood/.style={
        rectangle, rounded corners=3pt, draw=teal!75!black, fill=teal!10,
        font=\tiny, text=teal!80!black, align=center, inner sep=3pt
    },
    wire/.style={
        draw=black!75, semithick
    },
    gate/.style={
        draw=blue!55!black, thick
    },
    gatefill/.style={
        fill=blue!55!black
    },
    steparrow/.style={
        -{Stealth[length=4.5pt, width=3.5pt]}, thick, draw=black!50
    },
    cnotd/.pic={
        \draw[gate] (0,0) -- (0,-0.50);
        \fill[gatefill] (0,0) circle (2.1pt);
        \draw[gate, fill=white] (0,-0.50) circle (3.6pt);
        \draw[gate] (0,-0.50) ++(-3.6pt,0) -- ++(7.2pt,0);
        \draw[gate] (0,-0.50) ++(0,-3.6pt) -- ++(0,7.2pt);
    },
    cnotu/.pic={
        \draw[gate] (0,0) -- (0,-0.50);
        \fill[gatefill] (0,-0.50) circle (2.1pt);
        \draw[gate, fill=white] (0,0) circle (3.6pt);
        \draw[gate] (0,0) ++(-3.6pt,0) -- ++(7.2pt,0);
        \draw[gate] (0,0) ++(0,-3.6pt) -- ++(0,7.2pt);
    },
    swapg/.pic={
        \draw[gate] (0,0) -- (0,-0.50);
        \draw[gate] (0,0) ++(-2.8pt,-2.8pt) -- ++(5.6pt,5.6pt)
                    (0,0) ++(-2.8pt,2.8pt) -- ++(5.6pt,-5.6pt);
        \draw[gate] (0,-0.50) ++(-2.8pt,-2.8pt) -- ++(5.6pt,5.6pt)
                    (0,-0.50) ++(-2.8pt,2.8pt) -- ++(5.6pt,-5.6pt);
    },
    sqg/.pic={
        \draw[draw=teal!75!black, fill=teal!15, semithick, rounded corners=1.2pt]
            (-0.09,-0.10) rectangle (0.09,0.10);
    }
]

\draw[panel] (0.0, 0.0) rectangle (5.5, 7.30);
\path[panelhead] (0.02, 6.68) rectangle (5.48, 7.28);
\draw[blue!30!black!40, thick] (0.0, 6.68) -- (5.5, 6.68);
\node[headtext] at (2.75, 6.98) {(a) CNOT cancellation};

\draw[card] (0.25, 5.05) rectangle (5.25, 6.45);
\node[font=\scriptsize] at (0.55, 6.00) {$q_0$};
\node[font=\scriptsize] at (0.55, 5.50) {$q_1$};
\draw[wire] (0.78, 6.00) -- (2.90, 6.00);
\draw[wire] (0.78, 5.50) -- (2.90, 5.50);
\pic at (1.40, 6.00) {cnotd};
\pic at (2.30, 6.00) {swapg};
\node[font=\scriptsize, align=left, anchor=west, text=black!80] at (3.12, 5.75)
    {\textbf{1 CNOT + SWAP}\\{\tiny (4 CNOTs apart)}};

\draw[steparrow] (2.75, 5.00) -- (2.75, 4.50)
    node[midway, right=4pt, font=\tiny\itshape, text=black!65] {expand SWAP (3 CNOTs)};

\draw[card] (0.25, 2.55) rectangle (5.25, 4.45);
\draw[draw=orange!80!black, fill=orange!10, dashed, thick, rounded corners=3pt]
    (1.18, 3.14) rectangle (2.38, 4.16);
\node[font=\scriptsize] at (0.55, 3.90) {$q_0$};
\node[font=\scriptsize] at (0.55, 3.40) {$q_1$};
\draw[wire] (0.78, 3.90) -- (5.00, 3.90);
\draw[wire] (0.78, 3.40) -- (5.00, 3.40);
\pic at (1.50, 3.90) {cnotd};
\pic at (2.08, 3.90) {cnotd};
\pic at (3.35, 3.90) {cnotu};
\pic at (4.35, 3.90) {cnotd};
\draw[orange!80!black, thick] (1.28, 3.22) -- (2.28, 4.08);
\node[font=\tiny\bfseries, text=orange!80!black] at (1.78, 2.86)
    {identical CNOTs cancel};

\draw[steparrow] (2.75, 2.50) -- (2.75, 2.00)
    node[midway, right=4pt, font=\tiny\itshape, text=black!65] {merged circuit};

\draw[card] (0.25, 0.30) rectangle (5.25, 1.95);
\node[font=\scriptsize] at (0.55, 1.38) {$q_0$};
\node[font=\scriptsize] at (0.55, 0.88) {$q_1$};
\draw[wire] (0.78, 1.38) -- (2.90, 1.38);
\draw[wire] (0.78, 0.88) -- (2.90, 0.88);
\pic at (1.42, 1.38) {cnotu};
\pic at (2.28, 1.38) {cnotd};
\node[font=\scriptsize, align=left, anchor=west, text=teal!80!black] at (3.12, 1.13)
    {\textbf{2 CNOTs left}\\{\tiny (saves 2 CNOTs)}};

\draw[panel] (5.9, 0.0) rectangle (11.7, 7.30);
\path[panelhead] (5.92, 6.68) rectangle (11.68, 7.28);
\draw[blue!30!black!40, thick] (5.9, 6.68) -- (11.7, 6.68);
\node[headtext] at (8.80, 6.98) {(b) Three cases by unit size ($g$)};

\draw[card] (6.15, 4.60) rectangle (11.45, 6.45);
\node[font=\scriptsize\bfseries, anchor=west, text=black!85] at (6.32, 6.22) {$g = 1$};
\draw[wire] (6.50, 5.82) -- (8.20, 5.82);
\draw[wire] (6.50, 5.32) -- (8.20, 5.32);
\pic at (7.00, 5.82) {cnotd};
\pic at (7.70, 5.82) {swapg};
\draw[steparrow] (8.38, 5.57) -- (8.92, 5.57);
\draw[wire] (9.10, 5.82) -- (11.10, 5.82);
\draw[wire] (9.10, 5.32) -- (11.10, 5.32);
\pic at (9.75, 5.82) {cnotu};
\pic at (10.45, 5.82) {cnotd};
\node[pillneutral, minimum width=4.90cm] at (8.80, 4.90)
    {$1 + 3 \to 2$ CNOTs};

\draw[card] (6.15, 2.45) rectangle (11.45, 4.30);
\node[font=\scriptsize\bfseries, anchor=west, text=black!85] at (6.32, 4.07) {$g = 2$};
\draw[wire] (6.35, 3.67) -- (8.30, 3.67);
\draw[wire] (6.35, 3.17) -- (8.30, 3.17);
\pic at (6.65, 3.67) {cnotd};
\pic at (7.03, 3.67) {sqg};
\pic at (7.41, 3.67) {cnotu};
\pic at (7.95, 3.67) {swapg};
\draw[steparrow] (8.42, 3.42) -- (8.92, 3.42);
\draw[wire] (9.05, 3.67) -- (11.20, 3.67);
\draw[wire] (9.05, 3.17) -- (11.20, 3.17);
\pic at (9.38, 3.67) {cnotd};
\pic at (9.76, 3.67) {sqg};
\pic at (10.14, 3.67) {cnotu};
\pic at (10.52, 3.67) {sqg};
\pic at (10.90, 3.67) {cnotd};
\node[pillneutral, minimum width=4.90cm] at (8.80, 2.75)
    {$2 + 3 \to \leqslant 3$ CNOTs (via KAK)};

\draw[card] (6.15, 0.30) rectangle (11.45, 2.15);
\node[font=\scriptsize\bfseries, anchor=west, text=black!85] at (6.32, 1.92) {$g \geqslant 3$};
\draw[wire] (6.30, 1.52) -- (8.42, 1.52);
\draw[wire] (6.30, 1.02) -- (8.42, 1.02);
\pic at (6.52, 1.52) {cnotd};
\pic at (6.84, 1.52) {sqg};
\pic at (7.16, 1.52) {cnotu};
\pic at (7.48, 1.52) {sqg};
\pic at (7.80, 1.52) {cnotd};
\pic at (8.20, 1.52) {swapg};
\draw[steparrow] (8.50, 1.27) -- (8.94, 1.27);
\draw[wire] (9.05, 1.52) -- (11.20, 1.52);
\draw[wire] (9.05, 1.02) -- (11.20, 1.02);
\pic at (9.38, 1.52) {cnotd};
\pic at (9.76, 1.52) {sqg};
\pic at (10.14, 1.52) {cnotu};
\pic at (10.52, 1.52) {sqg};
\pic at (10.90, 1.52) {cnotd};
\node[pillgood, minimum width=4.90cm] at (8.80, 0.60)
    {$g + 3 \to \leqslant 3$ CNOTs \;\;(\textbf{0 extra CNOTs --- free SWAP})};

\end{tikzpicture}}
\caption{Merging SWAPs with adjacent two-qubit gates. (a)~Expanding a SWAP next to a CNOT with matching orientation cancels two identical adjacent CNOTs (orange dashed box), leaving $2$ CNOTs. (b)~Merging a SWAP with a unit of $g$ two-qubit gates (shaded boxes denote intervening single-qubit gates): $g=1$ leaves $2$ CNOTs, while KAK decomposition bounds $g=2$ and $g\geqslant 3$ to at most $3$ CNOTs, making the SWAP free for $g\geqslant 3$.}
\label{fig:swap-merge}
\end{figure*}

A SWAP can be written in two equivalent ways: starting with a CNOT from $p_1 \to p_2$, or starting with a CNOT from $p_2 \to p_1$. Choosing the orientation whose first CNOT matches an adjacent gate cancels two CNOTs (Fig.~\ref{fig:swap-merge}a). The same merging applies to CZ and echoed cross-resonance (ECR) gates, and extends via KAK decomposition~\cite{tucci2005introductioncartanskakdecomposition}, which merges consecutive gates on the same two qubits into a single block requiring at most three CNOTs (Fig.~\ref{fig:swap-merge}b).

\subsection{The MINIONs algorithm}

\begin{figure*}[!htb]
\centering
\resizebox{\textwidth}{!}{\begin{tikzpicture}[
    font=\small,
    colhead/.style={
        font=\footnotesize\bfseries, text=black!80, align=center
    },
    startnode/.style={
        rectangle, rounded corners=5pt, draw=blue!55!black, fill=blue!8, thick,
        minimum width=2.0cm, minimum height=0.82cm, font=\scriptsize, align=center
    },
    keepnode/.style={
        rectangle, rounded corners=5pt, draw=teal!75!black, fill=teal!10, thick,
        minimum width=2.15cm, minimum height=0.78cm, font=\scriptsize, align=center
    },
    winnode/.style={
        rectangle, rounded corners=5pt, draw=teal!80!black, fill=teal!20, very thick,
        minimum width=2.45cm, minimum height=0.80cm, font=\scriptsize, align=center
    },
    mergenode/.style={
        rectangle, rounded corners=5pt, draw=blue!65!black, fill=blue!12, thick,
        minimum width=2.45cm, minimum height=0.80cm, font=\scriptsize, align=center
    },
    dropnode/.style={
        rectangle, rounded corners=5pt, draw=red!55!black!70, fill=red!5, dashed, semithick,
        minimum width=2.15cm, minimum height=0.75cm, font=\scriptsize,
        text=black!55, align=center
    },
    beambox/.style={
        draw=teal!65!black, fill=teal!4, dashed, rounded corners=6pt, thick
    },
    winarrow/.style={
        -{Stealth[length=5.5pt, width=4.5pt]}, very thick, draw=teal!80!black
    },
    livearrow/.style={
        -{Stealth[length=4.5pt, width=3.5pt]}, thick, draw=black!65
    },
    droparrow/.style={
        -{Stealth[length=4.5pt, width=3.5pt]}, semithick, dashed, draw=black!35
    },
    movelabel/.style={
        font=\tiny\bfseries, inner sep=1.5pt, fill=white
    }
]

\begin{scope}[on background layer]
    \draw[gray!28, thin, dashed] (2.35, 0.00) -- (2.35, 4.65);
    \draw[gray!28, thin, dashed] (6.45, 0.00) -- (6.45, 4.65);
    \draw[gray!28, thin, dashed] (11.10, 0.00) -- (11.10, 4.65);

    \draw[beambox] (3.12, 1.80) rectangle (5.78, 4.24);
    \draw[beambox] (7.42, 0.90) rectangle (10.38, 3.36);
\end{scope}

\node[font=\scriptsize\bfseries, text=teal!75!black] at (4.45, 4.46) {Active beam};
\node[font=\scriptsize\bfseries, text=teal!75!black] at (8.90, 0.66) {Next beam};

\node[colhead] at (0.80, -0.35) {Start};
\node[colhead] at (4.45, -0.35) {Step 1: branch out};
\node[colhead] at (8.90, -0.35) {Step 2: compare fairly \& merge};
\node[colhead] at (12.85, -0.35) {Finish};

\node[startnode] (root) at (0.80, 2.35) {\textbf{Starting layout}\\[-1pt]\tiny run adjacent gates};

\node[keepnode] (a1) at (4.45, 3.68) {\textbf{Path A}\\[-1pt]\tiny looks best now};
\node[font=\tiny\itshape, text=orange!80!black] at (4.45, 3.16) {(greedy choice)};

\node[keepnode] (a2) at (4.45, 2.35) {\textbf{Path B}\\[-1pt]\tiny second best};
\node[dropnode] (a3) at (4.45, 0.85) {Path C\\[-1pt]\tiny too costly (dropped)};

\draw[livearrow] (root.east) -- (a1.west)
    node[movelabel, pos=0.52, above=2pt, text=orange!80!black] {SWAP};
\draw[winarrow]  (root.east) -- (a2.west)
    node[movelabel, pos=0.50, above=2pt, text=teal!75!black] {BRIDGE};
\draw[droparrow] (root.east) -- (a3.west)
    node[movelabel, pos=0.52, below=2pt, text=black!45] {SWAP};

\node[dropnode, minimum width=2.45cm] (b1) at (8.90, 4.15) {Path A1\\[-1pt]\tiny hits bottleneck (dropped)};
\node[mergenode] (b2) at (8.90, 2.80) {\textbf{Merged path}\\[-1pt]\tiny same state $\rightarrow$ keep cheaper};
\node[winnode]   (b3) at (8.90, 1.45) {\textbf{Path B2}\\[-1pt]\tiny pulls ahead};

\draw[droparrow] (a1.east) -- (b1.west)
    node[movelabel, pos=0.48, above=2pt, text=black!45] {SWAP};
\draw[livearrow] (a1.east) -- (b2.west)
    node[movelabel, pos=0.45, above=2pt, text=orange!80!black] {SWAP};
\draw[livearrow] (a2.east) -- (b2.west)
    node[movelabel, pos=0.45, below=2pt, text=orange!80!black] {SWAP};
\draw[winarrow]  (a2.east) -- (b3.west)
    node[movelabel, pos=0.48, below=2pt, text=teal!80!black] {SWAP};

\node[font=\tiny\itshape, text=black!65, align=center] at (8.90, 0.22)
    {All paths judged on the same upcoming gates};

\node[winnode, minimum width=2.15cm] (end) at (12.85, 2.12) {\textbf{Final circuit}\\[-1pt]\tiny lowest-cost path};

\draw[livearrow, dotted] (b2.east) -- (end.west);
\draw[winarrow, dashed]  (b3.east) -- (end.west);
\node[font=\small\bfseries, text=black!60, fill=white, inner sep=1pt] at (11.10, 2.12) {$\cdots$};
\node[font=\tiny\itshape, text=black!65, align=center] at (12.85, 1.25) {Repeat until all\\gates are routed};

\end{tikzpicture}%
}
\caption{Intuition behind beam-search routing in MINIONs. Instead of committing to the single move that looks best right now (Path~A), the router keeps a small beam of promising paths alive, tries SWAP and BRIDGE moves from each, and scores all candidates against the same upcoming gates. Weak branches are dropped early, identical states reached via different trajectories merge into a single cheaper path, and a branch that looked second-best at Step~$1$ (Path~B) can take the lead later.}
\label{fig:MINIONs-router}
\end{figure*}
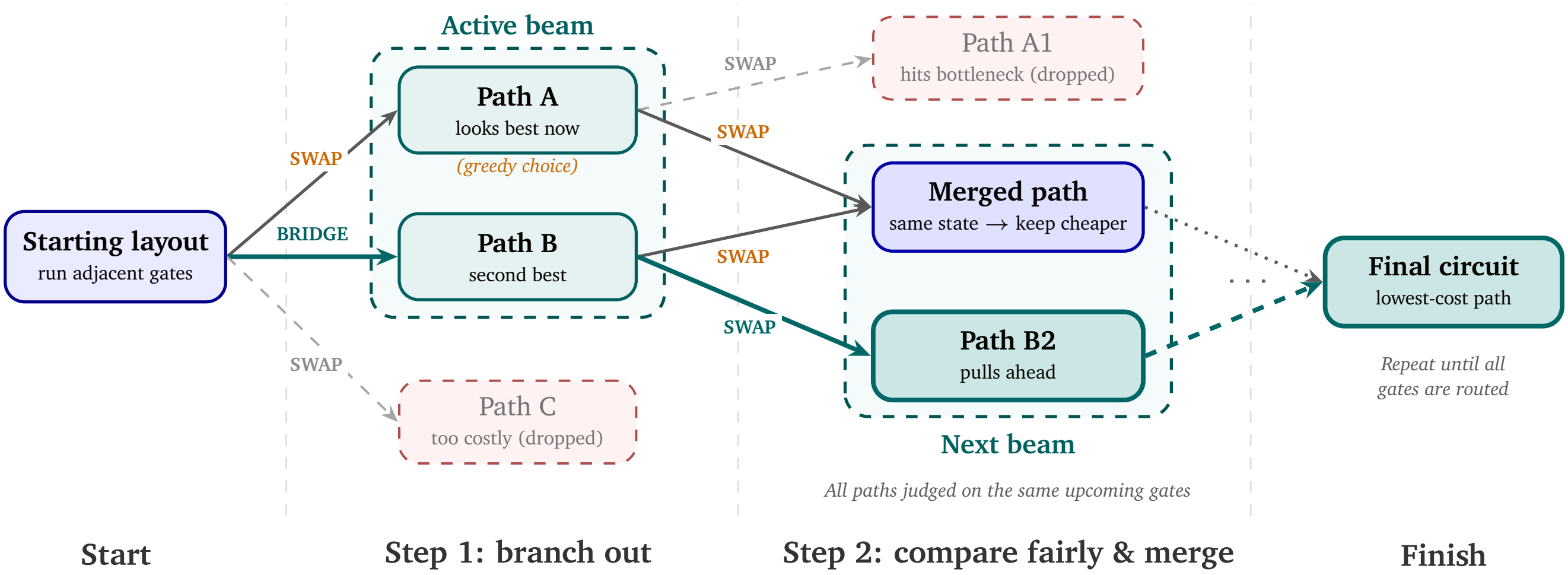

MINIONs is based on beam search, tracking a beam of up to $B$ partial routes (or branches) in parallel from an initial layout $\pi_0$ (Fig.~\ref{fig:MINIONs-router} and Algorithm~\ref{alg:router}). Each branch first runs every two-qubit gate (or routing unit) whose qubits already share an edge. Once the beam is stuck, each unfinished branch proposes SWAPs or BRIDGEs touching the qubits of its blocked units. Inverting the immediately preceding SWAP is forbidden so a branch cannot undo its last move. Before routing starts, we precompute a table of minimum pairwise routing costs ($\meet$) between every pair of physical qubits $(p_i, p_j)$ on the coupling graph. When coupler errors are ignored, this reduces to the hop distance minus $1$, i.e., $h(p_i, p_j) - 1$.

\subsubsection{Scoring the branches}
To make one iteration of Algorithm~\ref{alg:router} concrete, let us consider an illustrative beam of width $B = 2$ with $k = 2$ moves expanded per branch and pruning tolerance $\tau = 0.25$. After executing all adjacent two-qubit gates (or routing units) $u_i$, the beam may hold two branches at slightly different points in the circuit:
\begin{itemize}
    \item branch $b_1$ has finished $\{u_1, u_2\}$ (with $\{u_3, u_4, u_5\}$ still pending)
    \item branch $b_2$ has finished $\{u_1\}$ (with $\{u_2, u_3, u_4, u_5\}$ pending).
\end{itemize}
To build the shared lookahead window $W$, the router takes the union of pending units across both branches, here $\{u_2, u_3, u_4, u_5\}$, and orders them according to the directed acyclic graph (DAG) of the quantum circuit. Each branch then lists its legal moves, namely every SWAP or BRIDGE touching a qubit in one of its blocked units (skipping the SWAP that created the branch). If $b_1$ has six legal moves, scoring all six against a long list of upcoming gates would be slow, especially when the beam holds many branches. Instead, $b_1$ runs a cheap local check on each move and ranks them from lowest to highest local score, keeping only its $k = 2$ lowest-scoring children, $c_1$ and $c_2$. Branch $b_2$ does the same to produce $c_3$ and $c_4$, forming the candidate pool $\mathcal{C} = \{c_1, c_2, c_3, c_4\}$.

The next step solves a subtle fairness problem. By this point, $c_1$ and $c_2$ have already finished unit $u_2$, while $c_3$ and $c_4$ have not. That means $c_1$ has probably spent more SWAP cost so far, whereas $c_3$ looks cheaper on paper only because it still has $u_2$ ahead of it. Comparing them by cost spent so far would unfairly reward the branch that did less work, while comparing them only on remaining cost would ignore how many SWAPs each branch already used. To score all candidates fairly, the router evaluates each candidate against the same checklist $W = [u_2, u_3, u_4, u_5]$ by adding the cost already spent to the weighted routing cost of whichever units in $W$ remain pending for that candidate. This is similar to the idea of $A^*$ search~\cite{hart1968astar}.
\begin{itemize}
    \item For $c_1$ (already finished $u_2$): Suppose it has spent a cost of $6$ so far; because $u_2$ is already executed in $c_1$, it adds $0$ to the cost. If the weighted routing costs of $u_3, u_4, u_5$ under $c_1$'s layout sum to $4$, its global score is $S(c_1) = 6 + 0 + 4 = 10$.
    \item For $c_3$ (still needs to run $u_2$): Suppose it has spent a cost of only $3$ so far; the unexecuted $u_2$ adds its current cost (say $4$), and $u_3, u_4, u_5$ add $4$. Its global score is $S(c_3) = 3 + 4 + 4 = 11$.
\end{itemize}
Now $10$ and $11$ measure the same finished routing job, so the router can rank $c_1, c_2, c_3$, and $c_4$ directly against one another without bias. If the best score in the pool is $s^\star = 10$, then with $\tau = 0.25$ the pruning cutoff is $s^\star + \tau|s^\star| = 12.5$, so a candidate like $c_4$ ($15 > 12.5$) is dropped immediately, leaving $\{c_1, c_2, c_3\}$.

\subsubsection{Catching duplicate states}
Two branches often take different sequences of SWAPs yet end up in the same state, i.e., the same logical qubits sitting on the same physical sites and the same routing units completed. Keeping both candidate branches would be redundant, and comparing full layouts and remaining routing unit lists across every pair of candidates is slow. The router therefore compresses each branch's entire state into a single $64$-bit integer, called a Zobrist hash. Before routing starts, the router fills two tables with random $64$-bit integers, assigning a unique random ID to every possible fact about a state:
\begin{itemize}
    \item $Z_{\text{layout}}[q, p]$ is the random ID for logical qubit $q$ sitting at physical site $p$.
    \item $Z_{\text{executed}}[u]$ is the random ID indicating that routing unit $u$ has been executed.
\end{itemize}
A branch's hash $Z$ is the bitwise XOR ($\oplus$) of the IDs for all facts that are currently true in that branch. XOR is useful here because order does not matter ($A \oplus B = B \oplus A$), and any number XORed with itself cancels out to zero ($A \oplus A = 0$). The self-cancelling property makes updates instant. Suppose a SWAP exchanges $q_a$ (on $p_1$) and $q_b$ (on $p_2$). Instead of rebuilding $Z$ from scratch over every qubit on the QPU, Equation~\eqref{eq:zobrist} erases the two old placements by XORing them out ($Z_{\text{layout}}[q_a, p_1]$ and $Z_{\text{layout}}[q_b, p_2]$) and adds the two new placements by XORing them in ($Z_{\text{layout}}[q_a, p_2]$ and $Z_{\text{layout}}[q_b, p_1]$). Whenever a unit $u$ runs, the router simply XORs in $Z_{\text{executed}}[u]$:
\begin{equation}
Z' \;=\; Z \oplus Z_{\text{layout}}[q_a, p_1] \oplus Z_{\text{layout}}[q_b, p_2] \oplus Z_{\text{layout}}[q_a, p_2] \oplus Z_{\text{layout}}[q_b, p_1].
\label{eq:zobrist}
\end{equation}

Putting all surviving candidates into a hash map keyed by $Z$ spots duplicates in constant time. If two surviving candidates, say $c_2$ (score $12.0$) and $c_3$ (score $11.0$), land in the same bucket after reaching the same layout and executed unit set via different paths, the router discards the more expensive one ($c_2$) and keeps $c_3$. Once duplicates are removed, the router sorts the remaining unique candidates ($\{c_1, c_3\}$) by their global score $S(c)$ and keeps the top $B = 2$ as the next beam $\mathcal{B}$.

\begin{algorithm*}[!htb]
\caption{Beam-search routing in MINIONs (beam width $B$, $k$ moves tried per branch, and pruning tolerance $\tau$).}
\label{alg:router}
\begin{algorithmic}[1]
\Require QPU coupling graph; initial layout $\pi_0$; routing units; precomputed pairwise routing cost
\State $\mathcal{B} \gets \{\text{layout } \pi_0, \text{ no executed two-qubit gates or units, cost } 0\}$
\While{any branch in $\mathcal{B}$ has remaining two-qubit gates}
  \For{each branch $b\in\mathcal{B}$}
    \State execute every two-qubit gate (or unit) of $b$ whose qubits are adjacent; repeat until blocked
  \EndFor
  \State $W \gets$ shared lookahead window of pending routing units across all branches
  \State $\mathcal{C} \gets \emptyset$
  \For{each unfinished branch $b\in\mathcal{B}$}
    \State moves $\gets$ SWAPs touching a qubit in a blocked two-qubit gate of $b$,
    \Statex \hspace{\algorithmicindent}\hspace{\algorithmicindent} plus BRIDGEs for ready single-gate units two hops apart
    \State add to $\mathcal{C}$ the $k$ children of $b$ with the lowest \emph{local} score
  \EndFor
  \State compute the \emph{global} score $S(c)$ for every child $c\in\mathcal{C}$ over the shared window $W$
  \State $s^\star \gets \min_{c\in\mathcal{C}} S(c)$; discard children with $S(c) > s^\star + \tau|s^\star|$
  \State merge children in the same state (via Zobrist hash), keeping the cheaper one; set $\mathcal{B}$ to the $B$ best
  \State for any branch with no unit executed in $12$ SWAPs, move its closest ready pair along a shortest path
\EndWhile
\State \Return the branch with the lowest cost
\end{algorithmic}
\end{algorithm*}

\subsection{Measuring routing cost}
\label{sec:meet}

Suppose a useful SWAP on a noisy coupler edge costs $c(e_{\text{poor}}) = 40$ and brings two qubits $1$ hop closer ($\Delta D = -1$), giving $\Delta\,\text{Score} = 40 - 1 = 39$. Meanwhile, a completely useless SWAP on a clean coupler edge costs $c(e_{\text{good}}) = 1$ and changes distance by $0$, giving $\Delta\,\text{Score} = 1 + 0 = 1$. Because $1 < 39$, the router prefers making the useless move rather than crossing the noisy edge. In our early router prototype, on IBM Boston, which has five couplers over $40$ times noisier than the median, the router kept dodging bad edges by making and undoing useless SWAPs, burning $\approx 2{,}500$ SWAPs on a $25$-qubit circuit. To stop that mismatch, both routing cost and remaining distance need to use the exact same units. The router assigns each edge $e$ a normalised cost:
\begin{equation}
c(e) \;=\; \frac{\ln(1 - \varepsilon_e)}{\ln(1 - \varepsilon_{\mathrm{med}})},
\label{eq:edge-cost}
\end{equation}
where $1 - \varepsilon_e$ is the probability that a two-qubit gate on coupler edge $e$ succeeds without error. Because success probabilities multiply across a circuit, taking the logarithm turns multiplication into addition, making it numerically stable. Dividing by the median log-fidelity normalises the scale so a median edge costs $1$. Since a SWAP decomposes into three two-qubit gates, a single two-qubit gate on edge $e$ costs $c(e)/3$. Any completed routing has to run all gates once regardless, so charging the full $c(e)/3$ would just add a constant baseline. Instead, the router charges only the excess over a median coupler, $c(e)/3 - 1/3$, giving a slight discount on cleaner-than-median edges and a penalty on noisy ones.

Two qubits sitting at physical sites $p$ and $q$ only need to land on opposite ends of some shared coupler edge $(a, b)$. Equation~\eqref{eq:meet} finds the cheapest total plan over every edge $(a, b)$ on a QPU coupling graph:
\begin{itemize}
    \item Move the first qubit from $p$ to $a$ along the cheapest SWAP path, costing $M(p, a)$.
    \item Move the second qubit from $q$ to $b$ along the cheapest SWAP path, costing $M(q, b)$.
    \item Run all $g$ gates of the routing unit on edge $(a, b)$, costing $g(c(a,b)/3 - 1/3)$.
\end{itemize}
If $p$ and $q$ are already adjacent, no routing is needed, and the cost is just the excess gate cost $g(c(p,q)/3 - 1/3)$ on their shared coupler edge. The \emph{routing cost} is the cheapest over all coupler edges:
\begin{equation}
\meet_g(p,q) \;=\; \min_{(a,b)\in E}\Big[\, M(p,a) + M(q,b) + g\Big(\frac{c(a,b)}{3}-\frac13\Big) \Big].
\label{eq:meet}
\end{equation}
For each $p$, we precompute $\meet_g(p,q)$ across all $q$ via multi-source Dijkstra. On uniform chips, $\meet_g(p,q) = h(p,q) - 1$, where $h$ is hop distance. This gives a consistent heuristic in the sense of $A^*$ search~\cite{hart1968astar}.

\subsection{Local and global scoring}
\label{sec:loop}
At each round, a single shared lookahead window $W$ is built from pending two-qubit units across all branches, where any unit already finished by a branch contributes zero. The window scales with circuit size. The first $4$ pending units in $W$ receive full weight ($w_u = 1$). After those $4$, the router includes $\lceil 0.1 \times \text{total units}\rceil$ additional units (clamped between $20$ and $200$) starting at weight $0.5$ and decaying by $10\%$ at each position ($0.5, 0.45, 0.405, \dots$). This gives nearby gates a higher weight while still letting the router see far enough ahead on large circuits.

\paragraph{Local score.}
To pick $k = 3$ candidate moves within one branch, a branch compares only among its own legal moves. For example, assume a uniform chip where each SWAP costs $1.0$ and $\meet = \text{hops} - 1$. Suppose branch $b$ tests $\text{SWAP}(p_1, p_2)$ and that SWAP affects only three units in $W$:
\begin{itemize}
    \item Ready unit $u_1 = (q_a, q_c)$, weight $1.0$: moves $1$ hop closer ($\meet$ drops from $2$ to $1$, so $\Delta \meet = -1$).
    \item Future unit $u_2 = (q_a, q_d)$, weight $0.5$: moves $1$ hop farther ($\meet$ rises from $1$ to $2$, so $\Delta \meet = +1$).
    \item Ready unit $u_3 = (q_b, q_e)$, weight $1.0$: moves $1$ hop closer ($\meet$ drops from $3$ to $2$, so $\Delta \meet = -1$).
\end{itemize}
This gives a local score of
\begin{align*}
\text{local}(\text{SWAP}) \;=\; \underbrace{1.0}_{\text{move cost}} \;+\; 1.0(-1) \;+\; 0.5(+1) \;+\; 1.0(-1) \;=\; -0.5.    
\end{align*}
A negative number here means this single SWAP helps two gates at once, saving more weighted distance than it costs. Branch $b$ computes this score for every legal SWAP and BRIDGE, then sorts the moves from lowest to highest, and sends only its top $k = 3$ children for the global scoring.

\paragraph{Global score.}
To decide which branches after local scoring survive across the beam, every candidate branch is evaluated with
\begin{equation}
S(b) \;=\; \mathrm{cost}(b) \;+\; \sum_{u\in W,\; u \text{ pending in } b} w_u\, \meet_{g_u}\big(\pi_b(u_1),\, \pi_b(u_2)\big) \;+\; \lambda\, \widehat{T}(b),
\label{eq:global}
\end{equation}
where $g_u$ is the number of two-qubit gates in unit $u$, $\pi_b(u_1)$ and $\pi_b(u_2)$ are the physical locations of unit $u$'s qubits in branch $b$, and $\widehat{T}(b)$ is the depth penalty. By default $\lambda=0$, so MINIONs optimises purely for SWAP count or total gate error, but optionally a depth penalty $\widehat{T}(b)$ can be applied. To estimate how deep the finished circuit will be, each branch tracks the earliest layer $r_u$ in the DAG at which both qubits of a pending two-qubit gate (or unit) $u$ are free, then takes the longest remaining path:
\begin{align*}
\widehat{T}(b) \;=\; \max\!\Big(T_b,\; \max_u \big[\, r_u + 3\lceil(h_u - 1)/2\rceil + t_u \,\big]\Big).
\end{align*}
Here $T_b$ is the circuit depth already built by branch $b$, and $h_u - 1$ is the number of SWAPs needed to bring the two qubits of $u$ onto a shared edge. Because both qubits can move towards each other at the same time, they need only $\lceil(h_u - 1)/2\rceil$ parallel SWAP steps, and each SWAP takes $3$ two-qubit gate layers. For example, qubits $h_u = 3$ hops apart need $2$ SWAPs, which can run simultaneously in $3\lceil 2/2 \rceil = 3$ layers. The remaining term $t_u$ is the length of the longest chain of dependent units waiting behind $u$. Because $\widehat{T}(b)$ depends only on the longest path, SWAPs inserted into idle gaps on qubits do not increase the estimate.

\subsection{Commutation-aware routing}
\label{sec:comm}

\subsubsection{Gates}

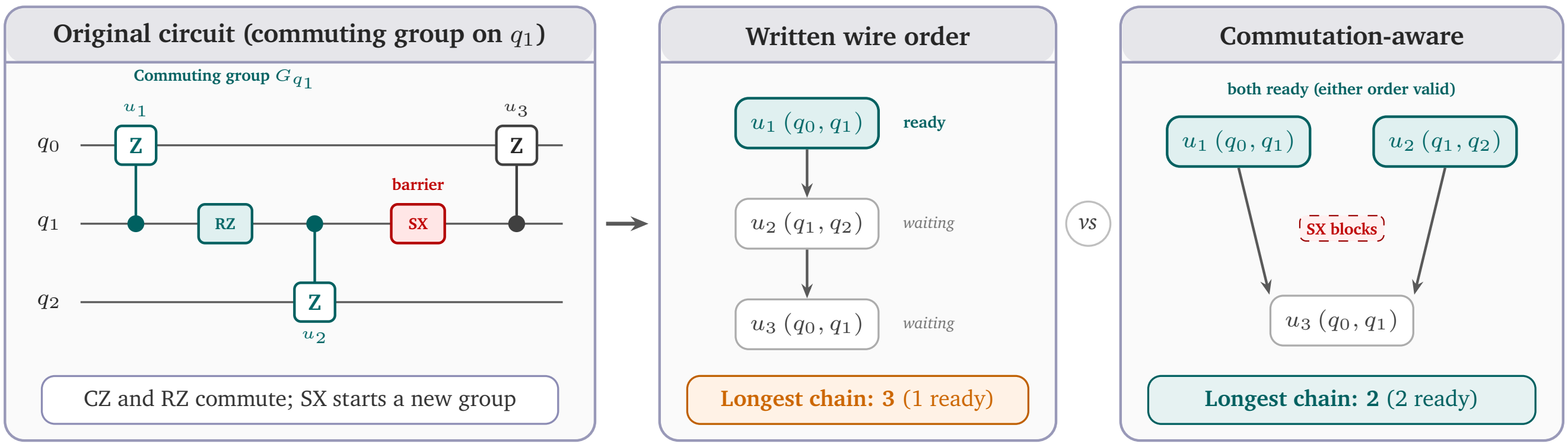
\begin{figure*}[!htb]
\centering
\resizebox{\textwidth}{!}{\begin{tikzpicture}[
    font=\small,
    panel/.style={
        draw=blue!30!black!40, fill=gray!4, rounded corners=6pt, thick
    },
    panelhead/.style={
        fill=blue!10!gray!18, rounded corners=5pt
    },
    headtext/.style={
        font=\footnotesize\bfseries, text=black!85, align=center
    },
    wire/.style={
        draw=black!65, semithick
    },
    qlabel/.style={
        font=\scriptsize, text=black!85
    },
    zboxteal/.style={
        rectangle, rounded corners=2pt, draw=teal!75!black, fill=white, thick,
        minimum width=0.44cm, minimum height=0.42cm, font=\scriptsize\bfseries,
        text=teal!80!black, inner sep=1pt
    },
    zboxdark/.style={
        rectangle, rounded corners=2pt, draw=black!75, fill=white, thick,
        minimum width=0.44cm, minimum height=0.42cm, font=\scriptsize\bfseries,
        text=black!85, inner sep=1pt
    },
    rzbox/.style={
        rectangle, rounded corners=2pt, draw=teal!75!black, fill=teal!12, thick,
        minimum width=0.58cm, minimum height=0.42cm, font=\tiny\bfseries,
        text=teal!80!black, inner sep=1pt
    },
    sxbox/.style={
        rectangle, rounded corners=2pt, draw=red!70!black, fill=red!10, thick,
        minimum width=0.58cm, minimum height=0.42cm, font=\tiny\bfseries,
        text=red!75!black, inner sep=1pt
    },
    readynode/.style={
        rectangle, rounded corners=4pt, draw=teal!75!black, fill=teal!12, thick,
        minimum width=1.55cm, minimum height=0.54cm, font=\scriptsize\bfseries,
        text=teal!80!black, align=center
    },
    waitnode/.style={
        rectangle, rounded corners=4pt, draw=gray!65, fill=white, semithick,
        minimum width=1.55cm, minimum height=0.54cm, font=\scriptsize\bfseries,
        text=black!75, align=center
    },
    dagarrow/.style={
        -{Stealth[length=4.5pt, width=3.5pt]}, thick, draw=black!65
    },
    pillneutral/.style={
        rectangle, rounded corners=4pt, draw=blue!35!black!45, fill=white, semithick,
        font=\scriptsize, text=black!80, align=center, inner sep=4pt
    },
    pillwarn/.style={
        rectangle, rounded corners=4pt, draw=orange!75!black, fill=orange!10, semithick,
        font=\scriptsize, text=orange!80!black, align=center, inner sep=4pt
    },
    pillgood/.style={
        rectangle, rounded corners=4pt, draw=teal!75!black, fill=teal!10, semithick,
        font=\scriptsize, text=teal!75!black, align=center, inner sep=4pt
    }
]

\newcommand{\drawcz}[5]{%
    \draw[#4, thick] (#1, #2) -- (#1, #3);
    \fill[#4] (#1, #2) circle (2.6pt);
    \node[#5] at (#1, #3) {Z};
}

\draw[panel] (0.0, 0.0) rectangle (6.4, 4.70);
\path[panelhead] (0.02, 4.10) rectangle (6.38, 4.68);
\draw[blue!30!black!40, thick] (0.0, 4.10) -- (6.4, 4.10);
\node[headtext] at (3.20, 4.39) {Original circuit (commuting group on $q_1$)};

\begin{scope}[on background layer]
    \draw[draw=teal!70!black, fill=teal!6, dashed, rounded corners=4pt, semithick]
        (1.00, 0.94) rectangle (3.78, 3.74);
\end{scope}
\node[font=\tiny\bfseries, text=teal!75!black] at (2.39, 3.92) {Commuting group $G_{q_1}$};

\foreach \y/\lbl in {3.20/$q_0$, 2.35/$q_1$, 1.50/$q_2$}{
    \draw[wire] (0.82, \y) -- (6.05, \y);
    \node[qlabel] at (0.48, \y) {\lbl};
}

\drawcz{1.42}{2.35}{3.20}{teal!75!black}{zboxteal}
\node[font=\tiny\bfseries, text=teal!80!black] at (1.42, 3.58) {$u_1$};

\node[rzbox] at (2.39, 2.35) {RZ};

\drawcz{3.36}{2.35}{1.50}{teal!75!black}{zboxteal}
\node[font=\tiny\bfseries, text=teal!80!black] at (3.36, 1.12) {$u_2$};

\node[sxbox] (sx) at (4.48, 2.35) {SX};
\node[font=\tiny\bfseries, text=red!75!black] at (4.48, 2.78) {barrier};

\drawcz{5.55}{2.35}{3.20}{black!75}{zboxdark}
\node[font=\tiny\bfseries, text=black!80] at (5.55, 3.58) {$u_3$};

\node[pillneutral, minimum width=5.6cm] at (3.20, 0.44)
    {$\text{CZ}$ and $\text{RZ}$ commute; $\text{SX}$ starts a new group};

\draw[-{Stealth[length=5.5pt, width=4.5pt]}, very thick, draw=black!65]
    (6.52, 2.35) -- (6.98, 2.35);

\draw[panel] (7.1, 0.0) rectangle (11.4, 4.70);
\path[panelhead] (7.12, 4.10) rectangle (11.38, 4.68);
\draw[blue!30!black!40, thick] (7.1, 4.10) -- (11.4, 4.10);
\node[headtext] at (9.25, 4.39) {Written wire order};

\node[readynode] (w1) at (8.70, 3.44) {$u_1\,(q_0,q_1)$};
\node[waitnode]  (w2) at (8.70, 2.35) {$u_2\,(q_1,q_2)$};
\node[waitnode]  (w3) at (8.70, 1.26) {$u_3\,(q_0,q_1)$};

\draw[dagarrow] (w1.south) -- (w2.north);
\draw[dagarrow] (w2.south) -- (w3.north);

\node[font=\tiny\bfseries, text=teal!75!black, anchor=west] at (9.62, 3.44) {ready};
\node[font=\tiny\itshape, text=black!55, anchor=west] at (9.62, 2.35) {waiting};
\node[font=\tiny\itshape, text=black!55, anchor=west] at (9.62, 1.26) {waiting};

\node[pillwarn, minimum width=3.7cm] at (9.25, 0.44)
    {\textbf{Longest chain: 3} (1 ready)};

\node[circle, draw=gray!50, fill=white, semithick, font=\scriptsize\itshape,
      text=black!75, inner sep=2.5pt] at (11.75, 2.35) {vs};

\draw[panel] (12.1, 0.0) rectangle (16.9, 4.70);
\path[panelhead] (12.12, 4.10) rectangle (16.88, 4.68);
\draw[blue!30!black!40, thick] (12.1, 4.10) -- (16.9, 4.10);
\node[headtext] at (14.50, 4.39) {Commutation-aware};

\node[font=\tiny\bfseries, text=teal!75!black] at (14.50, 3.80)
    {both ready (either order valid)};

\node[readynode] (c1) at (13.38, 3.24) {$u_1\,(q_0,q_1)$};
\node[readynode] (c2) at (15.62, 3.24) {$u_2\,(q_1,q_2)$};
\node[waitnode]  (c3) at (14.50, 1.30) {$u_3\,(q_0,q_1)$};

\draw[dagarrow] (c1.south) -- (c3.north west);
\draw[dagarrow] (c2.south) -- (c3.north east);

\node[draw=red!60!black, fill=red!6, dashed, rounded corners=2pt,
      font=\tiny\bfseries, text=red!75!black, inner sep=2pt]
    at (14.50, 2.30) {$\text{SX blocks}$};

\node[pillgood, minimum width=4.2cm] at (14.50, 0.44)
    {\textbf{Longest chain: 2} (2 ready)};

\end{tikzpicture}%
}
\caption{Left: on a $3$-qubit circuit, $\mathrm{CZ}$ units $u_1$ and $u_2$ commute with each other and the intervening $\mathrm{RZ}$ on $q_1$ (group $G_{q_1}$), while $\mathrm{SX}$ acts as a barrier before $u_3$. Centre: written wire order serialises the units into a chain of length $3$ ($1$ ready). Right: commutation-aware order drops the artificial dependency between $u_1$ and $u_2$, shortening the chain to $2$ ($2$ ready).}
\label{fig:commutation-deps}
\end{figure*}

\noindent Most qubit routers treat the written order of gates in a circuit as rigid, so each gate has to wait for the previous gate on the same qubit, throwing away a useful degree of freedom (Fig.~\ref{fig:commutation-deps}). Commutation is not transitive: $A$ can commute with $B$ and $B$ with $C$ while $A$ and $C$ do not commute, so putting $A$, $B$, and $C$ in the same block is invalid and checking a gate only against the previous gate fails. In MINIONs, we resolve this in one pass by maintaining on each qubit $q$ a current group $G_q$ of gates that all commute with each other and the previous group $P_q$. When a new gate $g$ arrives, it joins $G_q$ only if it commutes with every gate already in $G_q$; otherwise $G_q$ is frozen into $P_q$ and $g$ starts a fresh group. Because $g$ always depends on every gate in $P_q$, no gate can ever jump past an earlier gate it fails to commute with.

Also, single-qubit gates are kept during this pass so non-commuting ones (like an SX between two CZs) still act as barriers. Afterwards the compiler contracts single-qubit gates away to get a dependency graph over routing units alone. As Table~\ref{tab:chains} shows, this cuts the longest dependency chain roughly in half on QFT circuits (from $2n-2$ down to $n$) and by about a factor of three on random circuits, giving the router a much wider front layer of ready units at each step. Formally, this commutation-aware DAG (one of the dependency models used in MINIONs) is constructed as follows:
\begin{definition}[Commutation-aware DAG]
\label{def:dag}
Walk through all gates of the original circuit in order, including single-qubit gates. For each qubit $q$, keep two sets: the current pairwise-commuting group $G_q$ and the previous group $P_q$. When gate $g$ arrives on $q$, check it against every gate in $G_q$. If it commutes with all of them, add $g$ to $G_q$. Otherwise set $P_q \leftarrow G_q$ and $G_q \leftarrow \{g\}$.
\end{definition}

\begin{table}[!htb]
\centering
\caption{\label{tab:chains} Longest chain of dependent routing units in written order and commutation-aware order. A shorter chain means more units are ready at each step.}
{\renewcommand{\arraystretch}{1.15}\small
\begin{tabular*}{0.8\linewidth}{@{\extracolsep{\fill}}lrrr}
\hline\hline
Circuit & Units & Written order & Commutation-aware \\
\hline
QFT, $24$ qubits    & $288$     & $46$  & $24$ \\
QFT, $56$ qubits    & $1{,}568$ & $110$ & $56$ \\
Random, $26$ qubits & $327$     & $40$  & $13$ \\
Random, $32$ qubits & $958$     & $96$  & $30$ \\
Random, $52$ qubits & $1{,}099$ & $69$  & $22$ \\
\hline\hline
\end{tabular*}}
\end{table}

\subsubsection{Blocks}

The commutation-aware DAG (Definition~\ref{def:dag}) only checks gates one at a time, but some degrees of freedom appear only when a few gates are taken together. For example, consider $R_{ZZ}$ rotations, where $R_{ZZ}(\theta) = \exp\!\left(-i\frac{\theta}{2} Z \otimes Z\right)$ applies a two-qubit parity rotation. Now consider two adjacent $R_{ZZ}$ gates on $(q_0, q_1)$ followed by $(q_1, q_2)$. The two gates $R_{ZZ}(\theta)$ and $R_{ZZ}(\phi)$ commute (the gate matrices are diagonal), and the router should ideally be free to choose whichever gate to execute first. But since these $R_{ZZ}(\theta)$ are decomposed into CNOT and $R_z$ gates, this commutation freedom is hidden:
\begin{enumerate}
\item $R_{ZZ}(\theta)$ = CNOT$(q_0 \to q_1)$, RZ$(\theta)$ on $q_1$, CNOT$(q_0 \to q_1)$.
\item $R_{ZZ}(\phi)$ = CNOT$(q_1 \to q_2)$, RZ$(\phi)$ on $q_2$, CNOT$(q_1 \to q_2)$.
\end{enumerate}
Doing the commutation-aware checking gate by gate as per Definition~\ref{def:dag}, a CNOT with target $q_1$ does not commute with a CNOT that $q_1$ controls. Hence, the second $R_{ZZ}$ rotation has to wait for the first even though the two rotations commute as a whole. The same thing is true for controlled-phase gates in a QFT and for a Trotter step.

To recover this degree of freedom, MINIONs builds a third dependency graph by applying the same grouping rule of Definition~\ref{def:dag} to whole blocks instead of single gates. Each routing unit, together with the single-qubit gates inside it, is treated as one block, and every gate outside a unit is a block of its own. Two blocks commute if their matrices commute on the two or three qubits they act on together. Comparing matrices for every pair of blocks is expensive, but most of the checks can be skipped using a few shortcuts:
\begin{itemize}
    \item Diagonal block checks can be skipped entirely.
    \item Caching: Whenever the router multiplies matrices for a pair of blocks, it caches the boolean result in a lookup table. Because a Trotter circuit repeats the exact same rotation gates thousands of times across different qubits and time steps, the router only does the matrix check once and looks up the cached answer every time after that.
    \item Ignoring non-matrix operations: Operations without a fixed unitary matrix, such as measurements, resets, or barriers, are always treated as non-commuting.
\end{itemize}

During prototyping, we expected the model with the most freedom to win consistently. That is not always the case, because extra freedom helps only when the search can exploit it within a finite lookahead window (Table~\ref{tab:models}). Because no single model wins everywhere, MINIONs routes every circuit under all three (written order, commutation-aware gate routing, commutation-aware block routing) and keeps the routing with the lowest cost.

\begin{table}[!htb]
\centering
\caption{SWAP count under different dependency models: written order, commutation-aware gate routing, and commutation-aware block routing (lowest in bold).}
\label{tab:models}
\begin{tabular*}{\textwidth}{@{\extracolsep{\fill}}lrrr@{}}
\hline\hline
Circuit & Written order & Commuting gates & Commuting blocks \\
\hline
QFT, $40$ qubits & $\mathbf{1{,}135}$ & $1{,}170$ & $1{,}210$ \\
Random, $30$ qubits & $809$ & $\mathbf{791}$ & $819$ \\
QAOA, $3$-regular, $40$ qubits & $637$ & $615$ & $\mathbf{472}$ \\
Heisenberg $J_1$--$J_2$ chain, $40$ qubits & $291$ & $291$ & $\mathbf{286}$ \\
\hline\hline
\end{tabular*}
\end{table}

\subsection{Recursive routing}
\label{sec:halves}
When routing longer circuits, an early SWAP tries to route and balance the entire circuit. To avoid this, we use a divide-and-conquer trick for long circuits. Instead of routing the entire circuit, MINIONs splits the circuit roughly in the middle and routes each half in turn. The first half of the circuit is self-contained, so no two-qubit unit in the first half has to wait for a unit from the second half. MINIONs routes the first half of the circuit, uses the ending physical layout of the first half as the starting layout for the second, and stitches the two routed halves together. It applies this idea recursively up to two levels. Each half compares routing itself against splitting into quarters, so the router automatically picks the best structure, i.e., whole, halves, quarters, or a mix (such as keeping the first half whole while splitting the second half in two).

Splitting has one issue: the second half starts from the first half's ending layout. Suppose the first half finishes with a total depth of $20$ layers. Physical qubit $p_0$ is occupied up to layer $20$ while physical qubits $p_1$ and $p_2$ finished back at layer $12$, so they have an $8$-layer idle gap. With splitting, the second half thinks $p_0, p_1,$ and $p_2$ are all equally free. To save one SWAP, it immediately puts a SWAP on $p_0$. When the two halves are combined, that SWAP cannot start until layer $21$, pushing the total circuit depth out to $23$ (since a SWAP takes $3$ two-qubit layers). Without splitting, a whole-circuit search sees that $p_1$ and $p_2$ are sitting idle from layers $13$ to $20$. To prevent such bad trade-offs, a split is only kept at any level if it meets one of two rules:
\begin{itemize}
    \item It saves more than $5\%$ in cost, or
    \item It lowers cost without increasing depth.
\end{itemize}

It may be tempting to think halving is just another way of shrinking the lookahead window $W$, since both stop the router from looking too far ahead. During our prototyping, we tested this hypothesis and it turned out to be false: unlike a smaller lookahead window, halving resets the beam completely at the midpoint. This allows the first half to finish cleanly without accounting for distant gates, and the second half starts a fresh search from that state, with no pre-existing branches in the beam.



\subsection{Initial and post-routing layout}
\label{sec:layout}
Before routing begins, logical qubits must be mapped onto physical qubits. Even a strong router wastes SWAPs from a poor starting placement, so MINIONs tests initial layouts with the router in the loop, starting from a diverse pool: the trivial identity layout, $20$ random layouts, and one greedy layout. Running the full beam search on every starting layout would be too slow. Instead, each layout goes through six forward--backward rounds of fast single-branch routing (without BRIDGE gates) to nudge qubits into better starting spots. The router then takes the $2$ best refined layouts and runs full beam routing on them. It also keeps the unrefined greedy placement as a third candidate.

Some circuits have long stretches whose two-qubit gates can run with zero SWAPs if placed on a matching patch of the chip. Random and greedy heuristics rarely stumble onto those exact matches on large processors. To find them, MINIONs builds one extra anchored start using Qiskit's \emph{VF2Layout}~\cite{juttner2018vf2pp}. After routing finishes, MINIONs also applies Qiskit's \emph{VF2PostLayout} to relocate the mapped circuit onto the lowest-error isomorphic subgraph of the QPU. On calibrated devices, MINIONs alternates between error-weighted and uniform edge costs across attempts and scores every finished candidate under real hardware errors after \emph{VF2PostLayout}. This guarantees that error-aware routing is never worse than plain routing from the same layout.

\section{Benchmarking}
\label{sec:results}

\begin{figure*}[!htb]
\centering
\includegraphics[width=0.95\linewidth]{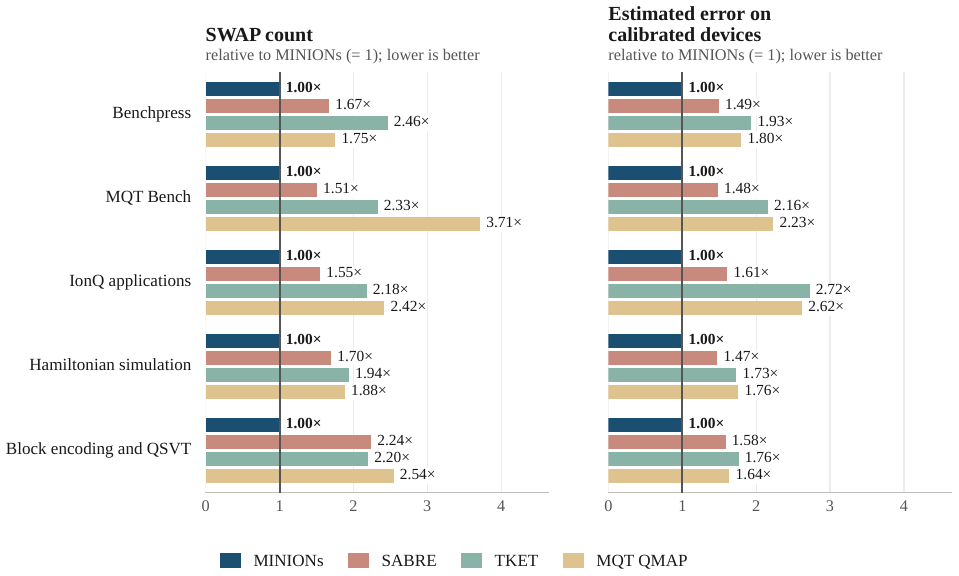}
\caption{Overall benchmark summary across the five circuit suites, normalised to MINIONs~$= 1.00$ (vertical line; lower is better). Left: geometric-mean SWAP count on the uniform-edge Heron r1 coupling graph. Right: geometric-mean total estimated error across the four calibrated IBM QPUs (Table~\ref{tab:devices}).}
\label{fig:suites}
\end{figure*}

We benchmark MINIONs on several benchmark suites and on practical quantum circuits like ones used in Hamiltonian simulation, block encoding, Ising chains, and QAOA. \Cref{fig:suites} shows the overall comparison. MINIONs outperforms Qiskit's SABRE, TKET, and MQT QMAP on both SWAP count and total estimated error by a considerable margin. Because we compare four compilers at once, all aggregate figures and tables normalise scores to MINIONs~$= 1.00$, so values above $1$ indicate that a baseline uses more SWAPs or incurs higher error than MINIONs, and summary ratios in tables and figures are geometric means across circuits (per-circuit results are listed in Appendix~\ref{sec:all}).

\subsection{Experimental setup and metrics}
\label{sec:metrics}
\label{sec:impl}
\label{sec:contributions}
MINIONs is a Rust library with Python bindings, available as a Python package \texttt{qiskit-add-swap} for Python 3.11+. It registers three Qiskit transpiler plugins, \texttt{AddSwap}, \texttt{AddSwapLayout} and \texttt{AddSwapPostLayout}, so that
\begin{center}
\texttt{transpile(circuit, backend, layout\_method="add\_swap", routing\_method="add\_swap")}
\end{center}
replaces SABRE in Qiskit's standard pipeline. The layout plugin first runs Qiskit's \emph{VF2Layout} using Qiskit's exact step limits for the chosen optimisation level, calling \texttt{AddSwapLayout} only when no zero-SWAP layout is found. The routing plugin reuses Qiskit's routing stage, including \emph{VF2PostLayout}. \Cref{tab:settings} lists all settings, held fixed across every benchmark in \cref{sec:results}. Every input circuit is lowered to RZ, SX, X, and CNOT gates without optimisation, with barriers and final measurements removed (on calibrated runs, every qubit is measured at the end).

\begin{table}[!htb]
\centering
\caption{\label{tab:settings} Fixed settings of the released MINIONs router used for all benchmarks in Section~\ref{sec:results}.}
{\renewcommand{\arraystretch}{1.15}\small
\begin{tabular*}{\linewidth}{@{\extracolsep{\fill}}l>{\raggedright\arraybackslash}p{0.66\linewidth}@{}}
\hline\hline
Setting & Value \\
\hline
Branches kept per round ($B$) & $24$ \\
Moves tried per branch ($k$) & $3$ \\
Pruning tolerance ($\tau$) & $30\%$ above the best global score \\
Lookahead window & $4$ units at weight $1$, then~$\lceil 0.1\times\text{units}\rceil$ (clamped to $20-200$) at weight $0.5\times 0.9^{i}$ \\
Stall limit & $12$ SWAPs without progress \\
Depth weight ($\lambda$) & $0$ \\
Dependency models & Best of (written order, commutation-aware gate routing, block routing)\\
Attempts & $4$ per model and on calibrated devices every other attempt uniformly-routed \\
Recursive routing & $2$ levels; split kept if $> 5\%$ cheaper, or cheaper with no extra depth \\
Layout starts & Identity, $20$ random, greedy placement, plus anchored start \\
Layout refinement & $6$ forward--backward rounds of single-branch quick passes (no BRIDGEs) \\
Finalists routed in full & Top $2$ refined layouts, unrefined greedy placement, and anchored start \\
\hline\hline
\end{tabular*}}
\end{table}

\begin{table}[!htb]
\centering
\caption{Calibrated IBM QPUs used for benchmarks, after removing broken couplers (error $\geqslant 0.5$) and isolated qubits. Two-qubit gate and readout errors are medians; $T_2$ is the mean over active qubits.}
\label{tab:devices}
\begin{tabular*}{\textwidth}{@{\extracolsep{\fill}}lrrrrrrr@{}}
\hline\hline
Processor & Qubits & Couplers & Gate & 2q error & Gate length & $T_2$ & Readout \\
\hline
Eagle r3 (Kyiv) & $125$ & $139$ & ECR & $1.15\%$ & $562$\,ns & $160\,\mu$s & $1.3\%$ \\
Heron r1 (Torino) & $129$ & $139$ & CZ & $0.41\%$ & $68$\,ns & $147\,\mu$s & $2.1\%$ \\
Heron r2 (Marrakesh) & $153$ & $163$ & CZ & $0.32\%$ & $68$\,ns & $149\,\mu$s & $0.9\%$ \\
Nighthawk r2 (Chicago) & $120$ & $211$ & CZ & $0.19\%$ & $68$\,ns & $182\,\mu$s & $0.7\%$ \\
\hline\hline
\end{tabular*}
\end{table}

We evaluate the routed circuits on three metrics:
\begin{enumerate}
\item \textbf{SWAP count.} Extra two-qubit gates added by routing divided by~$3$: an unmerged SWAP or BRIDGE gate (Section~\ref{sec:bridge}) adds three CNOT gates ($1.0$ SWAP equivalent), while SWAP merging (Section~\ref{sec:swap-merge}) can yield fractional counts.
\item \textbf{Two-qubit depth.} Circuit depth counting only two-qubit gates, with each SWAP contributing a depth of~$3$.
\item \textbf{Calibrated log-infidelity ($L$).} On devices with measured error rates, we estimate the probability that a circuit runs without error as $e^{-L}$ (lower $L$ is better). It sums three parts:
\begin{itemize}
  \item \emph{Gates:} Each two-qubit gate on edge $e$ with error $\varepsilon_e$ adds $-\ln(1-\varepsilon_e)$; each SWAP adds three times that.
  \item \emph{Readout:} Each measured qubit adds $-\ln(1-r_p)$ for the readout error $r_p$ of its final physical qubit.
  \item \emph{Idling:} Scheduling operations as early as possible using real gate durations gives total duration $T$. Each of the $n$ circuit qubits idles whenever no gate acts on it and decays at rate $1/\overline{T_2}$, where $\overline{T_2}$ is the mean coherence time of the active physical qubits: $L_{\text{idle}} = \big(nT - \sum_{\text{gates}} \text{duration}\times\text{qubits}\big)/\overline{T_2}$.
  \end{itemize}
  This omits single-qubit gate errors, crosstalk, and dynamical decoupling, so it is a consistent way to compare routers rather than a full hardware simulator. We report the gate part as \emph{2q error} and the full sum as \emph{total error}.
\end{enumerate}

Because some circuits are routed with zero SWAPs, every SWAP-count ratio relative to MINIONs in the aggregate tables and figures uses $+1$ smoothing, $(s+1)/(m+1)$, where $s$ and $m$ are the SWAP counts of the baseline and of MINIONs. Per-circuit tables list raw counts, and the QUBIKOS ratios (Table~\ref{tab:qubikos}) are plain ratios to the optimum.

We test across four public benchmark suites:
\begin{itemize}
\item \textbf{QUBIKOS}~\cite{ping2025qubikos}: $32$ circuits across Aspen-4, Sycamore, Rochester, and Eagle with proven optimal SWAP counts between $5$ and $20$.
\item \textbf{QUEKO}~\cite{tan2021queko}: $26$ circuits across Aspen-4, IBM Tokyo, Rochester, and Sycamore that can be routed without any SWAPs.
\item \textbf{Benchpress}~\cite{nation2024benchpress}: $12$ mapping circuits from $15$ to $100$ qubits (quantum volume, random Clifford, QFT, QAOA, square Heisenberg, Bernstein--Vazirani, two circular SU(2) ansatzes, and four arithmetic circuits; a $13$th circuit does not fit on the tested devices).
\item \textbf{MQT Bench}~\cite{quetschlich2023mqtbench}: $10$ algorithms (amplitude estimation, Deutsch--Jozsa, GHZ, fixed-seed graph state, QAOA, QFT, entangled QFT, QNN, exact QPE, and W state) at $16$, $32$, and $64$ qubits ($29$ circuits; $64$-qubit amplitude estimation failed to build).
\end{itemize}
Application benchmarks cover IonQ's trapped-ion application suite~\cite{aboumrad2026measuring} ($32$ circuits across $9$ families), $28$ Hamiltonian simulation circuits~\cite{arute2020fermi,mi2022time,kim2023utility,sawaya2024hamlib}, and $8$ block-encoding and quantum singular value transformation (QSVT) circuits~\cite{gilyen2019qsvt,harrigan2024qualtran,babbush2018encoding,bergholm2018pennylane}. All uniform-edge runs on the general and application suites use the coupling graph of the Heron r1 (FakeTorino) QPU, while calibrated runs evaluate the four IBM QPUs listed in Table~\ref{tab:devices}.

\subsection{QUBIKOS and QUEKO: known optimal SWAP counts}
\label{sec:optima}
QUBIKOS and QUEKO are two benchmark suites that test how closely a router approaches the optimal SWAP count. QUBIKOS is the harder suite: its circuits contain $300$ to $4{,}000$ two-qubit gates and require only $5$ to $20$ SWAPs when routed optimally. Yet heuristic routers miss those optima by a wide margin (Table~\ref{tab:qubikos}): SABRE averages $28.6\times$ the optimum, TKET $61.2\times$, and MQT QMAP $121\times$. MINIONs averages $1.0\times$ the optimum and matches (or in two cases beats) the optimum on $31$ of the $32$ circuits; in the sole miss on a Sycamore circuit, MINIONs uses $11$ SWAPs against an optimum of $10$.

QUEKO contains circuits that can be routed without any SWAPs (Table~\ref{tab:queko}). Both MINIONs and SABRE find a zero-SWAP layout for all $26$ circuits, whereas TKET finds it for $19$ and MQT QMAP for none.

\begin{table}[!htb]
\centering
\caption{\label{tab:qubikos} QUBIKOS geometric-mean SWAP counts relative to the proven optimum (plain ratios, without smoothing; $1.0$ is optimal; lowest in bold) and number of circuits (of $32$) routed at or below the optimum.}
\begin{tabular*}{\textwidth}{@{\extracolsep{\fill}}lrrrrrr@{}}
\hline\hline
 & \multicolumn{5}{c}{SWAPs / optimal (geometric mean)} & At or below \\
\cline{2-6}
Tool & Aspen-4 & Sycamore & Rochester & Eagle & All 32 & optimum (of 32) \\
\hline
MINIONs & $\mathbf{1.0}$ & $\mathbf{1.0}$ & $\mathbf{1.0}$ & $\mathbf{1.0}$ & $\mathbf{1.0}$ & $31$ \\
SABRE & $1.4$ & $17.2$ & $72.9$ & $373$ & $28.6$ & $6$ \\
TKET & $2.7$ & $71.1$ & $105$ & $690$ & $61.2$ & $1$ \\
MQT QMAP & $12.3$ & $118$ & $181$ & $813$ & $121$ & $0$ \\
\hline\hline
\end{tabular*}

\end{table}

\begin{table}[!htb]
\centering
\caption{\label{tab:queko} QUEKO benchmarks, where the optimum requires zero SWAPs and achieves depth ratio~$1.00$.}
\begin{tabular*}{\textwidth}{@{\extracolsep{\fill}}lrrr@{}}
\hline\hline
Tool & Solved with no SWAP & Mean SWAP equivalents & 2q depth / MINIONs' 2q depth \\
\hline
MINIONs & $26$ of $26$ & $0$ & $1.00$ \\
SABRE & $26$ of $26$ & $0$ & $1.00$ \\
TKET & $19$ of $26$ & $2.8$ & $1.06$ \\
MQT QMAP & $0$ of $26$ & $1{,}067$ & $7.83$ \\
\hline\hline
\end{tabular*}

\end{table}

\subsection{Benchpress}
\label{sec:benchpress}
\begin{figure}[!htb]
\centering
\includegraphics[width=0.95\linewidth]{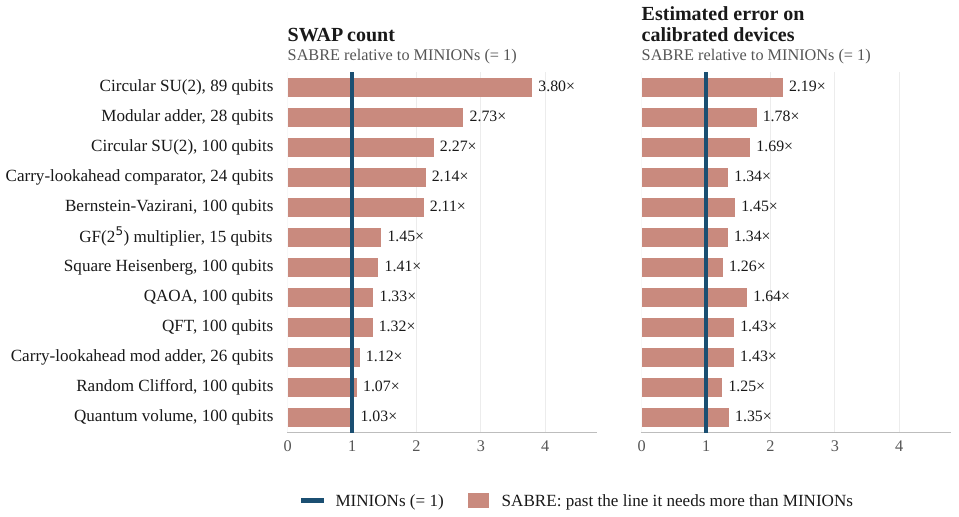}
\caption{Per-circuit Benchpress comparison ($12$ circuits) of SABRE relative to MINIONs~$= 1.00$ (vertical line; lower is better) on uniform-edge Heron r1 SWAP count (left; $+1$-smoothed) and geometric-mean total estimated error across the four calibrated IBM QPUs (right).}
\label{fig:benchpress}
\end{figure}

Benchpress~\cite{nation2024benchpress} is an open-source benchmarking suite for evaluating quantum computing SDKs across circuit creation, manipulation, and transpilation, with test circuits up to $930$ qubits and $\mathcal{O}(10^6)$ two-qubit gates. On Benchpress (Table~\ref{tab:benchpress}), SABRE needs $67\%$ more SWAPs than MINIONs under uniform coupling errors and produces circuits with $34\%$--$68\%$ higher error across the four IBM QPUs. TKET needs $146\%$ more SWAPs than MINIONs and MQT QMAP $75\%$ more. As Fig.~\ref{fig:benchpress} shows, the gaps are largest on sparse, regular circuits: the $89$-qubit circular $\mathrm{SU}(2)$ ansatz takes $360$ SWAPs under SABRE against $94$ under MINIONs, and the $28$-qubit modular adder takes $796$ against $291$. On the densest circuits, SWAP counts stay closer, within $3\%$ on quantum volume and $7\%$ on random Clifford; though calibrated error gaps remain larger ($1.25\times$ to $1.64\times$ across random Clifford, quantum volume, and QAOA).

\begin{table}[!htb]
\centering
\caption{\label{tab:benchpress} Benchpress aggregate results relative to MINIONs~$= 1.00$ (geometric means over $12$ circuits; uniform uses Heron r1 edges; SWAP-count ratios use $+1$ smoothing, Section~\ref{sec:metrics}; lowest in bold, lower is better).}
\begin{tabular*}{\textwidth}{@{\extracolsep{\fill}}llrrrr@{}}
\hline\hline
Edges & Tool & SWAP count & 2q depth & 2q error & Total error \\
\hline
Uniform & MINIONs & $\mathbf{1.00}$ & $\mathbf{1.00}$ & -- & -- \\
 & SABRE & $1.67$ & $1.34$ & -- & -- \\
 & TKET & $2.46$ & $1.73$ & -- & -- \\
 & MQT QMAP & $1.75$ & $1.69$ & -- & -- \\
\hline
Heron r1 (Torino) & MINIONs & $\mathbf{1.00}$ & $\mathbf{1.00}$ & $\mathbf{1.00}$ & $\mathbf{1.00}$ \\
 & SABRE & $1.49$ & $1.36$ & $1.47$ & $1.34$ \\
 & TKET & $2.12$ & $1.73$ & $1.97$ & $1.68$ \\
 & MQT QMAP & $1.55$ & $1.68$ & $1.41$ & $1.53$ \\
\hline
Heron r2 (Marrakesh) & MINIONs & $\mathbf{1.00}$ & $\mathbf{1.00}$ & $\mathbf{1.00}$ & $\mathbf{1.00}$ \\
 & SABRE & $1.50$ & $1.43$ & $1.54$ & $1.42$ \\
 & TKET & $2.07$ & $1.82$ & $2.12$ & $1.89$ \\
 & MQT QMAP & $1.43$ & $1.71$ & $1.53$ & $1.59$ \\
\hline
Eagle r3 (Kyiv) & MINIONs & $\mathbf{1.00}$ & $\mathbf{1.00}$ & $\mathbf{1.00}$ & $\mathbf{1.00}$ \\
 & SABRE & $1.44$ & $1.44$ & $1.23$ & $1.55$ \\
 & TKET & $1.89$ & $1.70$ & $1.64$ & $1.80$ \\
 & MQT QMAP & $1.42$ & $1.60$ & $1.25$ & $1.62$ \\
\hline
Nighthawk r2 (Chicago) & MINIONs & $\mathbf{1.00}$ & $\mathbf{1.00}$ & $\mathbf{1.00}$ & $\mathbf{1.00}$ \\
 & SABRE & $1.42$ & $1.22$ & $3.48$ & $1.68$ \\
 & TKET & $2.56$ & $1.44$ & $6.32$ & $2.46$ \\
 & MQT QMAP & $2.61$ & $1.82$ & $6.11$ & $2.67$ \\
\hline\hline
\end{tabular*}

\end{table}

\subsection{MQT Bench}
\label{sec:mqt}
\begin{figure}[!htb]
\centering
\includegraphics[width=0.80\linewidth]{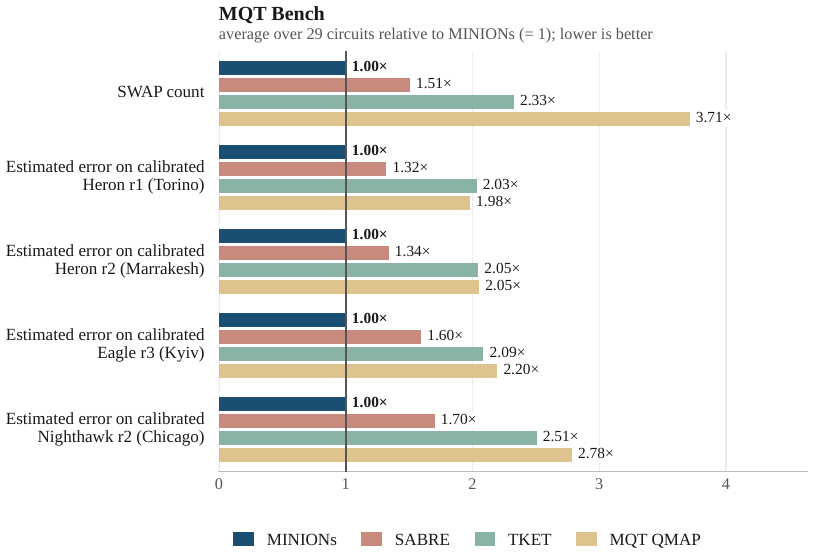}
\caption{MQT Bench geometric means over $29$ circuits relative to MINIONs~$= 1.00$ (lower is better), showing uniform-edge Heron r1 SWAP count (top) and calibrated total error on each IBM QPU.}
\label{fig:mqt-average}
\end{figure}

On MQT Bench~\cite{quetschlich2023mqtbench}, we evaluate $29$ circuits across $10$ families at $16$, $32$, and $64$ qubits: amplitude estimation ($16$ and $32$ qubits), Deutsch--Jozsa, GHZ states, graph states, QAOA, QFT, entangled QFT, QNN, phase estimation, and W states. Across this suite (Fig.~\ref{fig:mqt-average} and Table~\ref{tab:mqt}), SABRE needs $51\%$ more SWAPs than MINIONs on uniform edges and incurs $32\%$ to $70\%$ more estimated error across the four IBM QPUs. Nine of the $29$ circuits (the GHZ, QNN, and W states) fit on the device without SWAPs, and both MINIONs and SABRE route them with zero SWAPs.

\begin{table}[!htb]
\centering
\caption{\label{tab:mqt} MQT Bench aggregate results relative to MINIONs~$= 1.00$ (geometric means over $29$ circuits; uniform uses Heron r1 edges; SWAP-count ratios use $+1$ smoothing, Section~\ref{sec:metrics}; lowest in bold, lower is better).}
\begin{tabular*}{\textwidth}{@{\extracolsep{\fill}}llrrrr@{}}
\hline\hline
Edges & Tool & SWAP count & 2q depth & 2q error & Total error \\
\hline
Uniform & MINIONs & $\mathbf{1.00}$ & $\mathbf{1.00}$ & -- & -- \\
 & SABRE & $1.51$ & $1.34$ & -- & -- \\
 & TKET & $2.33$ & $1.73$ & -- & -- \\
 & MQT QMAP & $3.71$ & $2.09$ & -- & -- \\
\hline
Heron r1 (Torino) & MINIONs & $\mathbf{1.00}$ & $\mathbf{1.00}$ & $\mathbf{1.00}$ & $\mathbf{1.00}$ \\
 & SABRE & $1.41$ & $1.47$ & $1.40$ & $1.32$ \\
 & TKET & $2.27$ & $1.97$ & $2.35$ & $2.03$ \\
 & MQT QMAP & $3.48$ & $2.31$ & $2.34$ & $1.98$ \\
\hline
Heron r2 (Marrakesh) & MINIONs & $\mathbf{1.00}$ & $\mathbf{1.00}$ & $\mathbf{1.00}$ & $\mathbf{1.00}$ \\
 & SABRE & $1.29$ & $1.45$ & $1.37$ & $1.34$ \\
 & TKET & $1.93$ & $1.94$ & $2.15$ & $2.05$ \\
 & MQT QMAP & $2.51$ & $2.14$ & $2.44$ & $2.05$ \\
\hline
Eagle r3 (Kyiv) & MINIONs & $\mathbf{1.00}$ & $\mathbf{1.00}$ & $\mathbf{1.00}$ & $\mathbf{1.00}$ \\
 & SABRE & $1.38$ & $1.50$ & $1.20$ & $1.60$ \\
 & TKET & $2.04$ & $1.87$ & $1.69$ & $2.09$ \\
 & MQT QMAP & $2.72$ & $2.12$ & $1.77$ & $2.20$ \\
\hline
Nighthawk r2 (Chicago) & MINIONs & $\mathbf{1.00}$ & $\mathbf{1.00}$ & $\mathbf{1.00}$ & $\mathbf{1.00}$ \\
 & SABRE & $1.52$ & $1.34$ & $2.58$ & $1.70$ \\
 & TKET & $2.08$ & $1.57$ & $4.81$ & $2.51$ \\
 & MQT QMAP & $1.77$ & $1.97$ & $4.59$ & $2.78$ \\
\hline\hline
\end{tabular*}

\end{table}

\subsection{IonQ application benchmarks}
\label{sec:ionq}
\begin{figure}[!htb]
\centering
\includegraphics[width=0.77\linewidth]{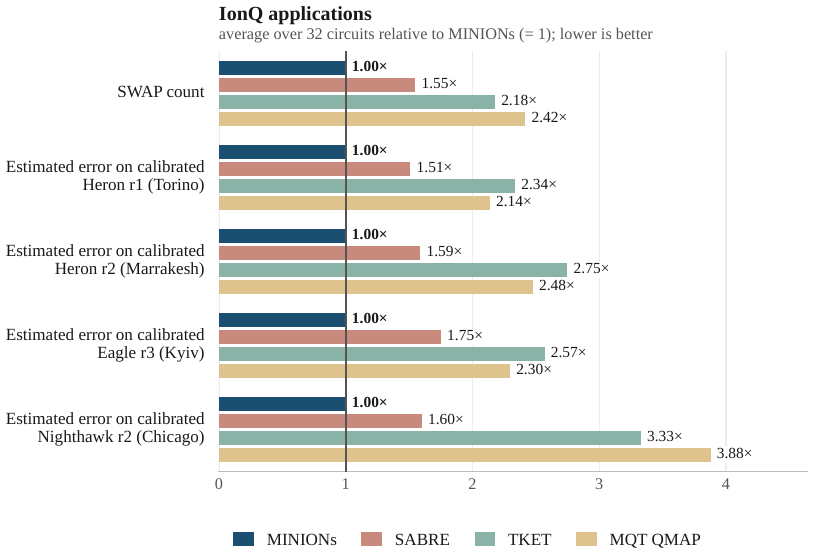}
\caption{IonQ application benchmark geometric means over $32$ circuits relative to MINIONs~$= 1.00$ (lower is better), showing uniform-edge Heron r1 SWAP count (top) and calibrated total error on each IBM QPU.}
\label{fig:ionq-average}
\end{figure}

IonQ's application benchmarks~\cite{aboumrad2026measuring} were written for trapped-ion hardware, where every pair of qubits is directly connected. Compiling them to IBM's sparse heavy-hex lattice makes a demanding test because nothing in the circuit structure respects nearest-neighbour layout constraints. We benchmark $32$ circuits drawn from $9$ of the $13$ benchmark families using the public instance files (the remaining $4$ families had no public circuit files; Table~\ref{tab:ionq-families} and Fig.~\ref{fig:ionq-average}).\footnote{\url{https://github.com/ionq-publications/apps-benchmark}.}

\begin{table}[!htb]
\centering
\caption{\label{tab:ionq-families} IonQ application benchmarks by family relative to MINIONs~$= 1.00$ (geometric means; uniform Heron r1 SWAPs, error columns pool the four calibrated QPUs; SWAP-count ratios use $+1$ smoothing, Section~\ref{sec:metrics}; lower is better).}
\begin{tabular*}{\textwidth}{@{\extracolsep{\fill}}lrrrrrrr@{}}
\hline\hline
 & & \multicolumn{3}{c}{SWAP count} & \multicolumn{3}{c}{Calibrated error} \\
\cline{3-5}\cline{6-8}
Family & Circuits & SABRE & TKET & QMAP & SABRE & TKET & QMAP \\
\hline
Hidden shift & $6$ & $1.33$ & $1.55$ & $1.70$ & $1.38$ & $2.03$ & $1.87$ \\
QFT & $6$ & $1.44$ & $2.03$ & $2.10$ & $1.62$ & $2.73$ & $2.44$ \\
LR-QAOA MaxCut & $6$ & $2.76$ & $3.46$ & $3.90$ & $2.38$ & $4.59$ & $4.63$ \\
Quantum copula & $4$ & $1.27$ & $2.23$ & $2.42$ & $1.64$ & $2.93$ & $2.69$ \\
pUCCD VQE & $3$ & $1.50$ & $3.43$ & $3.98$ & $1.59$ & $4.17$ & $3.29$ \\
Lattice QCD & $2$ & $1.41$ & $1.83$ & $1.92$ & $1.66$ & $2.04$ & $2.81$ \\
Amplitude amplification & $1$ & $2.25$ & $3.32$ & $5.72$ & $1.30$ & $1.92$ & $2.17$ \\
QCNN & $2$ & $1.20$ & $1.88$ & $1.25$ & $1.14$ & $1.99$ & $1.73$ \\
Image loading & $2$ & $1.00$ & $1.00$ & $1.89$ & $1.17$ & $1.35$ & $1.69$ \\
\hline\hline
\end{tabular*}

\end{table}

\subsection{Hamiltonian simulation}
\label{sec:hamsim}
\begin{figure}[!htb]
\centering
\includegraphics[width=0.77\linewidth]{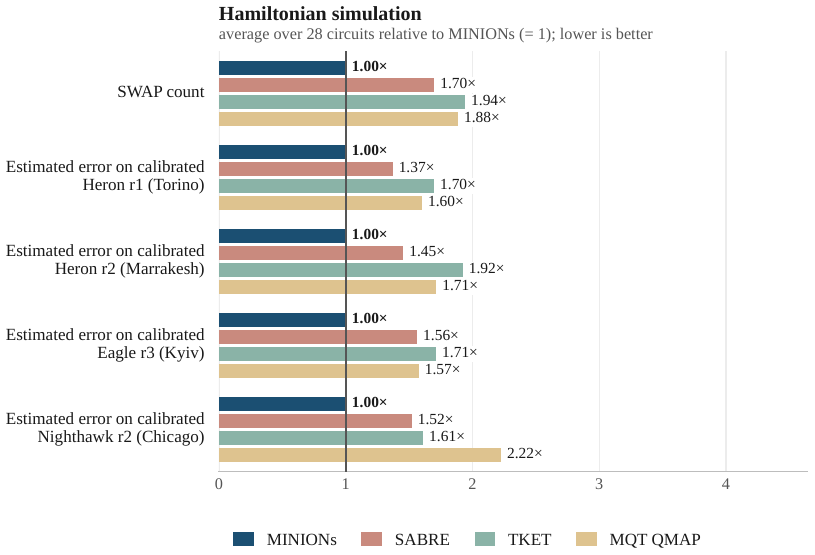}
\caption{Hamiltonian simulation geometric means over $28$ circuits ($27$ on Eagle r3 and Nighthawk r2, where the $127$-qubit kicked Ising circuit does not fit) relative to MINIONs~$= 1.00$ (lower is better), showing uniform-edge Heron r1 SWAP count (top) and calibrated total error on each IBM QPU.}
\label{fig:hamsim-average}
\end{figure}

Simulating quantum systems over time, including condensed-matter lattice models and small molecules, is one of the primary applications for quantum computers because classical simulation cost grows exponentially with system size. Hamiltonian simulation is commonly implemented via Trotterisation~\cite{ostmeyer2026suzukitrotterdecompositionsmethodsquantum}, where a circuit repeats structured layers of two-qubit gates over many time steps, so SWAPs saved in one step compound across the simulation. We benchmark $28$ circuits of two kinds (Fig.~\ref{fig:hamsim-average} and Table~\ref{tab:hamsim-classes}). The first four are published hardware experiments rebuilt from their original definitions: Google's Fermi--Hubbard dynamics~\cite{arute2020fermi} at $5$ and $20$ Trotter steps, Google's discrete time crystal~\cite{mi2022time}, and IBM's $127$-qubit kicked Ising utility experiment~\cite{kim2023utility}. The remaining $24$ are first-order Trotter steps from HamLib~\cite{sawaya2024hamlib}, covering the Bose--Hubbard model, the transverse-field Ising model (TFIM), the Fermi--Hubbard model, and small molecules.

\begin{table}[!htb]
\centering
\caption{\label{tab:hamsim-classes} Hamiltonian simulation benchmarks by model class relative to MINIONs~$= 1.00$ (geometric means; uniform Heron r1 SWAPs, error columns pool the four calibrated QPUs; SWAP-count ratios use $+1$ smoothing, Section~\ref{sec:metrics}; lower is better).}
\begin{tabular*}{\textwidth}{@{\extracolsep{\fill}}lrrrrrrr@{}}
\hline\hline
 & & \multicolumn{3}{c}{SWAP count} & \multicolumn{3}{c}{Calibrated error} \\
\cline{3-5}\cline{6-8}
Class & Circuits & SABRE & TKET & QMAP & SABRE & TKET & QMAP \\
\hline
Bose--Hubbard & $8$ & $1.60$ & $1.33$ & $1.52$ & $1.26$ & $1.26$ & $1.24$ \\
Ising & $6$ & $2.09$ & $2.51$ & $2.15$ & $2.31$ & $2.74$ & $3.08$ \\
Fermi--Hubbard & $3$ & $1.39$ & $1.57$ & $2.40$ & $1.29$ & $1.53$ & $2.58$ \\
Molecules & $11$ & $1.67$ & $2.35$ & $1.91$ & $1.36$ & $1.79$ & $1.54$ \\
\hline\hline
\end{tabular*}

\end{table}


\subsubsection{The Bose--Hubbard model}
\label{sec:bose}
In the Bose--Hubbard model~\cite{duchon2013opticallatticeemulatorsbose}, multiple bosons can occupy the same lattice site at the same time. Because a single qubit only holds two states ($0$ or $1$), HamLib uses two to four qubits per site (via unary, binary, or Gray encoding) to represent higher occupation numbers. A hopping term moves a boson between two neighbouring sites, so it acts on the qubits of both sites together up to eight qubits at once. On heavy-hex or square-grid QPUs where each physical qubit connects to at most three to four neighbours, an eight-qubit interaction always needs SWAPs.

\begin{figure}[!htb]
\centering
\includegraphics[width=0.86\linewidth]{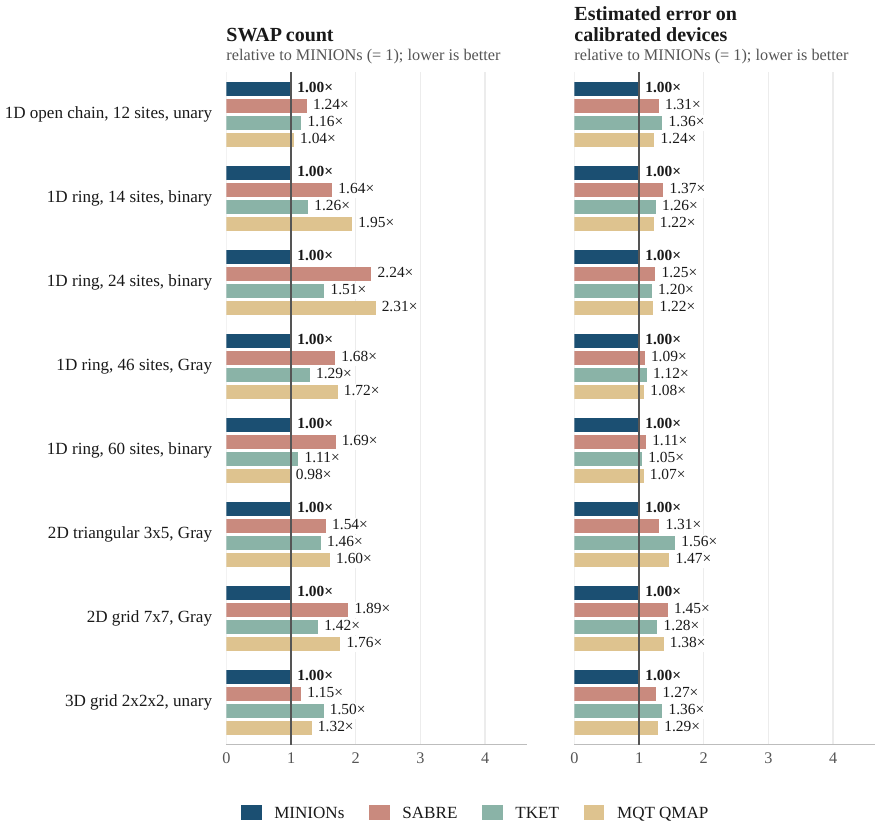}
\caption{Bose--Hubbard benchmarks relative to MINIONs~$= 1.00$ (lower is better) on uniform-edge Heron r1 SWAP count (left; $+1$-smoothed) and calibrated total error averaged across the four IBM QPUs (right).}
\label{fig:bose}
\end{figure}

Across the eight Bose--Hubbard circuits (Fig.~\ref{fig:bose} and Table~\ref{tab:bose-uniform}), SABRE uses $60\%$ more SWAPs than MINIONs, while TKET and QMAP use $33\%$ and $52\%$ more. When hardware calibration data is included, SABRE incurs $26\%$ higher average error than MINIONs, though on Heron r1 (Torino) TKET has $1\%$ to $3\%$ less error than MINIONs on the $46$-site and $60$-site rings.

\begin{table}[!htb]
\centering
\caption{\label{tab:bose-uniform} Bose--Hubbard circuits on uniform Heron r1 edges: original two-qubit gate count (CX) and SWAPs per tool (lowest in bold).}
\begin{tabular*}{\textwidth}{@{\extracolsep{\fill}}lrrrrrr@{}}
\hline\hline
 & & & \multicolumn{4}{c}{SWAP equivalents} \\
\cline{4-7}
Circuit & Qubits & CX & MINIONs & SABRE & TKET & QMAP \\
\hline
$1$D open chain, $12$ sites, unary & $48$ & $2{,}970$ & $\mathbf{462}$ & $576$ & $536$ & $483$ \\
$1$D ring, $14$ sites, binary & $28$ & $1{,}058$ & $\mathbf{35.7}$ & $59$ & $45.3$ & $70.3$ \\
$1$D ring, $24$ sites, binary & $48$ & $1{,}818$ & $\mathbf{47}$ & $107$ & $71.7$ & $110$ \\
$1$D ring, $46$ sites, Gray & $92$ & $3{,}261$ & $\mathbf{576}$ & $968$ & $743$ & $991$ \\
$1$D ring, $60$ sites, binary & $120$ & $4{,}554$ & $274$ & $462$ & $305$ & $\mathbf{267}$ \\
$2$D triangular $3\times5$, Gray & $28$ & $1{,}885$ & $\mathbf{456}$ & $703$ & $667$ & $731$ \\
$2$D grid $7\times7$, Gray & $98$ & $5{,}714$ & $\mathbf{1{,}703}$ & $3{,}213$ & $2{,}412$ & $2{,}999$ \\
$3$D grid $2\times2\times2$, unary & $32$ & $3{,}150$ & $\mathbf{589}$ & $680$ & $885$ & $777$ \\
\hline\hline
\end{tabular*}

\end{table}

\subsubsection{The Ising model}
\label{sec:ising}
\begin{figure}[!htb]
\centering
\includegraphics[width=0.93\linewidth]{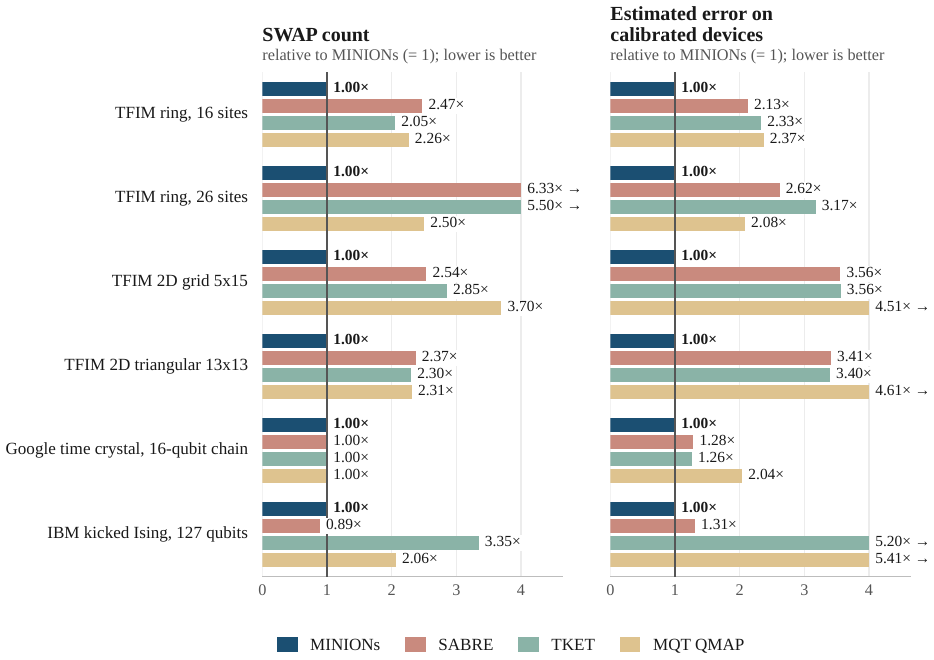}
\caption{Ising model benchmarks relative to MINIONs~$= 1.00$ (lower is better; arrows mark bars truncated at $4\times$) on uniform-edge Heron r1 SWAP count (left; using $+1$ smoothing, $(s+1)/(m+1)$, so raw Table~\ref{tab:ising-uniform} ratios such as $24.3/3 = 8.1\times$ appear as $6.33\times$) and calibrated total error averaged across the four IBM QPUs (right; the $127$-qubit kicked Ising bar averages Heron r1 and r2, where it fits).}
\label{fig:ising}
\end{figure}

In the Ising model~\cite{McCoy_2012}, each lattice site holds a single spin that can only point up or down. Unlike the Bose--Hubbard model which needs multiple qubits per site, an Ising model maps one qubit to one site. A transverse-field Ising circuit therefore consists of simple two-qubit interactions ($Z_i Z_j$) between neighbouring sites, along with single-qubit rotations ($X_i$) for the transverse field. The two published hardware experiments have simpler shapes: Google's discrete time crystal is a $1$D chain of $16$ spins that can be mapped straight onto a heavy-hex chip with no SWAPs at all, while IBM's kicked Ising circuit applies alternating layers of nearest-neighbour interactions and single-qubit kicks across $127$ qubits wired specifically for IBM's Eagle processor. Across the four HamLib Ising circuits (Fig.~\ref{fig:ising} and Table~\ref{tab:ising-uniform}), SABRE needs $2.4$ to $8.1$ times as many SWAPs as MINIONs and incurs $1.3$ to $6.8$ times the error across QPUs. Every router maps Google's $16$-qubit chain with zero SWAPs.

\begin{table}[!htb]
\centering
\caption{\label{tab:ising-uniform} Ising circuits on uniform Heron r1 edges: original two-qubit gate count (CX) and SWAPs per tool (lowest in bold).}
\begin{tabular*}{\textwidth}{@{\extracolsep{\fill}}lrrrrrr@{}}
\hline\hline
 & & & \multicolumn{4}{c}{SWAP equivalents} \\
\cline{4-7}
Circuit & Qubits & CX & MINIONs & SABRE & TKET & QMAP \\
\hline
TFIM ring, $16$ sites & $16$ & $32$ & $\mathbf{5.3}$ & $14.7$ & $12$ & $13.3$ \\
TFIM ring, $26$ sites & $26$ & $52$ & $\mathbf{3}$ & $24.3$ & $21$ & $9$ \\
TFIM $2$D grid $5\times15$ & $75$ & $260$ & $\mathbf{115}$ & $293$ & $330$ & $428$ \\
TFIM $2$D triangular $13\times13$ & $91$ & $546$ & $\mathbf{351}$ & $834$ & $809$ & $814$ \\
Google time crystal, $16$-qubit chain & $16$ & $600$ & $\mathbf{0}$ & $\mathbf{0}$ & $\mathbf{0}$ & $\mathbf{0}$ \\
IBM kicked Ising, $127$ qubits & $127$ & $720$ & $925$ & $\mathbf{820}$ & $3{,}097$ & $1{,}910$ \\
\hline\hline
\end{tabular*}

\end{table}

\subsubsection{Fermi--Hubbard and molecular Hamiltonians}
\label{sec:fermi-mol}
The remaining two classes in Table~\ref{tab:hamsim-classes} exhibit the highest density of non-local couplings. On the three Fermi--Hubbard circuits, SABRE averages $1.39\times$ the SWAP count and $1.29\times$ the calibrated error of MINIONs, while TKET and QMAP use $1.57\times$ and $2.40\times$ as many SWAPs. Across the $11$ molecular Hamiltonians (H$_2$, BH, OH, HF, Li$_2$, N$_2$, and NH, spanning $8$ to $14$ qubits and up to $6{,}807$ CX gates under Jordan--Wigner, parity, and Bravyi--Kitaev mappings), MINIONs achieves both the fewest SWAPs and the lowest calibrated error on all $11$ circuits, on every device.

\subsection{Block encoding and QSVT}
\label{sec:block}
\begin{figure}[!htb]
\centering
\includegraphics[width=0.92\linewidth]{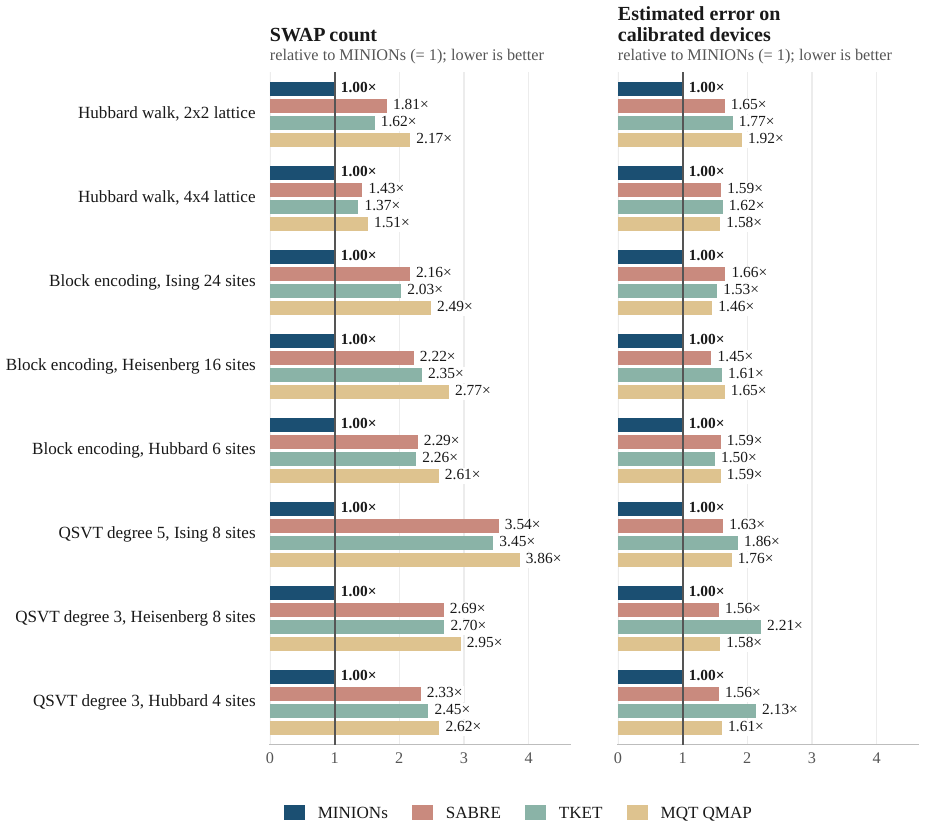}
\caption{Per-circuit block encoding and QSVT results relative to MINIONs~$= 1.00$ (lower is better) on uniform-edge Heron r1 SWAP count (left) and calibrated total error averaged across the four IBM QPUs (right).}
\label{fig:block}
\end{figure}

Block encodings and the quantum singular value transformation (QSVT)~\cite{gilyen2019qsvt} are core building blocks of fault-tolerant algorithms, producing long, dense circuits built from multi-controlled gates. We evaluate eight circuits (Fig.~\ref{fig:block}): one step of the qubitisation walk operator for the $2$D Fermi--Hubbard model~\cite{babbush2018encoding} on $2\times 2$ and $4\times 4$ lattices using Qualtran~\cite{harrigan2024qualtran}\footnote{Qualtran uncomputes logical ANDs via measurement and a classically controlled CZ. We retain the CZ unconditionally so the circuit remains unitary with the same two-qubit interactions.}, and PREPARE-SELECT-PREPARE block encodings of Ising, Heisenberg, and Fermi--Hubbard chains, standalone and inside QSVT at polynomial degree~$3$ or~$5$ using PennyLane~\cite{bergholm2018pennylane}. 

\FloatBarrier
\section{Discussion and future work}
\label{sec:limits}
\label{sec:conclusion}

Software compilation offers substantial gains in circuit depth and fidelity, even though each stage of the problem is NP-hard and relies on heuristics. We originally set out to train a reinforcement-learning agent for qubit routing, but studying existing classical compilers revealed wide room for improvement without machine learning. MINIONs takes a step in that direction by combining beam search, error-matched routing costs, commutation-aware dependency models, and recursive splitting into self-contained units. Even with these benchmark gains, however, the current router has several clear limitations.

First, \texttt{qiskit-add-swap} currently takes tens of seconds per circuit, making it much slower than Qiskit's one-to-two-second runs. Nearly all of that time is spent in randomised layout search, which we plan to accelerate in future releases. Second, beyond runtime, routing quality depends heavily on initial qubit placement, leaving substantial room to improve initial-layout heuristics. Third, benchmarking more diverse circuit families will help expose the failure modes of current heuristics and guide the community towards stronger compilers.

\bigskip
\noindent\textbf{Code:} The package and benchmark scripts are available at \href{https://github.com/mitra-subhadip/qiskit-add-swap}{https://github.com/mitra-subhadip/qiskit-add-swap}.

\vspace{0.5em}

\noindent\textbf{Acknowledgement:} We thank the Center for Quantum Science and Technology, International Institute of Information Technology Hyderabad for computing support. We also acknowledge support from the Ministry of Electronics and Information Technology (MeitY), Government of India, under Grant No. 4(3)/2024-ITEA.

\vspace{0.5em}

\noindent\textbf{AI Disclosure:} The idea, the initial Python prototype of MINIONs, and the writing of this paper were done by the authors. Claude (Opus 5.5) was used to port the initial prototype from Python to Rust, and Gemini 4 Neon was used to generate the TikZ diagrams.

\bibliographystyle{apsrev4-2}
{\small\bibliography{references}}

\appendix
\section{Benchmark circuits}
\label{sec:all}

The tables below list all the circuits used in the benchmark. The lowest value of each row, or of each device within a row, is bold. Where shown, CX denotes the original two-qubit gate count, uniform-edge runs use the Heron r1 coupling graph, and \texttt{n/a} marks circuits that exceed a processor's active qubit count.

{\small\setlength{\tabcolsep}{5pt}\renewcommand{\arraystretch}{0.97}
\renewcommand{\longcaption}{QUBIKOS: SWAP equivalents of every tool on every circuit as routed, beside the proven optimum. Circuit names give the device, the optimum and the number of two-qubit gates.\label{tab:qubikos-all}}
\begin{longtable}{@{}lrr rrrr@{}}
\caption{\longcaption} \\
\toprule
 & & & \multicolumn{4}{c}{SWAP equivalents} \\
\cmidrule(l){4-7}
Circuit & CX & Optimum & MINIONs & SABRE & TKET & QMAP \\
\midrule
\endfirsthead
\toprule
 & & & \multicolumn{4}{c}{SWAP equivalents} \\
\cmidrule(l){4-7}
Circuit & CX & Optimum & MINIONs & SABRE & TKET & QMAP \\
\midrule
\endhead
\bottomrule
\endfoot
\multicolumn{7}{@{}l}{\textit{Aspen-4 (16 qubits)}} \\*
Aspen-4\_10\_300\_0 & 300 & 10 & \textbf{10} & \textbf{10} & 13 & 199 \\
Aspen-4\_10\_300\_1 & 300 & 10 & \textbf{10} & \textbf{10} & 11 & 205 \\
Aspen-4\_15\_300\_0 & 300 & 15 & \textbf{15} & \textbf{15} & 58 & 147 \\
Aspen-4\_15\_300\_1 & 300 & 15 & \textbf{15} & \textbf{15} & 119 & 188 \\
Aspen-4\_20\_300\_0 & 300 & 20 & \textbf{20} & 83 & 99 & 226 \\
Aspen-4\_20\_300\_1 & 300 & 20 & \textbf{20} & \textbf{20} & 23 & 181 \\
Aspen-4\_5\_300\_0 & 300 & 5 & \textbf{5} & \textbf{5} & 60 & 74 \\
Aspen-4\_5\_300\_1 & 300 & 5 & \textbf{5} & 22 & \textbf{5} & 35 \\
\addlinespace[3pt]\multicolumn{7}{@{}l}{\textit{Sycamore (54 qubits)}} \\*
Sycamore\_10\_1500\_0 & 1{,}500 & 10 & \textbf{9} & 480 & 695 & 1{,}007 \\
Sycamore\_10\_1500\_1 & 1{,}500 & 10 & \textbf{11} & 24 & 932 & 1{,}465 \\
Sycamore\_15\_1500\_0 & 1{,}500 & 15 & \textbf{15} & 442 & 1{,}141 & 1{,}694 \\
Sycamore\_15\_1500\_1 & 1{,}500 & 15 & \textbf{15} & 466 & 1{,}330 & 1{,}575 \\
Sycamore\_20\_1500\_0 & 1{,}500 & 20 & \textbf{19} & 199 & 178 & 1{,}451 \\
Sycamore\_20\_1500\_1 & 1{,}500 & 20 & \textbf{20} & 26 & 1{,}382 & 2{,}116 \\
Sycamore\_5\_1500\_0 & 1{,}500 & 5 & \textbf{5} & 329 & 748 & 674 \\
Sycamore\_5\_1500\_1 & 1{,}500 & 5 & \textbf{5} & 419 & 816 & 1{,}063 \\
\addlinespace[3pt]\multicolumn{7}{@{}l}{\textit{Rochester (53 qubits)}} \\*
Rochester\_10\_1500\_0 & 1{,}500 & 10 & \textbf{10} & 663 & 1{,}870 & 2{,}192 \\
Rochester\_10\_1500\_1 & 1{,}500 & 10 & \textbf{10} & 785 & 683 & 2{,}133 \\
Rochester\_15\_1500\_0 & 1{,}500 & 15 & \textbf{15} & 904 & 1{,}607 & 2{,}229 \\
Rochester\_15\_1500\_1 & 1{,}500 & 15 & \textbf{15} & 832 & 1{,}209 & 2{,}271 \\
Rochester\_20\_1500\_0 & 1{,}500 & 20 & \textbf{20} & 1{,}146 & 749 & 2{,}426 \\
Rochester\_20\_1500\_1 & 1{,}500 & 20 & \textbf{20} & 1{,}009 & 1{,}925 & 2{,}323 \\
Rochester\_5\_1500\_0 & 1{,}500 & 5 & \textbf{5} & 641 & 807 & 1{,}420 \\
Rochester\_5\_1500\_1 & 1{,}500 & 5 & \textbf{5} & 616 & 1{,}165 & 1{,}366 \\
\addlinespace[3pt]\multicolumn{7}{@{}l}{\textit{Eagle (127 qubits)}} \\*
Eagle\_10\_4000\_0 & 4{,}000 & 10 & \textbf{10} & 3{,}912 & 6{,}740 & 8{,}524 \\
Eagle\_10\_4000\_1 & 4{,}000 & 10 & \textbf{10} & 3{,}906 & 6{,}866 & 7{,}018 \\
Eagle\_15\_4000\_0 & 4{,}000 & 15 & \textbf{15} & 4{,}877 & 8{,}936 & 11{,}224 \\
Eagle\_15\_4000\_1 & 4{,}000 & 15 & \textbf{15} & 4{,}677 & 8{,}587 & 10{,}681 \\
Eagle\_20\_4000\_0 & 4{,}000 & 20 & \textbf{20} & 4{,}470 & 9{,}516 & 11{,}359 \\
Eagle\_20\_4000\_1 & 4{,}000 & 20 & \textbf{20} & 5{,}308 & 9{,}232 & 12{,}410 \\
Eagle\_5\_4000\_0 & 4{,}000 & 5 & \textbf{5} & 3{,}386 & 6{,}196 & 6{,}509 \\
Eagle\_5\_4000\_1 & 4{,}000 & 5 & \textbf{5} & 3{,}008 & 5{,}953 & 6{,}537 \\
\end{longtable}

\renewcommand{\longcaption}{QUEKO: SWAP equivalents of every tool on every circuit; the optimum is zero.\label{tab:queko-all}}
\begin{longtable}{@{}lrrr rrrr@{}}
\caption{\longcaption} \\
\toprule
 & & & Optimal & \multicolumn{4}{c}{SWAP equivalents (optimum: 0)} \\
\cmidrule(l){5-8}
Circuit & Qubits & CX & depth & MINIONs & SABRE & TKET & QMAP \\
\midrule
\endfirsthead
\toprule
 & & & Optimal & \multicolumn{4}{c}{SWAP equivalents (optimum: 0)} \\
\cmidrule(l){5-8}
Circuit & Qubits & CX & depth & MINIONs & SABRE & TKET & QMAP \\
\midrule
\endhead
\bottomrule
\endfoot
\multicolumn{8}{@{}l}{\textit{Aspen-4}} \\*
16QBT\_05CYC\_TFL\_0 & 16 & 7 & 5 & \textbf{0} & \textbf{0} & \textbf{0} & 0.3 \\
16QBT\_100CYC\_QSE\_0 & 16 & 158 & 100 & \textbf{0} & \textbf{0} & \textbf{0} & 91 \\
16QBT\_15CYC\_TFL\_0 & 16 & 20 & 15 & \textbf{0} & \textbf{0} & \textbf{0} & 16.7 \\
16QBT\_25CYC\_TFL\_0 & 16 & 26 & 25 & \textbf{0} & \textbf{0} & \textbf{0} & 13 \\
16QBT\_300CYC\_QSE\_0 & 16 & 354 & 300 & \textbf{0} & \textbf{0} & \textbf{0} & 133 \\
16QBT\_35CYC\_TFL\_0 & 16 & 43 & 35 & \textbf{0} & \textbf{0} & \textbf{0} & 36 \\
16QBT\_45CYC\_TFL\_0 & 16 & 44 & 45 & \textbf{0} & \textbf{0} & \textbf{0} & 28.3 \\
16QBT\_500CYC\_QSE\_0 & 16 & 676 & 500 & \textbf{0} & \textbf{0} & \textbf{0} & 260 \\
16QBT\_900CYC\_QSE\_0 & 16 & 1144 & 900 & \textbf{0} & \textbf{0} & \textbf{0} & 391 \\
\addlinespace[3pt]\multicolumn{8}{@{}l}{\textit{Rochester}} \\*
53QBT\_100CYC\_QSE\_0 & 53 & 465 & 100 & \textbf{0} & \textbf{0} & \textbf{0} & 918 \\
53QBT\_300CYC\_QSE\_0 & 53 & 1231 & 300 & \textbf{0} & \textbf{0} & \textbf{0} & 2{,}145 \\
53QBT\_500CYC\_QSE\_0 & 53 & 2121 & 500 & \textbf{0} & \textbf{0} & 8.3 & 2{,}426 \\
53QBT\_900CYC\_QSE\_0 & 53 & 3791 & 900 & \textbf{0} & \textbf{0} & \textbf{0} & 5{,}112 \\
\addlinespace[3pt]\multicolumn{8}{@{}l}{\textit{Sycamore}} \\*
54QBT\_05CYC\_QSE\_0 & 54 & 44 & 5 & \textbf{0} & \textbf{0} & \textbf{0} & 43.3 \\
54QBT\_100CYC\_QSE\_0 & 54 & 646 & 100 & \textbf{0} & \textbf{0} & 31.7 & 821 \\
54QBT\_15CYC\_QSE\_0 & 54 & 104 & 15 & \textbf{0} & \textbf{0} & \textbf{0} & 159 \\
54QBT\_25CYC\_QSE\_0 & 54 & 192 & 25 & \textbf{0} & \textbf{0} & 0.3 & 314 \\
54QBT\_300CYC\_QSE\_0 & 54 & 1914 & 300 & \textbf{0} & \textbf{0} & \textbf{0} & 2{,}332 \\
54QBT\_35CYC\_QSE\_0 & 54 & 228 & 35 & \textbf{0} & \textbf{0} & 6.3 & 331 \\
54QBT\_45CYC\_QSE\_0 & 54 & 319 & 45 & \textbf{0} & \textbf{0} & 16.3 & 423 \\
54QBT\_500CYC\_QSE\_0 & 54 & 3164 & 500 & \textbf{0} & \textbf{0} & 4.3 & 3{,}045 \\
54QBT\_900CYC\_QSE\_0 & 54 & 5716 & 900 & \textbf{0} & \textbf{0} & 6.3 & 6{,}951 \\
\addlinespace[3pt]\multicolumn{8}{@{}l}{\textit{Tokyo}} \\*
20QBT\_100CYC\_QSE\_0 & 20 & 254 & 100 & \textbf{0} & \textbf{0} & \textbf{0} & 144 \\
20QBT\_300CYC\_QSE\_0 & 20 & 796 & 300 & \textbf{0} & \textbf{0} & \textbf{0} & 362 \\
20QBT\_500CYC\_QSE\_0 & 20 & 1338 & 500 & \textbf{0} & \textbf{0} & \textbf{0} & 660 \\
20QBT\_900CYC\_QSE\_0 & 20 & 2360 & 900 & \textbf{0} & \textbf{0} & \textbf{0} & 598 \\
\end{longtable}

\renewcommand{\longcaption}{Benchpress with uniform edges: SWAP equivalents.\label{tab:benchpress-uniform}}
\begin{longtable}{@{}lrr rrrr@{}}
\caption{\longcaption} \\
\toprule
 & & & \multicolumn{4}{c}{SWAP equivalents} \\
\cmidrule(l){4-7}
Circuit & Qubits & CX & MINIONs & SABRE & TKET & QMAP \\
\midrule
\endfirsthead
\toprule
 & & & \multicolumn{4}{c}{SWAP equivalents} \\
\cmidrule(l){4-7}
Circuit & Qubits & CX & MINIONs & SABRE & TKET & QMAP \\
\midrule
\endhead
\bottomrule
\endfoot
Bernstein--Vazirani, 100 qubits & 100 & 99 & 71.3 & 152 & 651 & \textbf{60.3} \\
Quantum volume, 100 qubits & 100 & 14{,}907 & \textbf{29{,}049} & 30{,}050 & 42{,}134 & --- \\
Circular SU(2), 100 qubits & 100 & 300 & \textbf{156} & 355 & 471 & 187 \\
Circular SU(2), 89 qubits & 89 & 267 & \textbf{94} & 360 & 438 & 172 \\
Random Clifford, 100 qubits & 100 & 5{,}176 & \textbf{17{,}999} & 19{,}323 & 21{,}238 & 21{,}889 \\
GF($2^5$) multiplier, 15 qubits & 15 & 154 & \textbf{52} & 76 & 128 & 115 \\
Modular adder, 28 qubits & 28 & 1{,}702 & \textbf{291} & 796 & 1{,}388 & 1{,}269 \\
QAOA, 100 qubits & 100 & 1{,}176 & \textbf{2{,}098} & 2{,}790 & 3{,}725 & 3{,}586 \\
Carry-lookahead comparator, 24 qubits & 24 & 174 & \textbf{32} & 69.7 & 57.3 & 96.3 \\
Carry-lookahead mod adder, 26 qubits & 26 & 366 & \textbf{135} & 151 & 230 & 303 \\
QFT, 100 qubits & 100 & 2{,}740 & \textbf{1{,}713} & 2{,}259 & 3{,}056 & 2{,}748 \\
Square Heisenberg, 100 qubits & 100 & 540 & \textbf{287} & 405 & 609 & 360 \\
\end{longtable}

\renewcommand{\longcaption}{MQT Bench with uniform edges: SWAP equivalents.\label{tab:mqt-uniform}}
\begin{longtable}{@{}lrr rrrr@{}}
\caption{\longcaption} \\
\toprule
 & & & \multicolumn{4}{c}{SWAP equivalents} \\
\cmidrule(l){4-7}
Circuit & Qubits & CX & MINIONs & SABRE & TKET & QMAP \\
\midrule
\endfirsthead
\toprule
 & & & \multicolumn{4}{c}{SWAP equivalents} \\
\cmidrule(l){4-7}
Circuit & Qubits & CX & MINIONs & SABRE & TKET & QMAP \\
\midrule
\endhead
\bottomrule
\endfoot
Amplitude estimation, 16 qubits & 16 & 258 & \textbf{50.3} & 112 & 212 & 139 \\
Amplitude estimation, 32 qubits & 32 & 762 & \textbf{337} & 490 & 655 & 604 \\
Deutsch--Jozsa, 16 qubits & 16 & 15 & \textbf{4.3} & 5.7 & 18.7 & 11.7 \\
Deutsch--Jozsa, 32 qubits & 32 & 31 & \textbf{9} & 33.7 & 137 & 23.7 \\
Deutsch--Jozsa, 64 qubits & 64 & 63 & 52 & 87 & 502 & \textbf{40.7} \\
GHZ state, 16 qubits & 16 & 15 & \textbf{0} & \textbf{0} & \textbf{0} & 1.3 \\
GHZ state, 32 qubits & 32 & 31 & \textbf{0} & \textbf{0} & \textbf{0} & 7.7 \\
GHZ state, 64 qubits & 64 & 63 & \textbf{0} & \textbf{0} & \textbf{0} & 18 \\
Graph state, 16 qubits & 16 & 16 & \textbf{6} & 12.7 & 12.7 & 29.7 \\
Graph state, 32 qubits & 32 & 32 & \textbf{7} & 38.3 & 31.7 & 57 \\
Graph state, 64 qubits & 64 & 64 & 21.7 & 75.7 & \textbf{15.7} & 178 \\
QAOA, 16 qubits & 16 & 228 & \textbf{58} & 138 & 162 & 209 \\
QAOA, 32 qubits & 32 & 884 & \textbf{435} & 731 & 1{,}059 & 1{,}058 \\
QAOA, 64 qubits & 64 & 3{,}920 & \textbf{2{,}870} & 3{,}781 & 5{,}101 & 4{,}811 \\
QFT, 16 qubits & 16 & 238 & \textbf{28.7} & 71 & 140 & 112 \\
QFT, 32 qubits & 32 & 686 & \textbf{206} & 296 & 479 & 421 \\
QFT, 64 qubits & 64 & 1{,}582 & \textbf{824} & 1{,}011 & 1{,}456 & 1{,}220 \\
QFT, entangled, 16 qubits & 16 & 253 & \textbf{35} & 59 & 149 & 106 \\
QFT, entangled, 32 qubits & 32 & 717 & \textbf{228} & 313 & 649 & 457 \\
QFT, entangled, 64 qubits & 64 & 1{,}645 & \textbf{948} & 961 & 1{,}508 & 1{,}440 \\
QNN, 16 qubits & 16 & 15 & \textbf{0} & \textbf{0} & \textbf{0} & 1.3 \\
QNN, 32 qubits & 32 & 31 & \textbf{0} & \textbf{0} & \textbf{0} & 7.7 \\
QNN, 64 qubits & 64 & 63 & \textbf{0} & \textbf{0} & \textbf{0} & 18 \\
Phase estimation, 16 qubits & 16 & 239 & \textbf{32} & 62.3 & 104 & 123 \\
Phase estimation, 32 qubits & 32 & 719 & \textbf{229} & 408 & 563 & 568 \\
Phase estimation, 64 qubits & 64 & 1{,}679 & \textbf{891} & 966 & 1{,}927 & 1{,}238 \\
W state, 16 qubits & 16 & 30 & \textbf{0} & \textbf{0} & \textbf{0} & 1.7 \\
W state, 32 qubits & 32 & 62 & \textbf{0} & \textbf{0} & \textbf{0} & 17.7 \\
W state, 64 qubits & 64 & 126 & \textbf{0} & \textbf{0} & 25 & 40.7 \\
\end{longtable}

\renewcommand{\longcaption}{IonQ application benchmarks with uniform edges: SWAP equivalents.\label{tab:ionq-uniform}}
\begin{longtable}{@{}lrr rrrr@{}}
\caption{\longcaption} \\
\toprule
 & & & \multicolumn{4}{c}{SWAP equivalents} \\
\cmidrule(l){4-7}
Circuit & Qubits & CX & MINIONs & SABRE & TKET & QMAP \\
\midrule
\endfirsthead
\toprule
 & & & \multicolumn{4}{c}{SWAP equivalents} \\
\cmidrule(l){4-7}
Circuit & Qubits & CX & MINIONs & SABRE & TKET & QMAP \\
\midrule
\endhead
\bottomrule
\endfoot
\multicolumn{7}{@{}l}{\textit{Hidden shift}} \\*
CX ladder, 30 qubits & 30 & 86 & \textbf{37.7} & 68 & 56.3 & 61.3 \\
CCX ladder, 30 qubits & 30 & 318 & \textbf{183} & 223 & 269 & 389 \\
Multi-controlled X, 30 qubits & 30 & 408 & \textbf{319} & 443 & 466 & 564 \\
Random, 24 qubits, 50 CX & 24 & 208 & \textbf{257} & 324 & 399 & 433 \\
Random, 36 qubits, 50 CX & 36 & 220 & \textbf{341} & 400 & 600 & 543 \\
Random, 36 qubits, 100 CX & 36 & 420 & \textbf{763} & 956 & 1{,}247 & 1{,}127 \\
\addlinespace[3pt]\multicolumn{7}{@{}l}{\textit{QFT}} \\*
Cosine QFT, 16 qubits & 16 & 540 & \textbf{154} & 197 & 330 & 348 \\
Cosine QFT, 24 qubits & 24 & 1{,}020 & \textbf{371} & 626 & 836 & 896 \\
Cosine QFT, 32 qubits & 32 & 1{,}500 & \textbf{818} & 1{,}155 & 1{,}419 & 1{,}141 \\
Hidden-phase QFT, 17 qubits & 17 & 582 & \textbf{155} & 251 & 326 & 437 \\
Hidden-phase QFT, 25 qubits & 25 & 1{,}090 & \textbf{434} & 554 & 1{,}000 & 993 \\
Hidden-phase QFT, 33 qubits & 33 & 1{,}566 & \textbf{826} & 1{,}177 & 1{,}421 & 1{,}472 \\
\addlinespace[3pt]\multicolumn{7}{@{}l}{\textit{LR-QAOA MaxCut}} \\*
3-regular, 24 nodes & 24 & 360 & \textbf{85.3} & 272 & 407 & 464 \\
3-regular, 36 nodes & 36 & 540 & \textbf{267} & 537 & 894 & 944 \\
4-regular, 24 nodes & 24 & 480 & \textbf{203} & 462 & 593 & 611 \\
4-regular, 36 nodes & 36 & 720 & \textbf{595} & 1{,}077 & 1{,}280 & 1{,}274 \\
Fully connected, 12 nodes & 12 & 660 & \textbf{83.7} & 340 & 322 & 436 \\
Fully connected, 16 nodes & 16 & 1{,}190 & \textbf{176} & 741 & 811 & 990 \\
\addlinespace[3pt]\multicolumn{7}{@{}l}{\textit{Quantum copula}} \\*
All-to-all, 15 qubits & 15 & 210 & \textbf{34.3} & 54 & 91 & 80 \\
All-to-all, 24 qubits & 24 & 546 & \textbf{102} & 124 & 209 & 271 \\
All-to-all, 30 qubits & 30 & 868 & \textbf{165} & 166 & 341 & 484 \\
Local, 30 qubits & 30 & 67 & \textbf{47.3} & 64.3 & 107 & 93.3 \\
\addlinespace[3pt]\multicolumn{7}{@{}l}{\textit{pUCCD VQE}} \\*
H10 chain & 10 & 50 & \textbf{7.7} & 9.7 & 25.7 & 22.7 \\
H14 chain & 14 & 98 & \textbf{15.7} & 26.3 & 59.7 & 73.3 \\
H18 chain & 18 & 162 & \textbf{26.3} & 44.3 & 97.7 & 140 \\
\addlinespace[3pt]\multicolumn{7}{@{}l}{\textit{Lattice QCD}} \\*
$m$ = 0, 32 qubits & 32 & 534 & \textbf{400} & 566 & 733 & 770 \\
$m$ = 1.7, 32 qubits & 32 & 534 & \textbf{400} & 566 & 733 & 770 \\
\addlinespace[3pt]\multicolumn{7}{@{}l}{\textit{Amplitude amplification}} \\*
Fixed-point, 11 qubits & 11 & 914 & \textbf{101} & 228 & 338 & 582 \\
\addlinespace[3pt]\multicolumn{7}{@{}l}{\textit{QCNN}} \\*
9 qubits & 9 & 38 & \textbf{5} & 5.7 & 9.3 & 6 \\
16 qubits & 16 & 66 & \textbf{11.7} & 15.3 & 25 & 16 \\
\addlinespace[3pt]\multicolumn{7}{@{}l}{\textit{Image loading}} \\*
MNIST digit, 10 qubits & 10 & 136 & \textbf{0} & \textbf{0} & \textbf{0} & 0.3 \\
ImageNet sketch, 12 qubits & 12 & 355 & \textbf{0} & \textbf{0} & \textbf{0} & 1.7 \\
\end{longtable}

\renewcommand{\longcaption}{Hamiltonian simulation with uniform edges: SWAP equivalents.\label{tab:hamsim-uniform}}
\begin{longtable}{@{}lrr rrrr@{}}
\caption{\longcaption} \\
\toprule
 & & & \multicolumn{4}{c}{SWAP equivalents} \\
\cmidrule(l){4-7}
Circuit & Qubits & CX & MINIONs & SABRE & TKET & QMAP \\
\midrule
\endfirsthead
\toprule
 & & & \multicolumn{4}{c}{SWAP equivalents} \\
\cmidrule(l){4-7}
Circuit & Qubits & CX & MINIONs & SABRE & TKET & QMAP \\
\midrule
\endhead
\bottomrule
\endfoot
\multicolumn{7}{@{}l}{\textit{Bose--Hubbard}} \\*
1D open chain, 12 sites, unary & 48 & 2{,}970 & \textbf{462} & 576 & 536 & 483 \\
1D ring, 14 sites, binary & 28 & 1{,}058 & \textbf{35.7} & 59 & 45.3 & 70.3 \\
1D ring, 24 sites, binary & 48 & 1{,}818 & \textbf{47} & 107 & 71.7 & 110 \\
1D ring, 46 sites, Gray & 92 & 3{,}261 & \textbf{576} & 968 & 743 & 991 \\
1D ring, 60 sites, binary & 120 & 4{,}554 & 274 & 462 & 305 & \textbf{267} \\
2D triangular 3$\times$5, Gray & 28 & 1{,}885 & \textbf{456} & 703 & 667 & 731 \\
2D grid 7$\times$7, Gray & 98 & 5{,}714 & \textbf{1{,}703} & 3{,}213 & 2{,}412 & 2{,}999 \\
3D grid 2$\times$2$\times$2, unary & 32 & 3{,}150 & \textbf{589} & 680 & 885 & 777 \\
\addlinespace[3pt]\multicolumn{7}{@{}l}{\textit{Ising}} \\*
TFIM ring, 16 sites & 16 & 32 & \textbf{5.3} & 14.7 & 12 & 13.3 \\
TFIM ring, 26 sites & 26 & 52 & \textbf{3} & 24.3 & 21 & 9 \\
TFIM 2D grid 5$\times$15 & 75 & 260 & \textbf{115} & 293 & 330 & 428 \\
TFIM 2D triangular 13$\times$13 & 91 & 546 & \textbf{351} & 834 & 809 & 814 \\
Google time crystal, 16-qubit chain & 16 & 600 & \textbf{0} & \textbf{0} & \textbf{0} & \textbf{0} \\
IBM kicked Ising, 127 qubits & 127 & 720 & 925 & \textbf{820} & 3{,}097 & 1{,}910 \\
\addlinespace[3pt]\multicolumn{7}{@{}l}{\textit{Fermi--Hubbard}} \\*
Google, 8 sites, 5 Trotter steps & 16 & 240 & 78.3 & \textbf{77} & 176 & 157 \\
Google, 8 sites, 20 Trotter steps & 16 & 900 & 289 & \textbf{287} & 393 & 597 \\
HamLib ring, 50 sites, JW & 100 & 684 & \textbf{305} & 832 & 390 & 1{,}030 \\
\addlinespace[3pt]\multicolumn{7}{@{}l}{\textit{Molecules}} \\*
H$_2$, JW & 8 & 883 & \textbf{104} & 169 & 165 & 149 \\
BH, JW & 10 & 1{,}522 & \textbf{257} & 498 & 631 & 666 \\
OH, JW (10 qubits) & 10 & 1{,}522 & \textbf{257} & 498 & 631 & 666 \\
HF, parity & 10 & 1{,}633 & \textbf{203} & 387 & 471 & 391 \\
HF, Bravyi--Kitaev & 12 & 3{,}165 & \textbf{943} & 1{,}499 & 1{,}499 & 1{,}717 \\
OH, JW (12 qubits) & 12 & 3{,}197 & \textbf{510} & 903 & 2{,}484 & 967 \\
OH, parity & 12 & 3{,}299 & \textbf{475} & 738 & 1{,}566 & 943 \\
Li$_2$, JW & 14 & 3{,}942 & \textbf{812} & 1{,}109 & 2{,}180 & 1{,}417 \\
N$_2$, parity & 14 & 3{,}558 & \textbf{923} & 1{,}715 & 1{,}909 & 1{,}598 \\
NH, Bravyi--Kitaev & 14 & 6{,}366 & \textbf{2{,}232} & 3{,}066 & 3{,}590 & 3{,}482 \\
NH, JW & 14 & 6{,}807 & \textbf{1{,}581} & 2{,}579 & 3{,}890 & 3{,}383 \\
\end{longtable}

\renewcommand{\longcaption}{Benchpress on calibrated Heron r1 (Torino) and Heron r2 (Marrakesh): total estimated error.\label{tab:benchpress-calibrated}}
\begin{longtable}{@{}l rrrr rrrr@{}}
\caption{\longcaption} \\
\toprule
 & \multicolumn{4}{c}{Heron r1 (Torino)} & \multicolumn{4}{c}{Heron r2 (Marrakesh)} \\
\cmidrule(lr){2-5}\cmidrule(lr){6-9}
Circuit & MINIONs & SABRE & TKET & QMAP & MINIONs & SABRE & TKET & QMAP \\
\midrule
\endfirsthead
\toprule
 & \multicolumn{4}{c}{Heron r1 (Torino)} & \multicolumn{4}{c}{Heron r2 (Marrakesh)} \\
\cmidrule(lr){2-5}\cmidrule(lr){6-9}
Circuit & MINIONs & SABRE & TKET & QMAP & MINIONs & SABRE & TKET & QMAP \\
\midrule
\endhead
\bottomrule
\endfoot
Bernstein--Vazirani, 100 qubits & 27.1 & 36.2 & 48.9 & \textbf{23.6} & \textbf{22.6} & 28.6 & 36.3 & 22.9 \\
Quantum volume, 100 qubits & \textbf{1{,}233} & 1{,}344 & 2{,}450 & --- & \textbf{843} & 992 & 1{,}954 & --- \\
Circular SU(2), 100 qubits & \textbf{53.4} & 84.1 & 89.0 & 59.3 & \textbf{42.0} & 80.4 & 57.0 & 44.5 \\
Circular SU(2), 89 qubits & \textbf{32.6} & 73.8 & 76.2 & 48.1 & \textbf{30.5} & 63.3 & 46.4 & 33.1 \\
Random Clifford, 100 qubits & \textbf{1{,}517} & 1{,}714 & 1{,}993 & 2{,}262 & \textbf{1{,}136} & 1{,}300 & 1{,}631 & 1{,}703 \\
GF($2^5$) multiplier, 15 qubits & \textbf{3.06} & 3.75 & 4.34 & 5.63 & \textbf{1.62} & 2.42 & 4.19 & 3.13 \\
Modular adder, 28 qubits & \textbf{43.0} & 66.9 & 92.9 & 84.7 & \textbf{30.2} & 56.5 & 88.3 & 64.8 \\
QAOA, 100 qubits & \textbf{115} & 157 & 242 & 256 & \textbf{87.2} & 121 & 166 & 189 \\
Carry-lookahead comparator, 24 qubits & \textbf{2.99} & 3.80 & 3.40 & 5.19 & \textbf{1.88} & 2.25 & 2.87 & 4.19 \\
Carry-lookahead mod adder, 26 qubits & \textbf{6.97} & 7.98 & 9.13 & 13.4 & \textbf{4.62} & 6.70 & 12.4 & 9.03 \\
QFT, 100 qubits & \textbf{135} & 159 & 243 & 140 & \textbf{99.7} & 126 & 149 & 181 \\
Square Heisenberg, 100 qubits & \textbf{33.9} & 42.9 & 53.8 & 59.8 & \textbf{23.7} & 28.3 & 49.0 & 32.0 \\
\end{longtable}

\renewcommand{\longcaption}{Benchpress on calibrated Eagle r3 (Kyiv) and Nighthawk r2 (Chicago): total estimated error.\label{tab:benchpress-calibrated-2}}
\begin{longtable}{@{}l rrrr rrrr@{}}
\caption{\longcaption} \\
\toprule
 & \multicolumn{4}{c}{Eagle r3 (Kyiv)} & \multicolumn{4}{c}{Nighthawk r2 (Chicago)} \\
\cmidrule(lr){2-5}\cmidrule(lr){6-9}
Circuit & MINIONs & SABRE & TKET & QMAP & MINIONs & SABRE & TKET & QMAP \\
\midrule
\endfirsthead
\toprule
 & \multicolumn{4}{c}{Eagle r3 (Kyiv)} & \multicolumn{4}{c}{Nighthawk r2 (Chicago)} \\
\cmidrule(lr){2-5}\cmidrule(lr){6-9}
Circuit & MINIONs & SABRE & TKET & QMAP & MINIONs & SABRE & TKET & QMAP \\
\midrule
\endhead
\bottomrule
\endfoot
Bernstein--Vazirani, 100 qubits & 121 & 164 & 157 & \textbf{102} & \textbf{13.0} & 25.0 & 26.5 & 13.0 \\
Quantum volume, 100 qubits & \textbf{3{,}995} & 4{,}354 & 9{,}322 & --- & \textbf{536} & 1{,}291 & 1{,}499 & --- \\
Circular SU(2), 100 qubits & \textbf{186} & 430 & 253 & 260 & \textbf{13.8} & 16.0 & 22.6 & 28.0 \\
Circular SU(2), 89 qubits & 175 & 350 & 218 & \textbf{174} & \textbf{12.3} & 30.1 & 18.6 & 25.7 \\
Random Clifford, 100 qubits & \textbf{7{,}086} & 8{,}087 & 9{,}772 & 10{,}250 & \textbf{751} & 1{,}246 & 1{,}089 & 1{,}748 \\
GF($2^5$) multiplier, 15 qubits & \textbf{8.11} & 10.8 & 16.7 & 13.2 & \textbf{1.09} & 1.43 & 6.19 & 2.63 \\
Modular adder, 28 qubits & \textbf{164} & 351 & 428 & 365 & \textbf{20.0} & 32.5 & 167 & 65.4 \\
QAOA, 100 qubits & \textbf{447} & 666 & 1{,}019 & 1{,}138 & \textbf{50.4} & 128 & 144 & 161 \\
Carry-lookahead comparator, 24 qubits & \textbf{7.60} & 11.7 & 11.2 & 15.8 & \textbf{1.13} & 1.56 & 2.80 & 4.13 \\
Carry-lookahead mod adder, 26 qubits & \textbf{22.0} & 39.4 & 43.1 & 49.8 & \textbf{3.06} & 4.33 & 4.41 & 12.7 \\
QFT, 100 qubits & \textbf{517} & 746 & 1{,}228 & 730 & \textbf{73.4} & 144 & 150 & 286 \\
Square Heisenberg, 100 qubits & \textbf{115} & 168 & 222 & 218 & \textbf{13.1} & 15.0 & 30.8 & 43.6 \\
\end{longtable}

\renewcommand{\longcaption}{MQT Bench on calibrated Heron r1 (Torino) and Heron r2 (Marrakesh): total estimated error.\label{tab:mqt-calibrated}}
\begin{longtable}{@{}l rrrr rrrr@{}}
\caption{\longcaption} \\
\toprule
 & \multicolumn{4}{c}{Heron r1 (Torino)} & \multicolumn{4}{c}{Heron r2 (Marrakesh)} \\
\cmidrule(lr){2-5}\cmidrule(lr){6-9}
Circuit & MINIONs & SABRE & TKET & QMAP & MINIONs & SABRE & TKET & QMAP \\
\midrule
\endfirsthead
\toprule
 & \multicolumn{4}{c}{Heron r1 (Torino)} & \multicolumn{4}{c}{Heron r2 (Marrakesh)} \\
\cmidrule(lr){2-5}\cmidrule(lr){6-9}
Circuit & MINIONs & SABRE & TKET & QMAP & MINIONs & SABRE & TKET & QMAP \\
\midrule
\endhead
\bottomrule
\endfoot
Amplitude estimation, 16 qubits & \textbf{3.59} & 6.01 & 10.3 & 6.64 & \textbf{2.41} & 3.06 & 4.77 & 6.31 \\
Amplitude estimation, 32 qubits & \textbf{18.6} & 28.3 & 38.2 & 31.7 & \textbf{12.3} & 16.4 & 24.8 & 44.8 \\
Deutsch--Jozsa, 16 qubits & \textbf{0.81} & 0.92 & 2.82 & 1.55 & \textbf{0.40} & 0.43 & 1.27 & 0.58 \\
Deutsch--Jozsa, 32 qubits & \textbf{2.43} & 3.50 & 5.90 & 4.73 & \textbf{1.87} & 2.75 & 2.42 & 2.73 \\
Deutsch--Jozsa, 64 qubits & \textbf{11.8} & 16.1 & 24.9 & 11.8 & \textbf{8.01} & 10.5 & 12.3 & 8.58 \\
GHZ state, 16 qubits & \textbf{0.53} & 0.53 & 0.60 & 0.94 & \textbf{0.21} & 0.21 & 0.25 & 0.24 \\
GHZ state, 32 qubits & \textbf{1.48} & 1.49 & 1.68 & 2.72 & \textbf{0.66} & 0.67 & 1.09 & 0.99 \\
GHZ state, 64 qubits & \textbf{4.43} & 4.74 & 4.77 & 8.62 & \textbf{2.47} & 2.71 & 2.67 & 5.89 \\
Graph state, 16 qubits & \textbf{0.49} & 0.76 & 1.82 & 1.44 & \textbf{0.19} & 0.22 & 0.58 & 0.57 \\
Graph state, 32 qubits & \textbf{1.15} & 2.01 & 2.95 & 3.66 & \textbf{0.65} & 1.23 & 1.14 & 2.13 \\
Graph state, 64 qubits & \textbf{3.34} & 6.08 & 4.88 & 13.7 & \textbf{2.03} & 3.99 & 4.22 & 7.27 \\
QAOA, 16 qubits & \textbf{3.27} & 4.62 & 9.28 & 7.68 & \textbf{1.76} & 2.70 & 6.73 & 5.16 \\
QAOA, 32 qubits & \textbf{20.4} & 27.7 & 44.9 & 57.3 & \textbf{17.6} & 22.5 & 39.9 & 36.9 \\
QAOA, 64 qubits & \textbf{136} & 194 & 298 & 392 & \textbf{108} & 141 & 214 & 444 \\
QFT, 16 qubits & \textbf{2.23} & 3.60 & 8.07 & 4.03 & \textbf{1.13} & 1.41 & 3.64 & 2.08 \\
QFT, 32 qubits & \textbf{9.57} & 15.6 & 31.4 & 13.9 & \textbf{5.57} & 8.80 & 18.8 & 8.50 \\
QFT, 64 qubits & \textbf{40.4} & 55.9 & 111 & 49.0 & \textbf{27.8} & 41.4 & 68.2 & 36.1 \\
QFT, entangled, 16 qubits & \textbf{2.22} & 3.72 & 8.29 & 4.04 & \textbf{1.18} & 2.42 & 5.79 & 2.15 \\
QFT, entangled, 32 qubits & \textbf{9.42} & 13.8 & 34.2 & 14.8 & \textbf{5.76} & 11.9 & 22.4 & 9.50 \\
QFT, entangled, 64 qubits & \textbf{40.9} & 56.0 & 101 & 53.2 & \textbf{30.3} & 51.5 & 84.8 & 94.8 \\
QNN, 16 qubits & \textbf{0.52} & \textbf{0.52} & 0.60 & 0.93 & \textbf{0.20} & 0.20 & 0.25 & 0.24 \\
QNN, 32 qubits & \textbf{1.47} & 1.52 & 1.80 & 2.68 & \textbf{0.66} & \textbf{0.66} & 1.08 & 0.97 \\
QNN, 64 qubits & \textbf{4.41} & 4.62 & 4.76 & 8.49 & \textbf{2.45} & 2.62 & 2.66 & 5.77 \\
Phase estimation, 16 qubits & \textbf{2.22} & 3.39 & 8.81 & 6.39 & \textbf{1.13} & 2.50 & 4.94 & 4.06 \\
Phase estimation, 32 qubits & \textbf{13.0} & 20.3 & 24.0 & 56.2 & \textbf{9.08} & 10.5 & 22.4 & 38.3 \\
Phase estimation, 64 qubits & \textbf{58.5} & 68.2 & 121 & 82.5 & \textbf{36.3} & 66.4 & 80.2 & 67.9 \\
W state, 16 qubits & 0.67 & \textbf{0.66} & \textbf{0.66} & 1.06 & 0.29 & \textbf{0.28} & 0.31 & 0.32 \\
W state, 32 qubits & \textbf{1.91} & 2.00 & 2.00 & 3.68 & \textbf{0.98} & \textbf{0.98} & 1.01 & 1.45 \\
W state, 64 qubits & \textbf{5.93} & 6.16 & 7.03 & 11.3 & \textbf{3.90} & 4.15 & 4.76 & 8.58 \\
\end{longtable}

\renewcommand{\longcaption}{MQT Bench on calibrated Eagle r3 (Kyiv) and Nighthawk r2 (Chicago): total estimated error.\label{tab:mqt-calibrated-2}}
\begin{longtable}{@{}l rrrr rrrr@{}}
\caption{\longcaption} \\
\toprule
 & \multicolumn{4}{c}{Eagle r3 (Kyiv)} & \multicolumn{4}{c}{Nighthawk r2 (Chicago)} \\
\cmidrule(lr){2-5}\cmidrule(lr){6-9}
Circuit & MINIONs & SABRE & TKET & QMAP & MINIONs & SABRE & TKET & QMAP \\
\midrule
\endfirsthead
\toprule
 & \multicolumn{4}{c}{Eagle r3 (Kyiv)} & \multicolumn{4}{c}{Nighthawk r2 (Chicago)} \\
\cmidrule(lr){2-5}\cmidrule(lr){6-9}
Circuit & MINIONs & SABRE & TKET & QMAP & MINIONs & SABRE & TKET & QMAP \\
\midrule
\endhead
\bottomrule
\endfoot
Amplitude estimation, 16 qubits & \textbf{11.4} & 15.6 & 25.0 & 22.7 & \textbf{1.56} & 2.08 & 2.58 & 5.38 \\
Amplitude estimation, 32 qubits & \textbf{67.2} & 105 & 137 & 109 & \textbf{9.52} & 14.7 & 23.3 & 20.9 \\
Deutsch--Jozsa, 16 qubits & \textbf{1.43} & 2.36 & 2.17 & 2.25 & \textbf{0.27} & 0.36 & 0.53 & 0.75 \\
Deutsch--Jozsa, 32 qubits & \textbf{6.28} & 13.2 & 11.1 & 8.86 & \textbf{0.97} & 5.50 & 2.42 & 1.70 \\
Deutsch--Jozsa, 64 qubits & \textbf{36.3} & 72.5 & 64.4 & 41.3 & \textbf{4.19} & 16.4 & 9.36 & 5.02 \\
GHZ state, 16 qubits & \textbf{0.88} & 0.95 & 1.16 & 1.37 & \textbf{0.19} & 0.24 & 0.28 & 0.38 \\
GHZ state, 32 qubits & \textbf{3.41} & 3.66 & 4.34 & 4.99 & \textbf{0.59} & 0.90 & 1.38 & 1.01 \\
GHZ state, 64 qubits & \textbf{13.7} & 16.5 & 15.3 & 18.6 & \textbf{2.16} & 2.38 & 2.52 & 2.92 \\
Graph state, 16 qubits & \textbf{0.65} & 1.49 & 1.15 & 2.73 & \textbf{0.15} & 0.16 & 0.85 & 1.04 \\
Graph state, 32 qubits & \textbf{1.73} & 4.16 & 4.81 & 11.8 & \textbf{0.46} & 0.86 & 3.59 & 1.56 \\
Graph state, 64 qubits & \textbf{4.12} & 11.1 & 7.55 & 42.7 & \textbf{0.97} & 1.49 & 6.92 & 3.69 \\
QAOA, 16 qubits & \textbf{8.09} & 16.6 & 25.6 & 20.2 & \textbf{1.25} & 1.92 & 5.08 & 6.49 \\
QAOA, 32 qubits & \textbf{65.8} & 111 & 196 & 184 & \textbf{8.86} & 16.5 & 19.1 & 25.0 \\
QAOA, 64 qubits & \textbf{504} & 743 & 1{,}208 & 1{,}512 & \textbf{74.7} & 245 & 133 & 354 \\
QFT, 16 qubits & \textbf{5.16} & 7.78 & 14.3 & 12.3 & \textbf{0.97} & 1.39 & 5.21 & 5.14 \\
QFT, 32 qubits & \textbf{28.2} & 40.9 & 86.4 & 61.9 & \textbf{5.68} & 8.84 & 16.1 & 30.5 \\
QFT, 64 qubits & \textbf{110} & 222 & 469 & 251 & \textbf{28.3} & 56.1 & 50.5 & 104 \\
QFT, entangled, 16 qubits & \textbf{5.34} & 8.88 & 19.5 & 12.4 & \textbf{1.01} & 1.60 & 22.2 & 4.55 \\
QFT, entangled, 32 qubits & \textbf{24.7} & 48.0 & 106 & 79.6 & \textbf{5.76} & 11.0 & 17.6 & 24.4 \\
QFT, entangled, 64 qubits & \textbf{117} & 256 & 355 & 559 & \textbf{26.7} & 49.6 & 59.7 & 101 \\
QNN, 16 qubits & \textbf{0.88} & 1.26 & 1.16 & 1.36 & \textbf{0.18} & 0.21 & 0.30 & 0.38 \\
QNN, 32 qubits & \textbf{3.41} & 3.62 & 4.33 & 4.95 & \textbf{0.59} & 0.81 & 1.37 & 1.00 \\
QNN, 64 qubits & \textbf{13.7} & 15.8 & 15.3 & 18.4 & \textbf{2.15} & 2.33 & 2.51 & 2.91 \\
Phase estimation, 16 qubits & \textbf{6.61} & 11.8 & 21.5 & 15.1 & \textbf{1.27} & 1.84 & 2.56 & 3.92 \\
Phase estimation, 32 qubits & \textbf{34.3} & 57.4 & 83.1 & 64.8 & \textbf{6.72} & 12.1 & 13.8 & 22.1 \\
Phase estimation, 64 qubits & \textbf{175} & 314 & 591 & 419 & \textbf{30.3} & 179 & 52.5 & 86.1 \\
W state, 16 qubits & \textbf{1.09} & 1.44 & 1.35 & 1.89 & \textbf{0.24} & 0.30 & 0.29 & 0.55 \\
W state, 32 qubits & \textbf{4.07} & 4.33 & 5.02 & 6.44 & \textbf{0.84} & 1.18 & 1.07 & 1.46 \\
W state, 64 qubits & \textbf{16.0} & 18.5 & 27.3 & 22.1 & \textbf{3.29} & 3.56 & 6.47 & 4.52 \\
\end{longtable}

\renewcommand{\longcaption}{IonQ application benchmarks on calibrated Heron r1 (Torino) and Heron r2 (Marrakesh): total estimated error.\label{tab:ionq-calibrated}}
\begin{longtable}{@{}l rrrr rrrr@{}}
\caption{\longcaption} \\
\toprule
 & \multicolumn{4}{c}{Heron r1 (Torino)} & \multicolumn{4}{c}{Heron r2 (Marrakesh)} \\
\cmidrule(lr){2-5}\cmidrule(lr){6-9}
Circuit & MINIONs & SABRE & TKET & QMAP & MINIONs & SABRE & TKET & QMAP \\
\midrule
\endfirsthead
\toprule
 & \multicolumn{4}{c}{Heron r1 (Torino)} & \multicolumn{4}{c}{Heron r2 (Marrakesh)} \\
\cmidrule(lr){2-5}\cmidrule(lr){6-9}
Circuit & MINIONs & SABRE & TKET & QMAP & MINIONs & SABRE & TKET & QMAP \\
\midrule
\endhead
\bottomrule
\endfoot
\multicolumn{9}{@{}l}{\textit{Hidden shift}} \\*
CX ladder, 30 qubits & \textbf{3.65} & 4.86 & 4.83 & 5.06 & \textbf{2.39} & 3.97 & 6.25 & 2.91 \\
CCX ladder, 30 qubits & \textbf{11.6} & 14.3 & 17.6 & 17.1 & \textbf{7.72} & 12.3 & 15.2 & 15.9 \\
Multi-controlled X, 30 qubits & \textbf{20.9} & 24.1 & 26.1 & 30.4 & \textbf{15.0} & 20.4 & 29.5 & 27.9 \\
Random, 24 qubits, 50 CX & \textbf{8.43} & 10.5 & 19.7 & 16.8 & \textbf{6.24} & 7.16 & 16.6 & 14.3 \\
Random, 36 qubits, 50 CX & \textbf{12.5} & 18.2 & 22.6 & 23.5 & \textbf{8.01} & 14.2 & 21.8 & 20.9 \\
Random, 36 qubits, 100 CX & \textbf{27.0} & 32.9 & 52.4 & 50.1 & \textbf{19.2} & 21.0 & 34.4 & 43.7 \\
\addlinespace[3pt]\multicolumn{9}{@{}l}{\textit{QFT}} \\*
Cosine QFT, 16 qubits & \textbf{6.88} & 9.86 & 18.3 & 12.6 & \textbf{4.29} & 5.32 & 9.52 & 8.69 \\
Cosine QFT, 24 qubits & \textbf{16.9} & 21.6 & 31.7 & 39.9 & \textbf{10.1} & 18.7 & 25.4 & 20.8 \\
Cosine QFT, 32 qubits & \textbf{31.2} & 46.9 & 103 & 54.1 & \textbf{26.3} & 37.1 & 47.8 & 36.4 \\
Hidden-phase QFT, 17 qubits & \textbf{7.26} & 14.1 & 18.8 & 14.1 & \textbf{4.33} & 9.58 & 11.6 & 7.27 \\
Hidden-phase QFT, 25 qubits & \textbf{18.9} & 25.0 & 56.0 & 43.3 & \textbf{11.0} & 16.7 & 31.9 & 21.0 \\
Hidden-phase QFT, 33 qubits & \textbf{32.7} & 51.4 & 81.7 & 77.4 & \textbf{23.6} & 42.8 & 47.8 & 42.1 \\
\addlinespace[3pt]\multicolumn{9}{@{}l}{\textit{LR-QAOA MaxCut}} \\*
3-regular, 24 nodes & \textbf{4.71} & 9.50 & 22.9 & 18.8 & \textbf{3.04} & 5.37 & 10.1 & 16.5 \\
3-regular, 36 nodes & \textbf{10.6} & 17.9 & 42.1 & 41.5 & \textbf{8.26} & 11.6 & 37.7 & 38.3 \\
4-regular, 24 nodes & \textbf{7.16} & 14.6 & 30.7 & 25.0 & \textbf{4.83} & 10.1 & 21.2 & 22.9 \\
4-regular, 36 nodes & \textbf{21.4} & 34.0 & 66.5 & 53.0 & \textbf{15.2} & 21.6 & 52.3 & 53.9 \\
Fully connected, 12 nodes & \textbf{4.18} & 13.4 & 13.5 & 15.6 & \textbf{2.25} & 9.23 & 14.9 & 10.3 \\
Fully connected, 16 nodes & \textbf{7.93} & 31.3 & 38.8 & 38.6 & \textbf{4.35} & 22.7 & 35.6 & 28.9 \\
\addlinespace[3pt]\multicolumn{9}{@{}l}{\textit{Quantum copula}} \\*
All-to-all, 15 qubits & \textbf{1.97} & 3.06 & 7.30 & 3.33 & \textbf{1.00} & 2.35 & 3.62 & 2.86 \\
All-to-all, 24 qubits & \textbf{6.55} & 8.62 & 16.1 & 11.7 & \textbf{2.87} & 5.47 & 9.03 & 9.58 \\
All-to-all, 30 qubits & \textbf{10.1} & 11.3 & 24.8 & 24.3 & \textbf{5.66} & 7.93 & 15.8 & 15.1 \\
Local, 30 qubits & \textbf{2.89} & 3.29 & 7.32 & 5.43 & \textbf{1.59} & 3.07 & 2.91 & 3.66 \\
\addlinespace[3pt]\multicolumn{9}{@{}l}{\textit{pUCCD VQE}} \\*
H10 chain & \textbf{0.60} & 0.84 & 1.49 & 1.31 & \textbf{0.24} & 0.44 & 0.99 & 0.88 \\
H14 chain & \textbf{1.07} & 1.91 & 3.55 & 3.95 & \textbf{0.49} & 0.72 & 2.37 & 2.12 \\
H18 chain & \textbf{1.73} & 3.23 & 4.14 & 7.47 & \textbf{0.84} & 1.06 & 3.97 & 4.73 \\
\addlinespace[3pt]\multicolumn{9}{@{}l}{\textit{Lattice QCD}} \\*
$m$ = 0, 32 qubits & \textbf{15.8} & 22.5 & 25.9 & 33.5 & \textbf{11.8} & 18.0 & 23.9 & 33.9 \\
$m$ = 1.7, 32 qubits & \textbf{15.8} & 22.5 & 25.9 & 33.5 & \textbf{11.8} & 18.0 & 23.9 & 33.9 \\
\addlinespace[3pt]\multicolumn{9}{@{}l}{\textit{Amplitude amplification}} \\*
Fixed-point, 11 qubits & \textbf{14.8} & 21.9 & 28.4 & 20.7 & 9.52 & \textbf{8.62} & 19.1 & 12.8 \\
\addlinespace[3pt]\multicolumn{9}{@{}l}{\textit{QCNN}} \\*
9 qubits & \textbf{0.54} & 0.61 & 0.67 & 0.71 & \textbf{0.20} & 0.21 & 0.54 & 0.28 \\
16 qubits & \textbf{1.19} & 1.37 & 2.06 & 1.57 & \textbf{0.57} & 0.64 & 1.70 & 0.64 \\
\addlinespace[3pt]\multicolumn{9}{@{}l}{\textit{Image loading}} \\*
MNIST digit, 10 qubits & \textbf{0.91} & 1.19 & 1.20 & 1.22 & \textbf{0.43} & 0.44 & 0.48 & 0.57 \\
ImageNet sketch, 12 qubits & \textbf{1.87} & 2.56 & 2.76 & 2.48 & \textbf{1.02} & 1.06 & 1.09 & 1.27 \\
\end{longtable}

\renewcommand{\longcaption}{IonQ application benchmarks on calibrated Eagle r3 (Kyiv) and Nighthawk r2 (Chicago): total estimated error.\label{tab:ionq-calibrated-2}}
\begin{longtable}{@{}l rrrr rrrr@{}}
\caption{\longcaption} \\
\toprule
 & \multicolumn{4}{c}{Eagle r3 (Kyiv)} & \multicolumn{4}{c}{Nighthawk r2 (Chicago)} \\
\cmidrule(lr){2-5}\cmidrule(lr){6-9}
Circuit & MINIONs & SABRE & TKET & QMAP & MINIONs & SABRE & TKET & QMAP \\
\midrule
\endfirsthead
\toprule
 & \multicolumn{4}{c}{Eagle r3 (Kyiv)} & \multicolumn{4}{c}{Nighthawk r2 (Chicago)} \\
\cmidrule(lr){2-5}\cmidrule(lr){6-9}
Circuit & MINIONs & SABRE & TKET & QMAP & MINIONs & SABRE & TKET & QMAP \\
\midrule
\endhead
\bottomrule
\endfoot
\multicolumn{9}{@{}l}{\textit{Hidden shift}} \\*
CX ladder, 30 qubits & \textbf{11.0} & 17.7 & 16.6 & 17.9 & \textbf{1.07} & 2.04 & 2.19 & 1.72 \\
CCX ladder, 30 qubits & \textbf{40.6} & 53.2 & 70.5 & 57.1 & \textbf{5.25} & 7.34 & 9.69 & 10.0 \\
Multi-controlled X, 30 qubits & \textbf{90.7} & 124 & 168 & 96.5 & \textbf{8.37} & 11.3 & 13.9 & 17.0 \\
Random, 24 qubits, 50 CX & \textbf{29.5} & 37.2 & 72.5 & 54.9 & \textbf{3.02} & 3.75 & 6.71 & 12.4 \\
Random, 36 qubits, 50 CX & \textbf{50.1} & 60.6 & 80.8 & 101 & \textbf{5.44} & 7.48 & 10.5 & 15.0 \\
Random, 36 qubits, 100 CX & \textbf{104} & 139 & 234 & 181 & \textbf{12.5} & 22.4 & 93.3 & 28.6 \\
\addlinespace[3pt]\multicolumn{9}{@{}l}{\textit{QFT}} \\*
Cosine QFT, 16 qubits & \textbf{20.6} & 29.8 & 39.3 & 41.7 & \textbf{3.06} & 4.39 & 47.0 & 13.3 \\
Cosine QFT, 24 qubits & \textbf{49.4} & 86.5 & 135 & 149 & \textbf{8.81} & 12.3 & 66.5 & 34.4 \\
Cosine QFT, 32 qubits & \textbf{116} & 191 & 197 & 293 & \textbf{15.9} & 31.8 & 42.9 & 53.7 \\
Hidden-phase QFT, 17 qubits & \textbf{21.9} & 45.3 & 45.5 & 54.3 & \textbf{3.28} & 6.61 & 11.6 & 15.9 \\
Hidden-phase QFT, 25 qubits & \textbf{65.3} & 103 & 128 & 156 & \textbf{9.10} & 14.7 & 29.0 & 32.0 \\
Hidden-phase QFT, 33 qubits & \textbf{134} & 207 & 247 & 292 & \textbf{15.1} & 27.7 & 36.9 & 58.2 \\
\addlinespace[3pt]\multicolumn{9}{@{}l}{\textit{LR-QAOA MaxCut}} \\*
3-regular, 24 nodes & \textbf{14.3} & 27.4 & 55.9 & 49.5 & \textbf{1.82} & 2.74 & 5.40 & 11.3 \\
3-regular, 36 nodes & \textbf{32.2} & 60.3 & 118 & 146 & \textbf{5.07} & 9.94 & 16.8 & 24.0 \\
4-regular, 24 nodes & \textbf{27.0} & 49.2 & 113 & 71.0 & \textbf{3.14} & 5.16 & 45.7 & 18.9 \\
4-regular, 36 nodes & \textbf{80.4} & 153 & 246 & 240 & \textbf{10.6} & 22.9 & 59.8 & 34.5 \\
Fully connected, 12 nodes & \textbf{9.47} & 45.7 & 69.8 & 55.2 & \textbf{2.08} & 5.86 & 4.81 & 18.8 \\
Fully connected, 16 nodes & \textbf{18.4} & 140 & 236 & 143 & \textbf{4.18} & 15.0 & 19.8 & 42.6 \\
\addlinespace[3pt]\multicolumn{9}{@{}l}{\textit{Quantum copula}} \\*
All-to-all, 15 qubits & \textbf{4.47} & 7.86 & 15.4 & 8.96 & \textbf{1.09} & 1.59 & 5.31 & 2.81 \\
All-to-all, 24 qubits & \textbf{12.6} & 27.6 & 39.3 & 29.6 & \textbf{2.72} & 3.84 & 8.97 & 12.7 \\
All-to-all, 30 qubits & \textbf{20.5} & 48.2 & 62.8 & 88.5 & \textbf{5.41} & 8.73 & 12.6 & 24.0 \\
Local, 30 qubits & \textbf{6.73} & 13.9 & 21.0 & 15.6 & \textbf{1.02} & 1.47 & 2.40 & 3.95 \\
\addlinespace[3pt]\multicolumn{9}{@{}l}{\textit{pUCCD VQE}} \\*
H10 chain & \textbf{0.96} & 1.53 & 2.44 & 2.40 & \textbf{0.25} & 0.30 & 0.61 & 0.59 \\
H14 chain & \textbf{2.11} & 5.32 & 7.59 & 4.57 & \textbf{0.46} & 0.55 & 22.4 & 1.74 \\
H18 chain & \textbf{3.95} & 7.01 & 23.3 & 10.9 & \textbf{0.79} & 1.23 & 1.82 & 2.98 \\
\addlinespace[3pt]\multicolumn{9}{@{}l}{\textit{Lattice QCD}} \\*
$m$ = 0, 32 qubits & \textbf{56.2} & 87.5 & 110 & 140 & \textbf{6.57} & 14.8 & 17.6 & 26.9 \\
$m$ = 1.7, 32 qubits & \textbf{56.2} & 87.5 & 110 & 140 & \textbf{6.57} & 14.8 & 17.6 & 26.9 \\
\addlinespace[3pt]\multicolumn{9}{@{}l}{\textit{Amplitude amplification}} \\*
Fixed-point, 11 qubits & \textbf{40.0} & 74.1 & 90.6 & 67.1 & \textbf{6.20} & 7.12 & 9.71 & 43.8 \\
\addlinespace[3pt]\multicolumn{9}{@{}l}{\textit{QCNN}} \\*
9 qubits & \textbf{0.98} & 1.15 & 1.31 & 1.23 & \textbf{0.16} & 0.19 & 0.35 & 0.81 \\
16 qubits & \textbf{2.75} & 3.24 & 5.06 & 3.88 & \textbf{0.41} & 0.49 & 1.08 & 1.37 \\
\addlinespace[3pt]\multicolumn{9}{@{}l}{\textit{Image loading}} \\*
MNIST digit, 10 qubits & \textbf{1.90} & 2.22 & 2.88 & 2.35 & \textbf{0.35} & 0.43 & 0.52 & 1.36 \\
ImageNet sketch, 12 qubits & \textbf{4.27} & 4.83 & 6.08 & 5.36 & \textbf{0.83} & 0.93 & 1.19 & 3.14 \\
\end{longtable}

\renewcommand{\longcaption}{Hamiltonian simulation on calibrated Heron r1 (Torino) and Heron r2 (Marrakesh): total estimated error.\label{tab:hamsim-calibrated}}
\begin{longtable}{@{}l rrrr rrrr@{}}
\caption{\longcaption} \\
\toprule
 & \multicolumn{4}{c}{Heron r1 (Torino)} & \multicolumn{4}{c}{Heron r2 (Marrakesh)} \\
\cmidrule(lr){2-5}\cmidrule(lr){6-9}
Circuit & MINIONs & SABRE & TKET & QMAP & MINIONs & SABRE & TKET & QMAP \\
\midrule
\endfirsthead
\toprule
 & \multicolumn{4}{c}{Heron r1 (Torino)} & \multicolumn{4}{c}{Heron r2 (Marrakesh)} \\
\cmidrule(lr){2-5}\cmidrule(lr){6-9}
Circuit & MINIONs & SABRE & TKET & QMAP & MINIONs & SABRE & TKET & QMAP \\
\midrule
\endhead
\bottomrule
\endfoot
\multicolumn{9}{@{}l}{\textit{Bose--Hubbard}} \\*
1D open chain, 12 sites, unary & \textbf{139} & 149 & 215 & 175 & \textbf{103} & 125 & 119 & 125 \\
1D ring, 14 sites, binary & \textbf{23.5} & 27.7 & 26.0 & 28.3 & \textbf{17.4} & 23.3 & 22.4 & 18.7 \\
1D ring, 24 sites, binary & \textbf{67.9} & 76.0 & 74.4 & 87.9 & \textbf{50.5} & 64.9 & 56.7 & 64.6 \\
1D ring, 46 sites, Gray & 340 & 343 & \textbf{331} & 372 & \textbf{282} & 313 & 326 & 316 \\
1D ring, 60 sites, binary & 444 & 457 & \textbf{439} & 457 & \textbf{366} & 399 & 376 & 407 \\
2D triangular 3$\times$5, Gray & \textbf{58.4} & 73.1 & 102 & 75.0 & \textbf{43.2} & 57.0 & 66.9 & 71.0 \\
2D grid 7$\times$7, Gray & \textbf{604} & 823 & 781 & 861 & \textbf{507} & 765 & 582 & 644 \\
3D grid 2$\times$2$\times$2, unary & \textbf{101} & 120 & 149 & 124 & \textbf{78.0} & 103 & 103 & 104 \\
\addlinespace[3pt]\multicolumn{9}{@{}l}{\textit{Ising}} \\*
TFIM ring, 16 sites & \textbf{0.62} & 1.12 & 1.48 & 1.30 & \textbf{0.25} & 0.60 & 0.99 & 0.50 \\
TFIM ring, 26 sites & \textbf{1.16} & 2.53 & 3.16 & 2.20 & \textbf{0.59} & 1.72 & 1.98 & 1.02 \\
TFIM 2D grid 5$\times$15 & \textbf{10.1} & 23.9 & 29.5 & 32.1 & \textbf{6.62} & 16.8 & 17.7 & 25.6 \\
TFIM 2D triangular 13$\times$13 & \textbf{23.7} & 58.3 & 64.4 & 76.6 & \textbf{17.1} & 45.0 & 43.3 & 62.9 \\
Google time crystal, 16-qubit chain & \textbf{2.83} & 3.66 & 3.65 & 3.36 & \textbf{1.34} & 1.36 & 1.47 & 1.50 \\
IBM kicked Ising, 127 qubits & \textbf{43.7} & 50.7 & 206 & 203 & \textbf{30.3} & 44.7 & 173 & 190 \\
\addlinespace[3pt]\multicolumn{9}{@{}l}{\textit{Fermi--Hubbard}} \\*
Google, 8 sites, 5 Trotter steps & \textbf{2.54} & 3.20 & 4.77 & 6.07 & 1.27 & \textbf{1.25} & 3.36 & 4.44 \\
Google, 8 sites, 20 Trotter steps & \textbf{8.40} & 11.1 & 12.5 & 21.4 & 5.28 & \textbf{4.32} & 11.2 & 14.1 \\
HamLib ring, 50 sites, JW & \textbf{82.6} & 143 & 101 & 161 & \textbf{73.4} & 138 & 84.4 & 136 \\
\addlinespace[3pt]\multicolumn{9}{@{}l}{\textit{Molecules}} \\*
H$_2$, JW & \textbf{6.66} & 9.52 & 10.7 & 9.10 & \textbf{4.35} & 4.80 & 8.28 & 6.11 \\
BH, JW & \textbf{17.7} & 23.2 & 28.5 & 27.7 & \textbf{10.2} & 15.7 & 22.4 & 18.3 \\
OH, JW (10 qubits) & \textbf{17.7} & 23.2 & 28.5 & 27.7 & \textbf{10.2} & 15.7 & 22.4 & 18.3 \\
HF, parity & \textbf{18.5} & 21.9 & 30.0 & 22.0 & \textbf{10.2} & 14.9 & 21.1 & 15.2 \\
HF, Bravyi--Kitaev & \textbf{48.2} & 80.8 & 69.4 & 71.3 & \textbf{29.8} & 49.4 & 52.1 & 48.1 \\
OH, JW (12 qubits) & \textbf{42.7} & 50.9 & 91.6 & 53.9 & \textbf{25.7} & 36.8 & 80.2 & 36.4 \\
OH, parity & \textbf{44.5} & 49.0 & 81.1 & 57.2 & \textbf{28.3} & 35.6 & 49.1 & 36.4 \\
Li$_2$, JW & \textbf{62.2} & 68.5 & 106 & 88.9 & \textbf{36.3} & 49.1 & 93.0 & 61.5 \\
N$_2$, parity & \textbf{57.8} & 82.1 & 115 & 85.5 & \textbf{42.5} & 61.8 & 70.8 & 58.6 \\
NH, Bravyi--Kitaev & \textbf{118} & 203 & 174 & 159 & \textbf{80.5} & 114 & 167 & 116 \\
NH, JW & \textbf{109} & 142 & 237 & 160 & \textbf{66.5} & 105 & 223 & 104 \\
\end{longtable}

\renewcommand{\longcaption}{Hamiltonian simulation on calibrated Eagle r3 (Kyiv) and Nighthawk r2 (Chicago): total estimated error.\label{tab:hamsim-calibrated-2}}
\begin{longtable}{@{}l rrrr rrrr@{}}
\caption{\longcaption} \\
\toprule
 & \multicolumn{4}{c}{Eagle r3 (Kyiv)} & \multicolumn{4}{c}{Nighthawk r2 (Chicago)} \\
\cmidrule(lr){2-5}\cmidrule(lr){6-9}
Circuit & MINIONs & SABRE & TKET & QMAP & MINIONs & SABRE & TKET & QMAP \\
\midrule
\endfirsthead
\toprule
 & \multicolumn{4}{c}{Eagle r3 (Kyiv)} & \multicolumn{4}{c}{Nighthawk r2 (Chicago)} \\
\cmidrule(lr){2-5}\cmidrule(lr){6-9}
Circuit & MINIONs & SABRE & TKET & QMAP & MINIONs & SABRE & TKET & QMAP \\
\midrule
\endhead
\bottomrule
\endfoot
\multicolumn{9}{@{}l}{\textit{Bose--Hubbard}} \\*
1D open chain, 12 sites, unary & \textbf{645} & 767 & 841 & 720 & \textbf{80.0} & 150 & 118 & 110 \\
1D ring, 14 sites, binary & \textbf{94.1} & 125 & 130 & 106 & \textbf{14.2} & 24.1 & 18.0 & 21.8 \\
1D ring, 24 sites, binary & \textbf{303} & 402 & 359 & 305 & \textbf{42.8} & 55.1 & 60.7 & 56.9 \\
1D ring, 46 sites, Gray & \textbf{1{,}681} & 1{,}785 & 1{,}710 & 1{,}712 & \textbf{218} & 256 & 298 & 236 \\
1D ring, 60 sites, binary & \textbf{2{,}117} & 2{,}359 & 2{,}245 & 2{,}261 & \textbf{305} & 366 & 339 & 327 \\
2D triangular 3$\times$5, Gray & \textbf{255} & 389 & 333 & 338 & \textbf{31.7} & 37.3 & 52.8 & 52.7 \\
2D grid 7$\times$7, Gray & \textbf{3{,}016} & 4{,}431 & 4{,}058 & 4{,}180 & \textbf{365} & 528 & 497 & 526 \\
3D grid 2$\times$2$\times$2, unary & \textbf{440} & 547 & 661 & 497 & \textbf{53.7} & 70.7 & 62.6 & 81.2 \\
\addlinespace[3pt]\multicolumn{9}{@{}l}{\textit{Ising}} \\*
TFIM ring, 16 sites & \textbf{0.91} & 3.31 & 2.55 & 2.12 & \textbf{0.27} & 0.36 & 0.31 & 0.89 \\
TFIM ring, 26 sites & \textbf{2.00} & 10.9 & 8.26 & 6.16 & \textbf{0.66} & 0.91 & 1.81 & 1.25 \\
TFIM 2D grid 5$\times$15 & \textbf{23.9} & 92.9 & 138 & 168 & \textbf{2.82} & 19.3 & 10.1 & 13.4 \\
TFIM 2D triangular 13$\times$13 & \textbf{61.1} & 251 & 245 & 396 & \textbf{7.69} & 39.1 & 37.1 & 45.0 \\
Google time crystal, 16-qubit chain & \textbf{5.76} & 6.78 & 6.77 & 11.9 & \textbf{0.99} & 1.75 & 1.49 & 6.21 \\
IBM kicked Ising, 127 qubits & n/a & n/a & n/a & n/a & n/a & n/a & n/a & n/a \\
\addlinespace[3pt]\multicolumn{9}{@{}l}{\textit{Fermi--Hubbard}} \\*
Google, 8 sites, 5 Trotter steps & \textbf{7.51} & 9.06 & 14.4 & 13.4 & 0.58 & 0.60 & \textbf{0.58} & 3.89 \\
Google, 8 sites, 20 Trotter steps & \textbf{23.2} & 24.5 & 44.8 & 36.2 & 1.79 & 1.87 & \textbf{1.78} & 13.5 \\
HamLib ring, 50 sites, JW & \textbf{504} & 896 & 522 & 772 & \textbf{32.5} & 63.7 & 63.8 & 65.6 \\
\addlinespace[3pt]\multicolumn{9}{@{}l}{\textit{Molecules}} \\*
H$_2$, JW & \textbf{22.5} & 25.5 & 33.6 & 27.3 & \textbf{3.65} & 4.30 & 6.13 & 5.98 \\
BH, JW & \textbf{58.8} & 88.3 & 91.6 & 89.2 & \textbf{8.02} & 10.9 & 13.4 & 15.8 \\
OH, JW (10 qubits) & \textbf{58.8} & 88.3 & 91.6 & 89.2 & \textbf{8.02} & 10.9 & 13.4 & 15.8 \\
HF, parity & \textbf{69.2} & 81.7 & 91.5 & 85.2 & \textbf{7.58} & 11.8 & 13.1 & 15.6 \\
HF, Bravyi--Kitaev & \textbf{161} & 244 & 292 & 238 & \textbf{25.0} & 30.3 & 32.8 & 43.7 \\
OH, JW (12 qubits) & \textbf{158} & 205 & 331 & 189 & \textbf{23.0} & 30.4 & 30.6 & 60.4 \\
OH, parity & \textbf{163} & 198 & 214 & 182 & \textbf{23.1} & 32.4 & 40.1 & 48.0 \\
Li$_2$, JW & \textbf{235} & 311 & 416 & 313 & \textbf{33.1} & 40.4 & 53.5 & 61.4 \\
N$_2$, parity & \textbf{231} & 354 & 374 & 303 & \textbf{27.5} & 39.7 & 40.0 & 53.4 \\
NH, Bravyi--Kitaev & \textbf{439} & 574 & 864 & 655 & \textbf{55.8} & 79.6 & 67.5 & 93.8 \\
NH, JW & \textbf{422} & 637 & 853 & 602 & \textbf{56.0} & 78.9 & 186 & 138 \\
\end{longtable}

\renewcommand{\longcaption}{Block encoding and QSVT on calibrated Heron r1 (Torino) and Heron r2 (Marrakesh): total estimated error.\label{tab:block-calibrated}}
\begin{longtable}{@{}l rrrr rrrr@{}}
\caption{\longcaption} \\
\toprule
 & \multicolumn{4}{c}{Heron r1 (Torino)} & \multicolumn{4}{c}{Heron r2 (Marrakesh)} \\
\cmidrule(lr){2-5}\cmidrule(lr){6-9}
Circuit & MINIONs & SABRE & TKET & QMAP & MINIONs & SABRE & TKET & QMAP \\
\midrule
\endfirsthead
\toprule
 & \multicolumn{4}{c}{Heron r1 (Torino)} & \multicolumn{4}{c}{Heron r2 (Marrakesh)} \\
\cmidrule(lr){2-5}\cmidrule(lr){6-9}
Circuit & MINIONs & SABRE & TKET & QMAP & MINIONs & SABRE & TKET & QMAP \\
\midrule
\endhead
\bottomrule
\endfoot
Hubbard walk, 2$\times$2 lattice & \textbf{11.0} & 16.8 & 18.1 & 17.8 & \textbf{6.98} & 12.9 & 13.6 & 14.6 \\
Hubbard walk, 4$\times$4 lattice & \textbf{71.7} & 104 & 100 & 114 & \textbf{55.9} & 70.2 & 85.6 & 104 \\
Block encoding, Ising 24 sites & \textbf{375} & 561 & 505 & 468 & \textbf{285} & 406 & 461 & 412 \\
Block encoding, Heisenberg 16 sites & \textbf{284} & 428 & 434 & 412 & \textbf{201} & 286 & 331 & 351 \\
Block encoding, Hubbard 6 sites & \textbf{228} & 344 & 301 & 309 & \textbf{157} & 238 & 227 & 226 \\
QSVT degree 5, Ising 8 sites & \textbf{83.0} & 125 & 174 & 119 & \textbf{64.5} & 92.0 & 117 & 103 \\
QSVT degree 3, Heisenberg 8 sites & \textbf{126} & 198 & 197 & 196 & \textbf{88.1} & 154 & 177 & 138 \\
QSVT degree 3, Hubbard 4 sites & \textbf{208} & 340 & 350 & 327 & \textbf{162} & 223 & 309 & 222 \\
\end{longtable}

\renewcommand{\longcaption}{Block encoding and QSVT on calibrated Eagle r3 (Kyiv) and Nighthawk r2 (Chicago): total estimated error.\label{tab:block-calibrated-2}}
\begin{longtable}{@{}l rrrr rrrr@{}}
\caption{\longcaption} \\
\toprule
 & \multicolumn{4}{c}{Eagle r3 (Kyiv)} & \multicolumn{4}{c}{Nighthawk r2 (Chicago)} \\
\cmidrule(lr){2-5}\cmidrule(lr){6-9}
Circuit & MINIONs & SABRE & TKET & QMAP & MINIONs & SABRE & TKET & QMAP \\
\midrule
\endfirsthead
\toprule
 & \multicolumn{4}{c}{Eagle r3 (Kyiv)} & \multicolumn{4}{c}{Nighthawk r2 (Chicago)} \\
\cmidrule(lr){2-5}\cmidrule(lr){6-9}
Circuit & MINIONs & SABRE & TKET & QMAP & MINIONs & SABRE & TKET & QMAP \\
\midrule
\endhead
\bottomrule
\endfoot
Hubbard walk, 2$\times$2 lattice & \textbf{40.9} & 67.9 & 72.4 & 62.9 & \textbf{4.61} & 7.35 & 8.06 & 12.1 \\
Hubbard walk, 4$\times$4 lattice & \textbf{306} & 472 & 408 & 428 & \textbf{36.7} & 83.9 & 87.8 & 55.8 \\
Block encoding, Ising 24 sites & \textbf{1{,}472} & 2{,}369 & 2{,}344 & 2{,}083 & \textbf{187} & 414 & 298 & 331 \\
Block encoding, Heisenberg 16 sites & \textbf{1{,}153} & 1{,}530 & 1{,}724 & 1{,}700 & \textbf{144} & 221 & 256 & 287 \\
Block encoding, Hubbard 6 sites & \textbf{810} & 1{,}414 & 1{,}306 & 1{,}182 & \textbf{106} & 169 & 174 & 239 \\
QSVT degree 5, Ising 8 sites & \textbf{279} & 467 & 520 & 419 & \textbf{39.7} & 76.9 & 66.3 & 111 \\
QSVT degree 3, Heisenberg 8 sites & \textbf{554} & 701 & 746 & 642 & \textbf{57.9} & 99.8 & 328 & 128 \\
QSVT degree 3, Hubbard 4 sites & \textbf{737} & 1{,}176 & 1{,}100 & 1{,}096 & \textbf{102} & 168 & 440 & 212 \\
\end{longtable}

}

\end{document}